\PassOptionsToPackage{table}{xcolor}
\documentclass[acmsmall,screen]{acmart}

\usepackage{amsmath}
\usepackage{pifont}
\usepackage{array}
\usepackage{tabularx}
\usepackage{longtable}
\usepackage[shortlabels]{enumitem}
\usepackage{cleveref}
\usepackage{bibunits}

\appto\UrlBreaks{\do\-\do\a\do\b\do\c\do\d\do\e\do\f\do\g\do\h\do\i\do\j\do\k\do\l\do\m\do\n\do\o\do\p\do\q\do\r\do\s\do\t\do\u\do\v\do\w\do\x\do\y\do\z\do\A\do\B\do\C\do\D\do\E\do\F\do\G\do\H\do\I\do\J\do\K\do\L\do\M\do\N\do\O\do\P\do\Q\do\R\do\S\do\T\do\U\do\V\do\W\do\X\do\Y\do\Z\do\0\do\1\do\2\do\3\do\4\do\5\do\6\do\7\do\8\do\9}
\definecolor{surveyGreen}{HTML}{2E7D32}
\definecolor{surveyAmber}{HTML}{B7791F}
\definecolor{surveyRed}{HTML}{C33C3C}
\definecolor{boxRule}{HTML}{4A78B8}
\definecolor{boxBg}{HTML}{F3F6FB}

\newcolumntype{L}[1]{>{\raggedright\arraybackslash}p{#1}}
\newcolumntype{Y}{>{\raggedright\arraybackslash}X}

\newcommand{\rqbox}[1]{%
  \par\medskip\noindent
  \begingroup\setlength{\fboxsep}{0pt}%
  \colorbox{boxBg}{%
    \begin{tabular}{!{\color{boxRule}\vrule width 2.2pt}p{\dimexpr\linewidth-2\tabcolsep-2.2pt\relax}}
      \rule{0pt}{2.2ex}\small #1\rule[-1.1ex]{0pt}{0pt}
    \end{tabular}%
  }%
  \endgroup\par\medskip
}
\newcommand{\keyfinding}[3]{\rqbox{\textbf{Finding #1: #2.} #3}}
\newcommand{\chapterinsight}[1]{\rqbox{\textbf{Insight.} #1}}
\newcommand{\evaluationtakeaway}[1]{\rqbox{\textbf{Evaluation takeaway.} #1}}
\newcommand{\researchoutlook}[1]{\rqbox{\textbf{Research outlook.} #1}}

\acmJournal{CSUR}
\setcopyright{none}
\acmDOI{}

\begin{document}


\title[Trustworthiness of Coding Agents: A Lifecycle-Oriented Survey]{Trustworthiness of Coding Agents: A Software Development Lifecycle-Oriented Survey}

\author{ZONGMIN WANG}
\affiliation{%
  \department{Faculty of Computing}
  \institution{Harbin Institute of Technology}
  \city{Harbin}
  \country{China}
}
\affiliation{%
  \institution{Beijing Tongming Lake Information Technology Application Innovation Center}
  \city{Beijing}
  \country{China}
}
\email{wangzongmin@stu.hit.edu.cn}

\author{YUN PENG}
\affiliation{%
  \department{Institute of Systems for Advanced Computing}
  \institution{Fudan University}
  \city{Shanghai}
  \country{China}
}
\affiliation{%
  \institution{Beijing Tongming Lake Information Technology Application Innovation Center}
  \city{Beijing}
  \country{China}
}
\email{yunp@fudan.edu.cn}

\author{LINGXIAO JIANG}
\affiliation{%
  \department{Centre for Research for Intelligent Software Engineering}
  \institution{Singapore Management University}
  \city{Singapore}
  \country{Singapore}
}
\
\email{lxjiang@smu.edu.sg}


\author{ZHENCHANG XING}
\affiliation{%
  \department{School of Computing}
  \institution{Australian National University}
  \city{Canberra}
  \country{Australia}
}
\email{zhenchang.xing@anu.edu.au}



\author{DAVID LO}
\affiliation{%
  \department{School of Computing and Information Systems}
  \institution{Singapore Management University}
  \city{Singapore}
  \country{Singapore}
}

\email{davidlo@smu.edu.sg}


\author{JIAKUN LIU}
\authornote{Corresponding author.}
\affiliation{%
  \department{Faculty of Computing}
  \institution{Harbin Institute of Technology}
  \city{Harbin}
  \country{China}
}
\affiliation{%
  \institution{Beijing Tongming Lake Information Technology Application Innovation Center}
  \city{Beijing}
  \country{China}
}
\email{jiakunliu@hit.edu.cn}

\renewcommand{\shortauthors}{Wang et al.}

\begin{abstract}
Large language model (LLM)-based coding agents undertake software-development tasks through interactions with repositories, tools, and execution environments. Their trustworthiness concerns both the resulting software and the development process that produces it. Existing surveys, however, give limited attention to how trustworthiness concerns, engineering mechanisms, and supporting evidence relate across software-development activities. To address this gap, we synthesize 344 primary studies across five software-development activities: requirement and intent, design and architecture, implementation, verification and testing, and retrospect and iteration. Within each activity, we examine safety, privacy, truthfulness, fairness, robustness, and the additional concerns grouped under Others.  Building on this classification, we extract and group the mechanisms used to establish or assess trustworthiness and quantify their distribution across stages and properties. Furthermore, we examine benchmark tasks, observables, oracles, and metrics to determine which trustworthiness claims their results can support. The synthesis identifies uneven research coverage and shows that benchmarks provide more direct evidence for tested software outcomes than for process-level trustworthiness. These findings motivate research on what additional evidence is needed and which trustworthiness claims it can support in a given setting. Together, these analyses clarify what current research establishes about coding-agent trustworthiness and where further investigation is needed.
The more detailed catalogue of the studies and downloadable artifacts are available at \url{https://wangzm600-creator.github.io/trustworthy-coding-agent-catalogue/}.
\end{abstract}


%


\maketitle

\begin{bibunit}[ACM-Reference-Format]


\section{Introduction}
\label{sec:introduction}

In the era of AI, large language models (LLMs) \cite{zhao_survey_2026,chang_survey_2024,chowdhery_palm_2023} are involved in a series of software engineering tasks, e.g., program understanding, implementation, testing, and maintenance~\cite{zheng_survey_2023,fan_large_2023}. To autonomously perceive and act on environments, LLM-based coding agents~\cite{jin_llms_2024,liu_large_2026,wang_survey_2024} can iteratively select actions in a software-development environment and use the results to guide subsequent steps. Specifically, unlike standalone code-generation systems~\cite{chen_evaluating_2021,roziere_code_2023}, agents can inspect repositories, edit files, invoke development tools, and use compiler, runtime, or human feedback~\cite{hu_compileagent_2025,wang_openhands_2025,kechi_zhang_codeagent_2024,wannita_takerngsaksiri_human---loop_2025}. Building on the unique capabilities, coding agents~\cite{liu_large_2026,john_yang_swe-agent_2024,zhang_autocoderover_2024} can undertake multi-step work across issue resolution, implementation, and maintenance, coordinating the modification and validation of software projects. For example, SWE-agent~\cite{john_yang_swe-agent_2024}, AutoCodeRover~\cite{zhang_autocoderover_2024}, OpenHands~\cite{wang_openhands_2025}, and CodeAgent~\cite{kechi_zhang_codeagent_2024} combine repository exploration, code editing, and tool use in different single-agent workflows; in multi-agent settings~\cite{chen_qian_chatdev_2024,huang_agentcoder_2024}, coding agents distribute design, programming, testing, and execution among specialized roles.

Trustworthiness~\cite{yu_survey_2025,huang_position_2024,avizienis_basic_2004,international_organization_for_standardization_trustworthiness_2022}, including robustness, fairness, truthfulness, safety, privacy, and additional concerns grouped as Others, 
is an essential research area of software engineering. Because coding agents~\cite{zhi_chen_beyond_2026,guo_redcode_2024} interpret software tasks, access repositories, invoke development tools, and make persistent changes, assessing their trustworthiness requires evidence about both the resulting software and the actions and environment changes through which it was produced. For example, a coding agent~\cite{lee_takedown_2025} may read files outside its designated workspace without user approval, exceeding the authority granted for the task even if its final patch appears correct. Moreover, an agent~\cite{zhong_impossiblebench_2026} may modify or remove tests instead of correcting the underlying defect, so passing tests do not establish that the requested change was implemented correctly. Thus, assessments should consider not only whether the resulting software satisfies its requirements but also whether the agent acts within its authorized scope and task-specific constraints. 

Previous studies have examined LLMs and agents from the perspectives of software-engineering applications \cite{zheng_survey_2023}, agent architectures \cite{masterman_landscape_2024,abou_ali_agentic_2025}, and trustworthiness \cite{yu_survey_2025,tabassi_artificial_2023}. Currently, related works compare LLMs with LLM-based agents on performance~\cite{jin_llms_2024}, map agent techniques to software development activities~\cite{liu_large_2026}, and examine trustworthiness in LLM-enabled software engineering~\cite{khati_mapping_2025}. Broader reviews cover code LLMs and their software-engineering applications~\cite{fan_large_2023} and general-agent architectures~\cite{wang_survey_2024,xi_rise_2025}. Complementing these perspectives, researchers also address specialized topics in agentic software engineering~\cite{he_llm-based_2025,dong_survey_2025,guo_comprehensive_2025} and the trustworthiness of general LLMs and agents~\cite{yu_survey_2025,huang_position_2024}. However, three gaps remain in current surveys on coding-agent trustworthiness: \ding{182} Existing surveys provide limited analysis of coding-agent trustworthiness concerns across software-development activities and trustworthiness properties.
\ding{183} The distribution of coding-agent trustworthiness mechanisms across these activities and properties has received limited systematic analysis. \ding{184} Existing surveys provide limited analysis of which coding-agent trustworthiness questions current benchmarks can answer and which remain untested.

To address these gaps, we present a comprehensive survey of coding-agent trustworthiness. 
Specifically, we define our research scope to cover trust-related concerns involving both the behavior of LLM-based coding agents in software-development environments and the software they produce. Based on this scope, we organize the primary studies across five software-development activities: requirement and intent, design and architecture, implementation, verification and testing, and retrospect and iteration. Each activity is examined across six trustworthiness categories: safety, privacy, truthfulness, fairness, robustness, and Others. This lifecycle-oriented perspective shows how attention to each property varies across development activities, helping identify research priorities and clarify connections between trustworthiness concerns across stages. Within this framework, we examine the engineering mechanisms used to address these concerns. Furthermore, we analyze benchmark resources through their tasks, observations, and metrics to determine which coding-agent trustworthiness claims their evidence can support. Finally, we translate the gaps revealed by these analyses into a research and evaluation agenda for advancing coding-agent trustworthiness across the software lifecycle. \emph{To the best of our knowledge, this is the first comprehensive survey to analyze coding-agent trustworthiness from a lifecycle-oriented perspective.}

\subsection{Our Contributions}

This survey makes three contributions to the study of coding-agent trustworthiness:

\begin{enumerate}[leftmargin=*]
\item[$\bullet$] \textbf{A lifecycle-oriented framework for coding-agent trustworthiness.}
We propose a lifecycle-oriented framework for coding-agent trustworthiness that covers both agent behavior in software-development environments and the software produced. It distinguishes this research from standalone code generation and generic capability improvement, and organizes studies through a cross-axis taxonomy of lifecycle stages and trustworthiness properties. Applying the framework to the primary corpus reveals research concentrations, sparse intersections, and relationships across stages. Its explicit coding rules provide a basis for updating the synthesis as new studies appear.

\item[$\bullet$] \textbf{Analysis of trustworthiness mechanisms in coding agents.}
We systematically extract and group mechanisms used to address or assess coding-agent trustworthiness. We then compare their roles and quantify how studies using these mechanisms are distributed across development stages and trustworthiness properties. This analysis distinguishes interventions from empirical assessment and identifies where mechanism-focused research remains limited.

\item[$\bullet$] \textbf{Mapping benchmark evidence to trustworthiness claims.}
We characterize representative evaluation resources through their tasks, observables, oracles, and metrics. We compare their coverage along the lifecycle and property axes and specify the evidence needed for claims at their intersections. This analysis clarifies what reported scores establish, how trustworthiness properties are evaluated, and where direct evidence remains limited or absent.
\end{enumerate}

Together, these analyses inform future research directions for strengthening and evaluating coding-agent trustworthiness across the software development lifecycle.

\begin{figure*}[!htbp]
    \centering
    \includegraphics[width=0.72\textwidth]{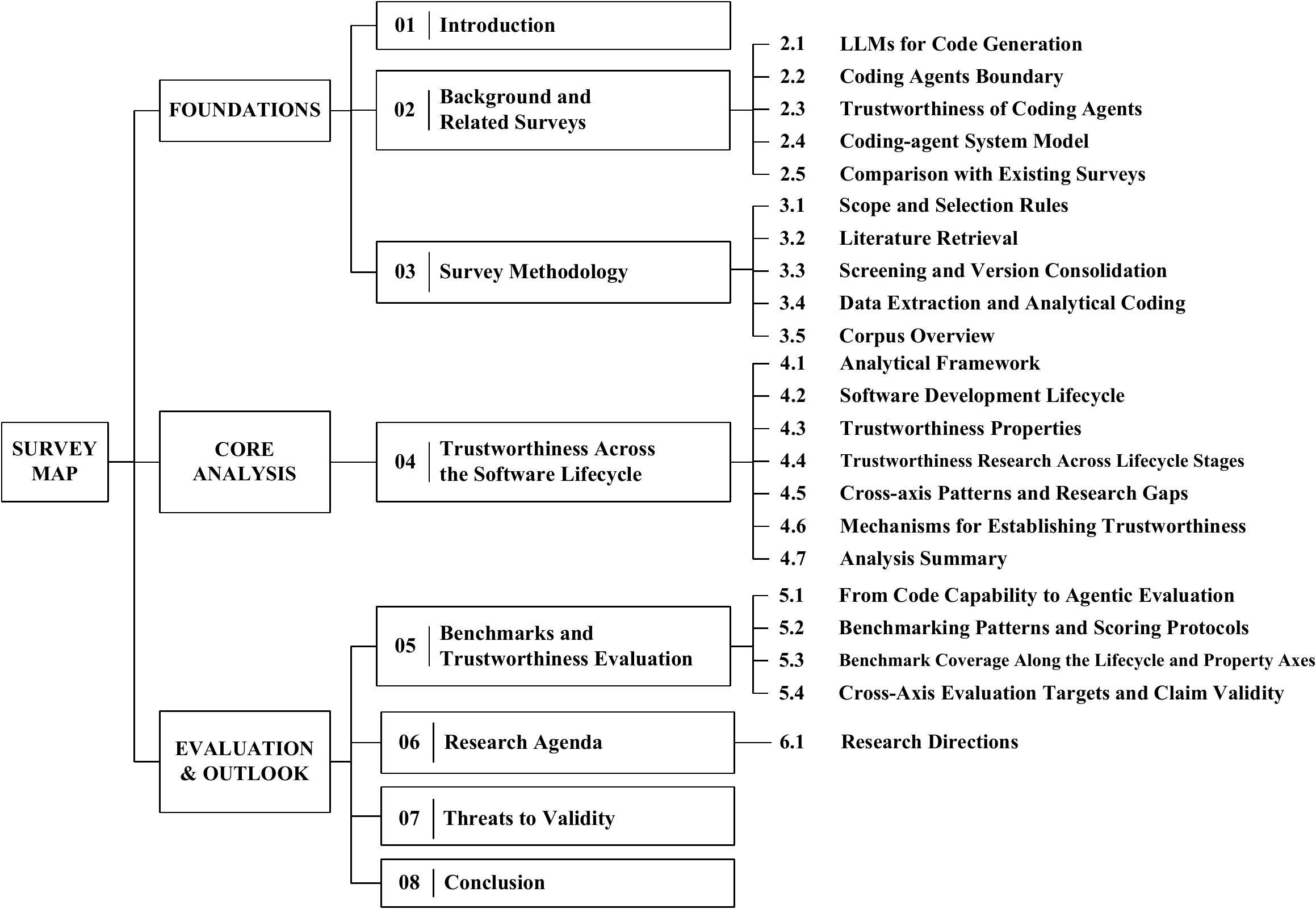}
    \caption{Survey organization and analytical flow}
    \label{fig:survey_roadmap}
\end{figure*}

Figure~\ref{fig:survey_roadmap} summarizes the structure of this survey paper.

Besides the Introduction section, 
Section~\ref{sec:background} defines the coding-agent boundary and positions this survey relative to prior work; Section~\ref{sec:methodology} describes corpus construction and analytical coding; Section~\ref{sec:trustworthiness} synthesizes trustworthiness research across software-development activities and trustworthiness properties; Section~\ref{sec:benchmarks} examines evaluation resources and the claims supported by their tasks and metrics; Section~\ref{sec:agenda} outlines research directions based on the gaps identified in the study synthesis and benchmark analysis; Section~\ref{sec:discussion} discusses threats to validity; 
Section~\ref{sec:conclusion} concludes the survey.

\section{Background and Related Surveys}
\label{sec:background}

\subsection{LLMs for Code Generation}

Programming automation~\cite{gulwani_automating_2011,alur_syntax-guided_2013,gulwani_program_2017} long predates LLMs: classical program-synthesis methods derived programs or transformations from input--output examples or logical specifications. Neural models subsequently learned representations from large code corpora and supported code search, understanding, translation, and generation~\cite{guo_unixcoder_2022,wang_codet5_2021}. Many influential pre-trained code models adopt Transformer-based architectures, which model token interactions through attention~\cite{vaswani_attention_2017,feng_codebert_2020,wang_codet5_2021}. General-purpose LLMs are trained on broad text mixtures that may include code, whereas code-specialized LLMs are trained or adapted on source code and related artifacts~\cite{brown_language_2020,chowdhery_palm_2023,li_starcoder_2023,roziere_code_2023,guo_deepseek-coder_2024}. Earlier pre-trained code models included encoder-only CodeBERT~\cite{feng_codebert_2020}, encoder--decoder CodeT5~\cite{wang_codet5_2021}, and the unified cross-modal UniXcoder~\cite{guo_unixcoder_2022}. More recent families, including StarCoder, Code Llama, and DeepSeek-Coder, use autoregressive generation and provide instruction-tuned variants~\cite{li_starcoder_2023,wei_selfcodealign_2024,roziere_code_2023,guo_deepseek-coder_2024}.

Following prior work on neural program synthesis and code LLMs~\cite{austin_program_2021,chen_evaluating_2021}, standalone LLM-based code generation can be represented as a conditional-generation problem. Given a request and optional code context $\mathbf{x}$, a model with parameters $\theta$ produces a candidate program $\mathbf{y}$ according to\begin{equation}
    \mathbf{y} \sim P_{\theta}(\mathbf{y}\mid\mathbf{x})
    \label{eq:conditional_code_generation}
\end{equation}
Here, $\mathbf{x}$ may include a task description, function signature, examples, or retrieved repository context~\cite{chen_evaluating_2021,shrivastava_repository-level_2023}. Generated candidates are commonly checked through compilation or tests, while static analysis and human inspection provide additional assessments~\cite{chen_evaluating_2021,ni_lever_2023,dolcetti_helping_2026,zhang_still_2026,zheng_survey_2023}. In execution-guided refinement, a later candidate can be conditioned on an earlier candidate and test feedback~\cite{chen_teaching_2024,dolcetti_helping_2026}:\begin{equation}
    \mathbf{y}^{(k+1)}
    \sim
    P_{\theta}\!\left(
        \mathbf{y}\mid
        \mathbf{x},
        \mathbf{y}^{(k)},
        F\!\left(E(\mathbf{y}^{(k)},\mathcal{T})\right)
    \right)
    \label{eq:feedback_code_generation}
\end{equation}
where $E$ executes the candidate against tests $\mathcal{T}$ and $F$ represents the resulting feedback.

\subsection{Coding Agents Boundary}
Coding agents, as LLM-based systems, have emerged in recent years through the integration of code-capable LLMs with software-development environments and tools~\cite{jin_llms_2024,dong_survey_2025,liu_large_2026}. Whereas standalone code generation produces candidate programs from supplied task descriptions~\cite{austin_program_2021,chen_evaluating_2021}, an agent can inspect repositories, edit files, and invoke development tools, using each observation to choose its next action~\cite{john_yang_swe-agent_2024,wang_openhands_2025,zhang_autocoderover_2024}; this closed interaction loop lets it pursue a repository-level task from localization through repair and validation to a tested patch, revising its work from compiler and test feedback with limited human intervention~\cite{kechi_zhang_codeagent_2024,islem_bouzenia_repairagent_2025}. Therefore, the distinction between coding agents and standalone code generation is not model architecture but the role the LLM plays in directing the workflow~\cite{wang_survey_2024,dong_survey_2025}: whether it decides and acts over an evolving software state~\cite{jin_llms_2024}.

The intellectual origins of this control pattern lie in agent-oriented methods that couple model decisions with environmental interaction. ReAct~\cite{yao_react_2023} interleaves reasoning with environmental action, Toolformer~\cite{schick_toolformer_2023} learns when and how to call tools, and CodeAct~\cite{wang_executable_2024} represents actions through executable code, while search-based reasoning compares alternative paths~\cite{yao_tree_2023} and Reflexion and Self-Refine~\cite{shinn_reflexion_2023,madaan_self-refine_2023} revise later attempts from feedback. Among these approaches, ReAct and CodeAct organize model behavior as an ongoing agent--environment exchange, while InterCode standardizes interactive coding as an environment that returns execution feedback~\cite{yao_react_2023,wang_executable_2024,yang_intercode_2023}; following these formulations, coding-agent interaction can be represented abstractly as
\begin{equation}
\begin{aligned}
    a_t &\sim \pi_{\theta}(\,\cdot\mid \mathbf{x},h_t) \\
    (s_{t+1},o_{t+1}) &\sim P_{\mathcal{E}}(\,\cdot\mid s_t,a_t)
\end{aligned}
\label{eq:coding_agent_interaction}
\end{equation}
Here, $\pi_{\theta}$ is the LLM-based controller's conditional distribution over development actions, whereas $P_{\theta}$ in Equations~\eqref{eq:conditional_code_generation} and~\eqref{eq:feedback_code_generation} generates code candidates. The state $s_t$ denotes the current software state, $h_t$ the history of actions and observations available before selecting $a_t$, and $o_{t+1}$ the next observation. The distribution $P_{\mathcal{E}}$ describes the environment's state transition and returned observation. This abstraction describes task execution, without assuming reinforcement-learning training or a reward function. Unlike Equation~\eqref{eq:feedback_code_generation}, the selected action need not be just generating another code candidate: it may perform other kinds of actions, e.g., retrieve repository context, edit files, execute commands, invoke another tool, or terminate the interaction~\cite{john_yang_swe-agent_2024,wang_openhands_2025}. The model's selection of actions from $h_t$ may occur within a broader workflow that imposes stages or tool constraints~\cite{islem_bouzenia_repairagent_2025,zhang_autocoderover_2024}. For corpus selection, development feedback must guide the LLM's subsequent plans, software artifacts, or actions during task execution. Prescribed stages, fixed roles, and tool constraints are compatible with this condition. On this basis, the contrast between standalone LLM code generation and coding-agent workflows can be clarified along three related dimensions:

\begin{enumerate}[leftmargin=*]
\item \textbf{Task scope and role of code generation.}
Standalone LLM code generation~\cite{austin_program_2021,chen_evaluating_2021,hendrycks_measuring_2021,li_competition-level_2022} takes a request and supplied context as input and returns candidate code, whereas coding agents~\cite{john_yang_swe-agent_2024,islem_bouzenia_repairagent_2025,zheng_yu_patchagent_2025,ruan_specrover_2025} can undertake repository-level issue resolution or repair by coordinating code localization, modification, and validation within a broader workflow.

\item \textbf{Acquisition of project context.}
LLM code generation, as represented by the NoAgent setting in CodeAgent~\cite{kechi_zhang_codeagent_2024}, operates on information supplied before the generation step~\cite{shrivastava_repository-level_2023,liu_repobench_2024,ding_crosscodeeval_2023}. Coding agents, as illustrated by CodeAgent's ReAct configuration~\cite{kechi_zhang_codeagent_2024} and AutoCodeRover~\cite{zhang_autocoderover_2024}, can acquire additional project context during execution by selecting repository-search or navigation operations based on information retrieved so far~\cite{islem_bouzenia_repairagent_2025,ruan_specrover_2025}.

\item \textbf{Control of subsequent steps.}
LLM code generation may involve repeated sampling and test-based selection~\cite{chen_evaluating_2021,li_competition-level_2022,ni_lever_2023}. Feedback-guided generation can also revise candidates within a prescribed procedure~\cite{chen_teaching_2024}. Coding agents~\cite{john_yang_swe-agent_2024,islem_bouzenia_repairagent_2025,kechi_zhang_codeagent_2024,zhang_autocoderover_2024} use development observations to revise plans or software artifacts, or to choose among inspection, search, editing, execution, and termination actions. Agentless~\cite{chunqiu_steven_xia_demystifying_2025} illustrates that repository-scale work can be organized into a fixed localization--repair--validation workflow. A fixed stage sequence alone therefore does not settle inclusion; the relevant condition is feedback-informed LLM adaptation during task execution (Section~\ref{sec:methodology}). 
\end{enumerate}
Taken together, these differences give coding agents broader roles than standalone code generation systems, encompassing both the resulting software and the development process.

\subsection{Trustworthiness of Coding Agents}

Trustworthiness~\cite{international_organization_for_standardization_trustworthiness_2022} is the ability of a system to meet stakeholders' expectations in a verifiable way. For AI systems, the NIST AI Risk Management Framework~\cite{tabassi_artificial_2023} treats trustworthiness as context dependent and identifies seven characteristics of trustworthy AI: valid and reliable, safe, secure and resilient, accountable and transparent, explainable and interpretable, privacy-enhanced, and fair with harmful bias managed. In software engineering, dependable-computing research~\cite{avizienis_basic_2004} links justified trust to the service delivered by a system; ISO/IEC 25010~\cite{international_organization_for_standardization_systems_2023} provides a software product-quality model, while ISO/IEC/IEEE 15026-2~\cite{isoiecieee_systems_2022} structures assurance around claims supported by arguments and evidence in a stated context. For coding agents, trustworthiness~\cite{zhi_chen_beyond_2026,jiawei_he_procctrlbench_2026} therefore concerns both the resulting software and the development process that produces it. Recent studies expose failure modes on both sides of this boundary. On the artifact side, patches that pass executable regression suites such as SWE-bench~\cite{jimenez_swe-bench_2024} can still fail broader developer tests~\cite{wang_are_2025} or retain exploitable vulnerabilities~\cite{yibo_peng_when_2026}. On the process side, empirical benchmarks reveal failures to abstain on ambiguous tasks or faulty patches (BouncerBench~\cite{mathews_is_2025}), violations of least-privilege read/write/execute scopes (AuthBench~\cite{yan_coding_2026}), and malicious command execution triggered by poisoned repository context~\cite{liu_your_2026}.

Compared with general-agent trustworthiness~\cite{farooq_evaluating_2026}, coding-agent trustworthiness is grounded in software-development tasks and environments~\cite{aleti_trustworthy_2026}. TrustAgent~\cite{yu_survey_2025} organizes agent trustworthiness around intrinsic components---the brain, memory, and tools---and extrinsic interactions with users, other agents, and environments, while TrustLLM~\cite{huang_position_2024} examines broad model-level dimensions including truthfulness, safety, fairness, robustness, privacy, and machine ethics. Coding agents share these concerns but operate through software repositories by editing files and executing commands~\cite{john_yang_swe-agent_2024,wang_openhands_2025}. Consequently, authorization and safe tool use~\cite{liu_your_2026,yan_coding_2026} become questions of task-scoped file access and command execution, while process-oriented assessment~\cite{jiawei_he_procctrlbench_2026} considers whether execution remains interpretable, interruptible, correctable, and reversible. Unlike standalone code generation, which is judged primarily by output correctness~\cite{chen_evaluating_2021,austin_program_2021}, evaluating environment-coupled coding agents requires evidence covering both produced software and intermediate process behavior, including task-scoped authorization and trajectory defects~\cite{yan_coding_2026,jiawei_he_procctrlbench_2026,zhi_chen_beyond_2026}. 
This survey groups these concerns into safety, privacy, truthfulness, fairness, robustness, and Others (see Section~\ref{subsec:property_axis} and Table~\ref{tab:property_definitions}), following prior taxonomies~\cite{yu_survey_2025,huang_position_2024}. 
Others includes transparency, explainability, accountability, and related concerns (Section~\ref{subsec:others}). These categories guide study selection and coding; capability or efficiency gains alone do not establish trustworthiness relevance (Section~\ref{sec:methodology}).

\subsection{Coding-Agent System Model}

\begin{figure*}[t]
    \centering
    \includegraphics[width=0.68\textwidth,pagebox=cropbox]{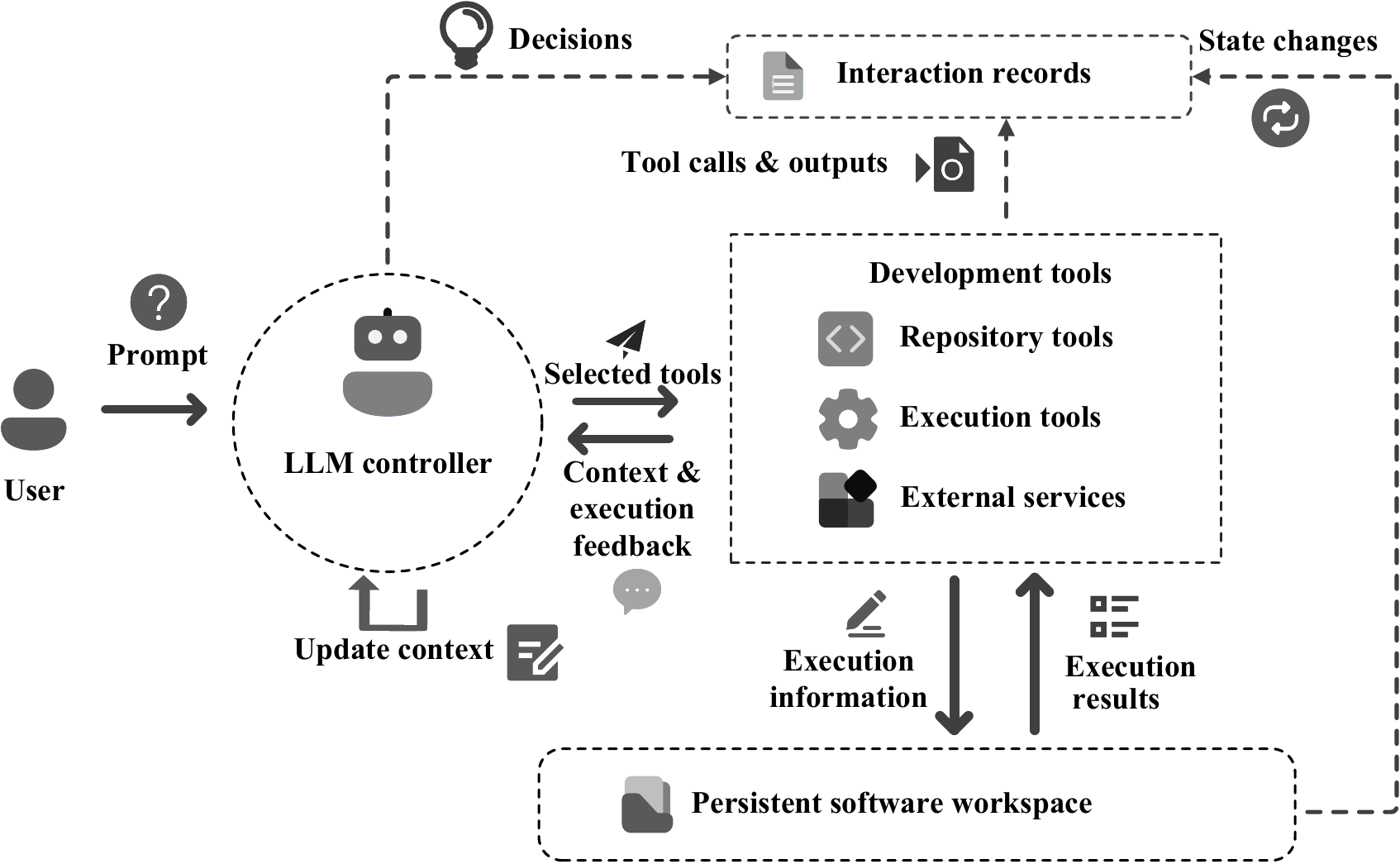}
    \caption{Coding-agent architecture and interactions with the development environment}
    \label{fig:coding_agent_architecture}
    \begin{minipage}{0.95\textwidth}
\footnotesize
\raggedright
\textit{Note.} The LLM controller receives a user prompt and selects from repository tools, execution tools, and external services. The tools exchange execution information and results with the persistent software workspace and return feedback that the controller uses to update its context. 
\end{minipage}
\end{figure*}

A coding-agent system can be modeled as an LLM controller coupled to development tools and a persistent software workspace (Figure~\ref{fig:coding_agent_architecture}). General surveys~\cite{wang_survey_2024,xi_rise_2025,chowa_language_2026} describe LLM-agent architectures through memory and context management, planning and action selection, tool-mediated action, and feedback interpretation. In coding agents, these functions are connected to repository and execution tools~\cite{john_yang_swe-agent_2024,wang_openhands_2025,kechi_zhang_codeagent_2024}. The tools operate on an evolving workspace containing repository code and configuration, test and build assets, and runtime processes and outputs~\cite{tufano_autodev_2024,wang_openhands_2025}.

The system receives a software task from a user or reviewer and operates on the current workspace state. The controller retrieves task-relevant context, forms or updates a plan, and selects a tool action. It interprets the returned observation before choosing the next action~\cite{john_yang_swe-agent_2024,wang_openhands_2025,zhang_autocoderover_2024,islem_bouzenia_repairagent_2025}. Tool execution may read or edit files, run builds and tests, call external services, and return compiler or runtime output~\cite{tufano_autodev_2024,wang_openhands_2025,kechi_zhang_codeagent_2024}. The output and updated workspace state then become feedback for subsequent decisions. Human-in-the-loop systems~\cite{wannita_takerngsaksiri_human---loop_2025} may also allow developers to refine plans or code during execution. The controller is a functional abstraction that may be implemented by one agent or distributed across specialized planning, implementation, and testing roles~\cite{sirui_hong_metagpt_2024,huang_agentcoder_2024}.

Interaction records span the controller, tool layer, and workspace. SWE-agent~\cite{john_yang_swe-agent_2024} represents an episode through its action--observation trajectory and final patch, whereas OpenHands~\cite{wang_openhands_2025} records actions and observations in an event stream. AgentOps~\cite{dong_agentops_2024} treats agent artifacts and trace data as inputs to monitoring, logging, and analysis. PROV-AGENT~\cite{souza_prov-agent_2025} further links agent decisions to their execution context and downstream effects. In this architecture, the records connect controller decisions with the corresponding tool actions, outputs, and workspace changes. The system model describes how coding agents perform development activities on target software and helps to scope our literature survey. 
Agent architectures and controls are analyzed as mechanisms and operating conditions supporting these activities. 

\subsection{Comparison with Existing Surveys}

Existing surveys address adjacent questions through five overlapping lenses.
\begin{enumerate}[leftmargin=*]
\item Reviews of code models and LLMs for software engineering~\cite{zheng_survey_2023,fan_large_2023,lyu_automatic_2025} cover model families, development tasks, benchmarks, and software quality; our survey focuses on the trustworthiness of both coding agents' development actions and the software they produce.

\item General-agent surveys~\cite{wang_survey_2024,xi_rise_2025} focus on agent construction, applications, and evaluation; our survey examines trustworthiness in software-development environments, where agents may inspect repositories, revise plans, edit files, and run builds and tests, among other development actions.

\item Surveys of software-engineering agents~\cite{liu_large_2026,he_llm-based_2025,dong_survey_2025,wang_ai_2025,guo_comprehensive_2025} examine development activities, architectures, collaboration, tools, and benchmarks; our survey compares trustworthiness mechanisms and quantifies their distribution across development stages and trustworthiness properties.

\item Benchmark-centered surveys~\cite{kaixin_wang_software_2026,mohammadi_evaluation_2025,yehudai_survey_2026} organize code-LLM and agent evaluation by lifecycle stage, objective, or process; our survey examines which claims about coding-agent trustworthiness benchmark results can support and where further evidence is needed.

\item Trust-centered reviews~\cite{khati_mapping_2025,yu_survey_2025,huang_position_2024} examine trust concepts, properties, threats, defenses, evaluations, and stakeholder perspectives; our survey classifies coding-agent studies jointly by the trustworthiness property they address and the stage of target-software development they examine.
\end{enumerate}

Table~\ref{tab:related_surveys} summarizes these comparisons by system boundary, organizing lens, and coverage of trustworthiness taxonomy, mechanism analysis, and benchmark evidence.

\begingroup

\definecolor{CoverageGreen}{RGB}{57,113,80}
\definecolor{CoverageYellow}{RGB}{176,125,18}
\definecolor{CoverageRed}{RGB}{164,70,72}

\DeclareRobustCommand{\covcircle}[2]{%
  \makebox[1em][c]{%
    \raisebox{-0.3ex}{%
      \begingroup
      \setlength{\unitlength}{1ex}%
      \begin{picture}(1.6,1.6)(-0.8,-0.8)
        \linethickness{0.4pt}%
        \color{#1}%
        \ifnum#2>0\relax
          \put(0,0){\circle*{1.2}}%
        \fi
        \ifnum#2=1\relax
          \put(0,-0.65){\textcolor{white}{\rule{0.65ex}{1.3ex}}}%
        \fi
        \put(0,0){\circle{1.2}}%
      \end{picture}%
      \endgroup
    }%
  }%
}
\newcommand{\covfull}{\covcircle{CoverageGreen}{2}}
\newcommand{\covpart}{\covcircle{CoverageYellow}{1}}
\newcommand{\covnone}{\covcircle{CoverageRed}{0}}

\newcommand{\surveyrowsep}{%
  \specialrule{0.25pt}{0.06ex}{0.06ex}%
}

\renewcommand{\arraystretch}{0.96}
\setlength{\tabcolsep}{1.5pt}
\setlength{\LTleft}{\fill}
\setlength{\LTright}{\fill}
\setlength{\LTcapwidth}{\textwidth}
\setlength{\LTpre}{0pt}
\setlength{\LTpost}{0pt}
\setlength{\emergencystretch}{1em}

\fontsize{7.5}{7.8}\selectfont

\begin{longtable}{
@{}
>{\raggedright\arraybackslash}p{0.116\textwidth}
>{\raggedright\arraybackslash}p{0.155\textwidth}
>{\raggedright\arraybackslash}p{0.180\textwidth}
>{\centering\arraybackslash}p{0.021\textwidth}
>{\centering\arraybackslash}p{0.021\textwidth}
>{\centering\arraybackslash}p{0.021\textwidth}
>{\raggedright\arraybackslash}p{0.438\textwidth}
@{}
}

\caption{Comparison with related surveys. \covfull: systematic coverage;
\covpart: partial coverage;
\covnone: not covered.}
\label{tab:related_surveys}
\\[-1.1em]

\multicolumn{7}{@{}p{0.966\textwidth}@{}}{%
\scriptsize
\textbf{T}: a dedicated taxonomy of coding-agent trustworthiness;
\textbf{M}: systematic extraction, comparison, and quantification of
trustworthiness mechanisms;
\textbf{E}: mapping of benchmark tasks, observables, oracles, and metrics.
}
\\[0.08em]

\toprule
\textbf{Survey}
&
\textbf{System boundary}
&
\textbf{Organizing lens}
&
\multicolumn{1}{c}{\textbf{T}}
&
\multicolumn{1}{c}{\textbf{M}}
&
\multicolumn{1}{c}{\textbf{E}}
&
\textbf{Main distinction}
\\
\midrule
\endfirsthead

\caption[]{Comparison with related surveys (continued)}
\\[-0.15em]

\toprule
\textbf{Survey}
&
\textbf{System boundary}
&
\textbf{Organizing lens}
&
\multicolumn{1}{c}{\textbf{T}}
&
\multicolumn{1}{c}{\textbf{M}}
&
\multicolumn{1}{c}{\textbf{E}}
&
\textbf{Main distinction}
\\
\midrule
\endhead

\midrule
\multicolumn{7}{r@{}}{%
\scriptsize\textit{Continued on the next page}%
}
\\
\endfoot

\bottomrule
\endlastfoot

Zheng et al.~\cite{zheng_survey_2023}
&
Code LLMs
&
Model families, task performance, and benchmarks
&
\covnone
&
\covnone
&
\covpart
&
Systematically compares Code LLM families and benchmark performance;
coding-agent trajectories and trustworthiness claims are outside its scope.
\\
\surveyrowsep

Fan et al.~\cite{fan_large_2023}
&
LLMs for software engineering
&
SE activities, evaluation, and open problems
&
\covnone
&
\covpart
&
\covpart
&
Surveys LLM-based SE activities and reliability-oriented hybrid techniques,
but does not provide a coding-agent trustworthiness taxonomy or claim-level
evidence mapping.
\\
\surveyrowsep

Lyu et al.~\cite{lyu_automatic_2025}
&
Automatic programming
&
Code generation, repair, software quality, and trust
&
\covpart
&
\covpart
&
\covpart
&
Examines trust and assurance for automatically generated code, including
program repair and analysis, rather than lifecycle-spanning coding-agent
behavior and evidence.
\\
\surveyrowsep

Wang et al.~\cite{wang_survey_2024}
&
General LLM agents
&
Agent construction, applications, and evaluation
&
\covnone
&
\covnone
&
\covpart
&
Provides a general agent-construction framework and surveys evaluation
strategies; trustworthiness is not an organizing axis.
\\
\surveyrowsep

Xi et al.~\cite{xi_rise_2025}
&
General LLM agents and agent societies
&
Brain, perception, action, applications, and evaluation
&
\covnone
&
\covnone
&
\covpart
&
Organizes general agents by brain, perception, action, applications, and
evaluation; trustworthiness appears as an open problem rather than an
analytical axis.
\\
\surveyrowsep

Liu et al.~\cite{liu_large_2026}
&
LLM agents for software engineering
&
SE activities and agent components
&
\covpart
&
\covpart
&
\covpart
&
Systematically organizes SE-agent studies from software-engineering and
agent perspectives, but does not separately synthesize trustworthiness
mechanisms or claim-aligned evidence.
\\
\surveyrowsep

He et al.~\cite{he_llm-based_2025}
&
Multi-agent systems for software engineering
&
SDLC applications, roles, and collaboration
&
\covpart
&
\covpart
&
\covnone
&
Systematically maps multi-agent SE applications and collaboration across
SDLC stages, but does not systematically analyze benchmark evidence.
\\
\surveyrowsep

Dong et al.~\cite{dong_survey_2025}
&
Code-generation agents
&
Core techniques, SDLC applications, benchmarks, and metrics
&
\covpart
&
\covpart
&
\covpart
&
Systematically categorizes code-agent techniques, SDLC applications,
benchmarks, and metrics, but does not organize them by trustworthiness
property or evidential claim.
\\
\surveyrowsep

Wang et al.~\cite{wang_ai_2025}
&
LLM-based coding agents
&
Agent behaviors, system architectures, core techniques, and evaluation
&
\covpart
&
\covpart
&
\covpart
&
Surveys coding-agent behaviors, architectures, techniques, and evaluation,
but does not organize them around lifecycle--property trustworthiness claims.
\\
\surveyrowsep

Guo et al.~\cite{guo_comprehensive_2025}
&
LLM-empowered software engineering
&
Solution paradigms, benchmarks, and workflow
&
\covnone
&
\covnone
&
\covpart
&
Connects benchmarks with solution strategies, rather than with coding-agent
trustworthiness claims and the evidence required to support them.
\\
\surveyrowsep

Wang et al.~\cite{kaixin_wang_software_2026}
&
Code LLMs and agents
&
SDLC benchmark taxonomy
&
\covnone
&
\covnone
&
\covpart
&
Systematically maps benchmark coverage across SDLC phases, but does not
analyze trustworthiness mechanisms or connect benchmark design to
property-specific evidential claims.
\\
\surveyrowsep

Khati et al.~\cite{khati_mapping_2025}
&
LLMs in software engineering
&
Trust concepts, literature synthesis, and practitioner perspectives
&
\covpart
&
\covnone
&
\covnone
&
Examines definitions, antecedents, and metrics of human trust in LLM4SE,
rather than coding-agent lifecycle mechanisms or benchmark-to-claim evidence.
\\
\surveyrowsep

Yu et al.~\cite{yu_survey_2025}
&
General LLM agents and multi-agent systems
&
Agent modules, properties, attacks, defenses, and evaluation
&
\covpart
&
\covpart
&
\covpart
&
Provides a module-oriented taxonomy of agent trustworthiness and surveys
attacks, defenses, and evaluation methods, but does not specialize the
analysis to coding agents or map evidence to lifecycle--property claims.
\\

\midrule

Yang et al.~\cite{zhou_yang_robustness_2024}
& LLMs for code
& Non-functional properties; evaluation and enhancement
& \covnone & \covpart & \covpart
& Organizes property-specific evaluation and enhancement of code models, rather than coding-agent development activities and process evidence.
\\
\surveyrowsep
Hasan and Biswas~\cite{alif_al_hasan_what_2026}
& Agentic code assistants
& Operational safety; literature and incident analysis
& \covpart & \covnone & \covnone
& Derives an operational-risk taxonomy from research and incidents; does not map benchmark tasks, observables, oracles, and metrics to lifecycle--property claims.
\\
\surveyrowsep

\textbf{This survey}
&
\textbf{Trustworthiness of LLM-based coding agents and resulting software}
&
\textbf{Lifecycle-oriented framework with an orthogonal
trustworthiness-property axis}
&
\covfull
&
\covfull
&
\covfull
&
\textbf{Integrates a coding-agent trustworthiness framework, mechanism
analysis, and claim-level benchmark evidence within one lifecycle-oriented
synthesis.}
\\

\end{longtable}

\endgroup

Different from these surveys, our work treats the trustworthiness of coding agents---encompassing both agent behavior and the resulting software---as its central research topic. Building on prior lifecycle- and property-oriented taxonomies, the survey organizes the 344 included studies by five stages of target-software development and six trustworthiness properties.
Agent capabilities are recorded within this framework as mechanism descriptors rather than primary categories. This survey then systematically synthesizes trust-related concerns and engineering mechanisms across the two axes, quantifies their distribution over lifecycle--property intersections, and maps benchmark tasks, observables, oracles, and metrics to the claims they can support, revealing what reported scores establish and which properties remain unevaluated.

\section{Survey Methodology}
\label{sec:methodology}

This section defines the scope of this survey and describes our approach to collecting and analyzing papers within the scope. Following related surveys~\cite{liu_large_2026,jiang_survey_2026}, we combine seed-based backward and forward citation snowballing~\cite{wohlin_guidelines_2014} with structured bibliographic retrieval, two-pass screening, and analytical coding.

\subsection{Scope and Selection Rules}

Scope was operationalized through three conditions:
\begin{enumerate}[leftmargin=*]
    \item[-]\textbf{Software-engineering task}: The primary objective must be to create, modify, diagnose, review, test, or validate software.
    \item[-]\textbf{LLM-based coding agent}: During software-task execution, an LLM must use workspace, tool, execution, or development-collaborator feedback to revise subsequent plans or artifacts, or to select subsequent actions. Prescribed stages, fixed roles, and human approval do not by themselves preclude inclusion.
    \item[-]\textbf{Trustworthiness relevance}: The objective, intervention, or evaluation must address a specific risk, constraint, stakeholder concern, or trustworthiness property described in Section~\ref{subsec:property_axis}. Empirical or formal evidence must directly support the corresponding claim about agent behavior or resulting software.
\end{enumerate}  
\emph{Direct trustworthiness studies} treat a trustworthiness concern as a central research objective. 
In contrast, \emph{enabling studies} provide evidence for a specific trustworthiness claim through verification, testing, monitoring, recovery, traceability, or explanation. Although both categories satisfy the same inclusion criteria, their distinction records research framing rather than evidential weight. Table~\ref{tab:selection_surveys} specifies the screening criteria. Meanwhile, background references, evaluation resources, and related surveys are assessed separately. (Papers contributing both benchmarks and distinct research methods are also eligible for the primary corpus.)

\begin{table}[t]
\centering
\caption{Inclusion and exclusion criteria for the primary research corpus}
\label{tab:selection_surveys}

\renewcommand{\arraystretch}{0.97}
\setlength{\tabcolsep}{3pt}
\setlength{\aboverulesep}{0.25ex}
\setlength{\belowrulesep}{0.35ex}
\footnotesize

\begin{tabularx}{\linewidth}{@{}>{\centering\arraybackslash}p{0.65cm}>{\raggedright\arraybackslash}X@{}}
\toprule
\textbf{ID} & \textbf{Inclusion criterion} \\
\midrule
\textbf{I1} & The system is LLM-based, and its primary objective is a software-development task. \\
\textbf{I2} & During software-task execution, an LLM must use workspace, tool, execution, or development-collaborator feedback to revise subsequent plans or artifacts, or to select subsequent actions. \\
\textbf{I3} & The paper presents and empirically or formally evaluates a coding-agent technique, framework, tool, intervention, or empirically observed phenomenon involving coding agents. \\
\textbf{I4} & The study evaluates a specific trustworthiness claim about coding-agent behavior or resulting software, either as its central objective or through an enabling evidential contribution. \\
\textbf{I5} & The selected report was publicly available or its acceptance was publicly verifiable between 1 January 2024 and 30 September 2026. The full text provides sufficient methodological and evaluation detail for assessment. Eligibility follows the report's availability or verifiable acceptance date, not a scheduled venue or volume year. \\
\midrule
\textbf{ID} & \textbf{Exclusion criterion} \\
\midrule
\textbf{E1} & The system lacks feedback-informed LLM adaptation during software-task execution. Static generation, independent sampling, one-way content pipelines, and training-only feedback do not establish this condition. \\
\textbf{E2} & Software development is not a substantive research objective, code is only an instrument for a non-software task, or software tasks form a small ancillary part of a mixed-domain study. \\
\textbf{E3} & The study reports only task capability or efficiency gains without evidence directly addressing a specific trustworthiness concern. \\
\textbf{E4} & The study provides no substantive empirical or formal evaluation involving a software-engineering task or environment. \\
\textbf{E5} & The item is non-scholarly, or its primary contribution is only a literature synthesis or the construction of a benchmark, dataset, or trajectory resource. \\
\bottomrule
\end{tabularx}
\end{table}

\subsection{Literature Retrieval}

We combined seed-initiated citation snowballing with a supplementary structured query over the DBLP Knowledge Graph~\cite{ley_dblp_2009}, targeted venue sweeps, and recent-work tracking. Publisher platforms, conference proceedings, preprint servers, and author project pages provided full-text access and publication-record verification.

The sources used to identify candidate studies, access full texts, and verify publication records are listed in Table~\ref{tab:literature_sources} (Appendix~\ref{app:data_extraction}).

\subsubsection{Search Strategy}
\label{subsec:search_strategy}

We initiated retrieval from a set of 17 seed papers covering repository-level issue resolution, tool-integrated development, controlled execution, and trustworthiness evaluation. Representative seeds included SWE-agent, AutoCodeRover, CodeAgent, AutoDev, and RedCode~\cite{john_yang_swe-agent_2024,zhang_autocoderover_2024,kechi_zhang_codeagent_2024,tufano_autodev_2024,guo_redcode_2024}. Seed status served only to initiate retrieval and did not determine eligibility for the primary corpus. All seed papers were assessed against the criteria in Table~\ref{tab:selection_surveys}, and benchmark-construction papers such as RedCode were retained only in the benchmark comparison collection.

Seed papers informed three search-term groups: agent, software context, and trust-related concern. Within each group, related expressions were combined with OR, while case-insensitive, word-initial prefix matching covered variant word forms. For example, \texttt{agent*} covered agent-related labels, while \texttt{secur*} and \texttt{verif*} covered security- and verification-related expressions. The trust-related groups included both property terms and associated controls, such as testing, monitoring, traceability, and recovery. Each DBLP branch query combined the agent and software-context groups with one trust-related branch using AND. Table~\ref{tab:search_strategy} in Appendix~\ref{app:data_extraction} lists the expressions and corresponding branch counts. The task and feedback conditions define eligibility rather than a requirement that every activity or tool name appear in the query. Named systems in the seed papers also served as citation-tracing anchors; they were not additional Boolean branches unless recorded in Table~\ref{tab:search_strategy}. Then, retrieved records were assessed against the selection criteria.

\subsubsection{Snowballing and Complementary Retrieval}

Following citation-snowballing guidance~\cite{wohlin_guidelines_2014}, backward tracing examined the reference lists of seed papers and eligible studies. Forward tracing identified papers citing these anchors through public citation records from OpenAlex, Semantic Scholar, and OpenCitations. Newly identified candidates entered the same screening and version-consolidation procedure, and eligible studies provided anchors for further citation tracing. Reference lists of closely related surveys (like \cite{liu_large_2026,khati_mapping_2025}) supplied additional candidates.

The citation search was complemented by the DBLP branch queries, targeted venue inspection, and recent-work tracking. The venue sweep covered ICSE, FSE, ASE, ISSTA, MSR, SANER, PLDI, OOPSLA, TOSEM, TSE, EMSE, IST, JSS, ACL, EMNLP, NeurIPS, ICML, ICLR, AAAI, KDD, USENIX Security, NDSS, CCS, IEEE S\&P, CHI, and CSCW. These complementary routes helped identify recent studies and papers that emphasized program repair, testing, code review, observability, resource scheduling, or developer collaboration rather than coding agents or trustworthiness. Records found through these routes entered the same deduplication, screening, and version-consolidation procedure. Across all retrieval routes, eligibility is assessed against the 30 September 2026 cutoff.

\subsection{Screening and Version Consolidation}

Screening proceeded in two passes. Selection outcomes are described using the record--report--study terminology of PRISMA 2020~\cite{page_prisma_2021,page_prisma_2021-1}. The seed papers and records identified through citation snowballing, DBLP branch queries, targeted venue inspection, related-survey reference lists, and recent-work tracking entered the same screening procedure. Title-and-abstract screening excluded records clearly outside the software-engineering, coding-agent, or trustworthiness boundaries. Full-text assessment then applied the criteria in Table~\ref{tab:selection_surveys}. The assessment considered the LLM's role, the action--feedback loop, the software work object, the trustworthiness property addressed, the intervention, the evaluation design, and the supporting evidence. Testing or validation studies were retained only when their observations supported a bounded trustworthiness claim. Three authors independently screened and coded each candidate and compared their labels after each pass. Disagreements over eligibility, the direct--enabling distinction, or analytical coding were resolved by consensus. Final decisions and criterion-level rationales were recorded in the decision matrix, and borderline cases were reassessed after the coding rules stabilized.

Surveys support the related-work comparison, while evaluation resources are catalogued for Section~\ref{sec:benchmarks}. Papers combining resource construction with empirical research are assessed by their central evaluated contribution. A mixed study enters the primary corpus only when that contribution satisfies all inclusion criteria.
Across all retrieval routes and snowballing iterations, duplicate records and multiple reports of the same study were matched using DOI information, normalized titles, author lists, and documented version relationships. \textit{For each study, the latest formal publication available by 30 September 2026 takes precedence. If no formal publication exists, we then consider the latest accepted manuscript, or, if none is available, the latest research preprint available by that date.} Specifically, the selected report date follows verified online publication, documented acceptance, or the public revision date of the available accepted manuscript or preprint. Furthermore, calendar-quarter assignments use this date when its precision permits; year-only dates remain unassigned to a quarter, and scheduled conference dates do not replace report-availability dates.

\begin{figure*}[t]
    \centering
    \includegraphics[width=0.38\textwidth]{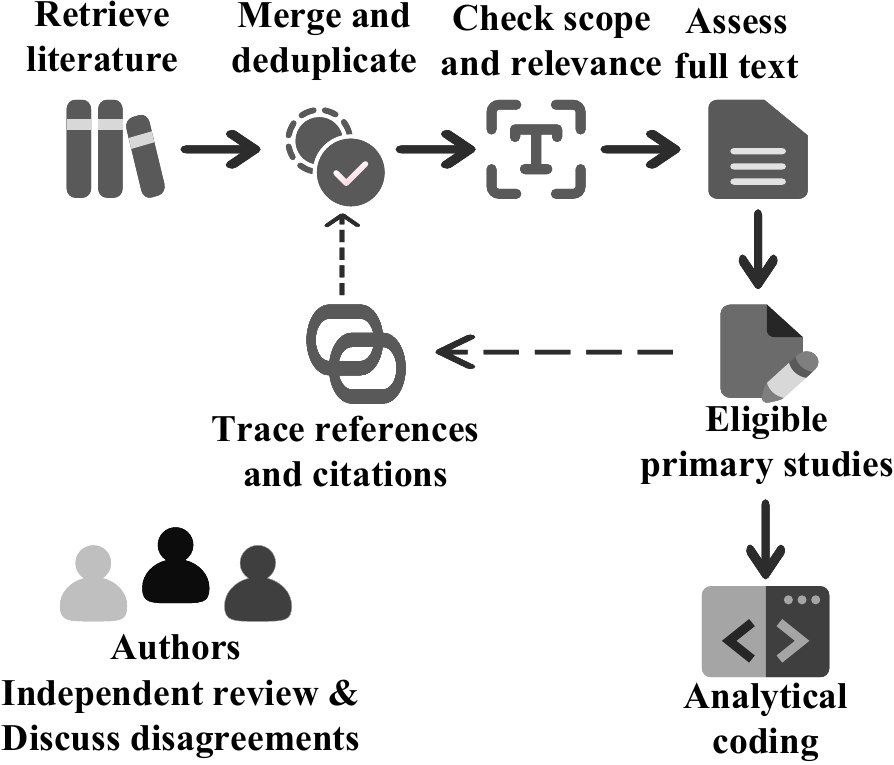}
    \caption{Literature retrieval, screening, and selection for the primary corpus}
    \label{fig:screening_cycle}
    \begin{minipage}{0.95\textwidth}
\footnotesize
\raggedright
\textit{Note.} The authors retrieve literature, merge the results, and remove duplicates before screening records for scope and relevance. They then assess the full texts and code the studies that meet the inclusion criteria. Three authors review records independently and discuss disagreements. The dashed loop shows how tracing references and citations of eligible studies brings additional candidates into the same screening process.
\end{minipage}
\end{figure*}

The final eligibility assessment covered 645 consolidated candidates. Of these, screening excluded 297 under the selection criteria. Meanwhile, 4 resource-centered papers entered the comparison collection. As a result, the frozen primary corpus comprises 344 studies: 232 direct studies and 112 enabling studies. We also compiled 842 adjacent and background records to support screening and related-work analysis.
All data about the studies and screening records are available in our online catalogue.\footnote{\url{https://wangzm600-creator.github.io/trustworthy-coding-agent-catalogue/}} 
Figure~\ref{fig:screening_cycle} and Table~\ref{tab:corpus_composition} summarize these 
outcomes. In addition, Appendix~\ref{app:corpus_index} lists the retained studies and their primary assignments.

\begin{table}[t]
\centering
\caption{Candidate selection and primary-corpus composition}
\label{tab:corpus_composition}
\footnotesize
\renewcommand{\arraystretch}{0.97}
\setlength{\aboverulesep}{0.25ex}
\setlength{\belowrulesep}{0.35ex}
\begin{tabularx}{\linewidth}{@{}Xr@{}}
\toprule
\textbf{Screening outcome} & \textbf{$n$} \\
\midrule
Consolidated candidates assessed & 645 \\
Excluded by selection criteria & 297 \\
Assigned to the resource comparison collection & 4 \\
\midrule
\textbf{Retained primary studies} & \textbf{344} \\
Direct trustworthiness studies & 232 \\
Trustworthiness-enabling studies & 112 \\
\bottomrule
\end{tabularx}
\end{table}

\subsection{Data Extraction and Analytical Coding}

Each included study was coded using the fields in Table~\ref{tab:data_extraction} (Appendix~\ref{app:data_extraction}). Descriptive and evidential fields were recorded before taxonomy assignment so that eligibility did not depend on a provisional category. The trustworthiness relation was then recorded as direct or enabling. The coding protocol assigns each study a primary lifecycle stage and trustworthiness property according to its central, directly evaluated contribution. Other substantively addressed stages and properties are recorded as secondary tags, together with affected objects, agent capabilities, and mechanisms. Quantitative distributions count each study once under its primary lifecycle--property assignment. For empirical studies, the lifecycle assignment follows the development activity being examined.

Synthesis compared each trust claim with the intervention and evidence used to support it. The analysis examined whether the evaluation exercised the claimed behavior, whether the metric matched the protected property, and whether the conclusion remained within the observed conditions. Claims about requirement satisfaction, safe execution, privacy, robustness, or vulnerability absence required an oracle or supporting analysis matched to the protected property; aggregate task success alone was insufficient. The direct--enabling relation was retained as descriptive metadata and was not used to weight studies.

\subsection{Corpus Overview}

The primary corpus comprises 344 studies, of which 176 (51.2\%) had a formal publication or verifiable acceptance by 30 September 2026. The annual and venue distributions, together with the report-date conventions, are provided in Appendix~\ref{app:corpus_overview}.


\providecommand{\chapterinsight}[1]{%
  \par\medskip
  \noindent
  \begin{minipage}{\linewidth}
    \textcolor{black!45}{\rule{1.6cm}{0.45pt}}
    \par\vspace{0.2em}
    \small
    \textbf{Insight.} #1
  \end{minipage}
  \par\medskip
}

\section{Trustworthiness Across the Software Lifecycle}
\label{sec:trustworthiness}

\subsection{Analytical Framework}
\label{subsec:taxonomy_overview}

This section organizes the literature through a lifecycle-oriented framework with the software development lifecycle (SDLC) as its primary axis and trustworthiness properties as an orthogonal axis. The lifecycle axis follows coding agents' work on target software, rather than the development lifecycle of the coding-agent system itself. Within these activities, agent architectures and controls are examined as mechanisms and operating conditions. This lifecycle axis comprises five stages: requirement and intent, design and architecture, implementation, verification and testing, and retrospect and iteration. These stages draw on software-process guidance~\cite{international_organization_for_standardization_systems_2026} and prior work on LLM-based agents' development activities~\cite{jin_llms_2024,liu_large_2026,he_llm-based_2025}. The property axis comprises six categories adapted from Yu et al.'s agent-oriented taxonomy~\cite{yu_survey_2025}: safety, privacy, truthfulness, fairness, robustness, and Others. The property categories are operationalized for coding-agent actions, repository context, development feedback, and resulting software artifacts. The Others category is reserved for focal claims not adequately captured by the other five properties; its assignment rules are detailed in Section~\ref{subsec:others}.

Each primary study is assigned to one SDLC $\times$ property cell according to its central evaluated trustworthiness contribution. Mechanisms are analyzed separately from the two framework axes, and each study receives one primary mechanism for non-overlapping counts. Appendix~\ref{app:corpus_index} reports the primary-cell assignment of all 344 studies.

\subsection{Software Development Lifecycle}
\label{subsec:lifecycle_axis}

The lifecycle axis comprises five recurring software-development activities: requirement and intent, design and architecture, implementation, verification and testing, and retrospect and iteration. These categories represent analytical activities rather than a prescribed sequence; software lifecycle processes may be applied concurrently, iteratively, and recursively~\cite{international_organization_for_standardization_systems_2026}. Each study is assigned to the activity in which its central trustworthiness contribution is directly evaluated. Studies spanning several activities are counted once under this primary assignment, while other substantively addressed activities are retained as secondary tags. Table~\ref{tab:lifecycle_definitions} reports the assignment boundaries and primary-corpus coverage.

The activity-based axis also distinguishes the trust conditions established upstream from the evidence produced later in development. A passing test establishes only the behavior exercised by its oracle~\cite{barr_oracle_2015}. Accordingly, requirements and design establish what should be built and under which authority constraints, whereas implementation, verification and testing, and retrospect and iteration govern how those obligations are realized, checked, and revised.

\begin{table*}[hbt]
\centering
\caption{Lifecycle-stage boundaries and primary-corpus coverage}
\label{tab:lifecycle_definitions}
\vspace*{-1em}
\begingroup
\fontsize{8}{8.8}\selectfont
\setlength{\tabcolsep}{3pt}
\renewcommand{\arraystretch}{0.97}
\setlength{\aboverulesep}{0.25ex}
\setlength{\belowrulesep}{0.35ex}
\begin{tabularx}{\linewidth}{@{}>{\raggedright\arraybackslash}p{0.17\linewidth}r>{\raggedright\arraybackslash}p{0.31\linewidth}>{\raggedright\arraybackslash}X@{}}
\toprule
\textbf{Lifecycle stage}
&
\textbf{$n$}
&
\textbf{Primary-assignment boundary}
&
\textbf{Illustrative work}
\\
\midrule

\textbf{Requirement and intent}
&
6
&
Establishing or checking intended behavior, task constraints, delegated authority, or whether an agent should proceed.
&
Permission-boundary inference~\cite{yan_coding_2026} derives task-specific read, write, and execute permissions. Action-necessity research~\cite{gloaguen_coding_2026} examines whether agents recognize already-resolved issues and refrain from unnecessary code changes.
\\

\addlinespace[0.08em]

\textbf{Design and architecture}
&
4
&
Specifying, exposing, or revising the target software's components, interfaces, dependencies, or architectural constraints.
&
Collaborative C4 agents~\cite{szczepanik_collaborative_2025} generate context, container, and component views from requirements, with structural and consistency checks. MAAD~\cite{li_maad_2025} retrieves architectural knowledge to guide component decomposition, interface design, and architecture documentation.
\\

\addlinespace[0.08em]

\textbf{Implementation}
&
169
&
Creating or modifying persistent software state, or constraining the actions that directly produce those changes.
&
RepairAgent~\cite{islem_bouzenia_repairagent_2025} uses repository inspection and test feedback to revise candidate patches. RefAgent~\cite{khouloud_oueslati_refagent_2026} coordinates planning, code transformation, compilation, and testing to iteratively refine software refactorings.
\\

\addlinespace[0.08em]

\textbf{Verification and testing}
&
98
&
Constructing or applying independent checks of agent behavior, software artifacts, or claimed results.
&
Fixpad++~\cite{mustafa_ozkan_ir_fixpad_2026} reproduces GUI crashes and replays recorded interaction sequences on patched versions. ExecutionAgent~\cite{islem_bouzenia_you_2025} adapts project installation, build commands, and test execution using repository information and tool feedback.
\\

\addlinespace[0.08em]

\textbf{Retrospect and iteration}
&
67
&
Inspecting, explaining, contesting, or revising ongoing or completed work and its development trajectory.
&
Software Delegation Contracts~\cite{schmalbach_software_2026} organize task scope, authority, software changes, and validation evidence into reviewable work packages. Process-oriented error analysis~\cite{zhi_chen_beyond_2026} examines execution trajectories to characterize errors and their persistence or recovery.
\\

\bottomrule
\end{tabularx}
\par\vspace{0.12em}
\noindent{\scriptsize\raggedright
Lifecycle stages describe work on the target software. Each study contributes one primary assignment; substantive cross-stage contributions are retained as secondary tags.
\par}
\endgroup
\end{table*}

Table~\ref{tab:lifecycle_definitions} also shows the distribution of primary lifecycle assignments. Implementation, verification and testing, and retrospect and iteration account for 334 of the 344 studies (97.1\%). Requirement and intent and design and architecture together account for 10 (2.9\%).

\subsection{Trustworthiness Properties}
\label{subsec:property_axis}

This survey analyzes coding-agent trustworthiness along six dimensions adapted from Yu et al.~\cite{yu_survey_2025}: safety, privacy, truthfulness, fairness, robustness, and Others. Table~\ref{tab:property_definitions} summarizes how each dimension is applied to coding-agent studies, and  shows uneven primary coverage. Truthfulness accounts for 166 studies, robustness for 79, safety for 65, and Others for 29. Privacy and fairness account for three and two studies, respectively.

\begin{table}[t]
\centering
\caption{Trustworthiness properties and primary-corpus coverage}
\label{tab:property_definitions}
\vspace*{-1em}
\begingroup
\fontsize{8}{8.8}\selectfont
\setlength{\tabcolsep}{3pt}
\renewcommand{\arraystretch}{0.9}
\setlength{\aboverulesep}{0.25ex}
\setlength{\belowrulesep}{0.35ex}
\begin{tabularx}{\linewidth}{@{}>{\raggedright\arraybackslash}p{0.140\linewidth}>{\raggedleft\arraybackslash}p{0.04\linewidth}>{\raggedright\arraybackslash}p{0.350\linewidth}>{\raggedright\arraybackslash}X@{}}
\toprule
\textbf{Property} & \textbf{$n$} & \textbf{Protected claim} & \textbf{Coding-agent concerns} \\
\midrule
\textbf{Safety} & 65 & Preventing harmful or unauthorized actions and exploitable software changes. & Unsafe commands, workspace damage, insecure patches, prompt injection, privilege violations, and containment failures. \\
\addlinespace[0.08em]
\textbf{Privacy} & 3 & Limiting access to, exposure of, and disclosure of protected information. & Repository contents, credentials, personal data, code transfer, information flows, retention, and selective disclosure. \\
\addlinespace[0.08em]
\textbf{Truthfulness} & 166 & Maintaining correspondence to task intent, repository facts, specifications, and execution evidence. & Requirement fidelity, grounded plans, semantically correct changes, valid tests, supported completion claims, and code--trace consistency. \\
\addlinespace[0.08em]
\textbf{Fairness} & 2 & Avoiding unjustified disparities in benefits, errors, resources, access, or participation. & Language and ecosystem disparities, tenant-level resource allocation, group-related software bias, contributor participation, and review burden. \\
\addlinespace[0.08em]
\textbf{Robustness} & 79 & Preserving bounded task behavior under perturbation, environmental change, partial failure, and recovery. & Configuration sensitivity, context loss, tool and build failures, state divergence, repeated-run instability, and recovery after disruption. \\
\addlinespace[0.08em]
\textbf{Others} & 29 & Addressing focal claims about transparency, explanation, accountability, ethics, traceability, or human control. & Inspectable decisions, diagnostic explanations, provenance, reviewability, governance compliance, responsibility, and bounded delegation. \\
\bottomrule
\end{tabularx}
\par\vspace{0.12em}\noindent{\scriptsize\raggedright Property labels follow the agent-oriented taxonomy~\cite{yu_survey_2025}. The coding-agent scope applies to both agent actions and resulting software; mechanisms are coded separately.\par}
\endgroup
\end{table}

\subsubsection{Other Trustworthiness Concerns}
\label{subsec:others}

The Others category covers focal trustworthiness claims that do not fall under safety, privacy, truthfulness, fairness, or robustness. Following Yu et al.~\cite{yu_survey_2025}, we distinguish transparency, explainability, accountability, and ethics. For coding-agent research, we also distinguish traceability and auditability~\cite{chen_tracedev_2026} from controllability~\cite{wannita_takerngsaksiri_human---loop_2025}. Table~\ref{tab:others_synthesis} in Appendix~\ref{app:others_concerns} gives a guiding question and representative evidence for each concern. A study is assigned to Others when that concern is its primary evaluated claim; an explanation, trace, or approval step that principally supports another property is instead coded as a mechanism or secondary tag.

\subsection{Trustworthiness Research Across Lifecycle Stages}
\label{subsec:cross_axis_synthesis}

The lifecycle-oriented synthesis locates each study by the software-development activity associated with its central evaluated contribution. It includes both interventions and observational analyses. Each stage is examined across all six properties, providing a common structure for comparing upstream assumptions, state-changing actions, validation, and review.

\begin{figure*}[t]
    \centering
    \includegraphics[width=0.6\textwidth]{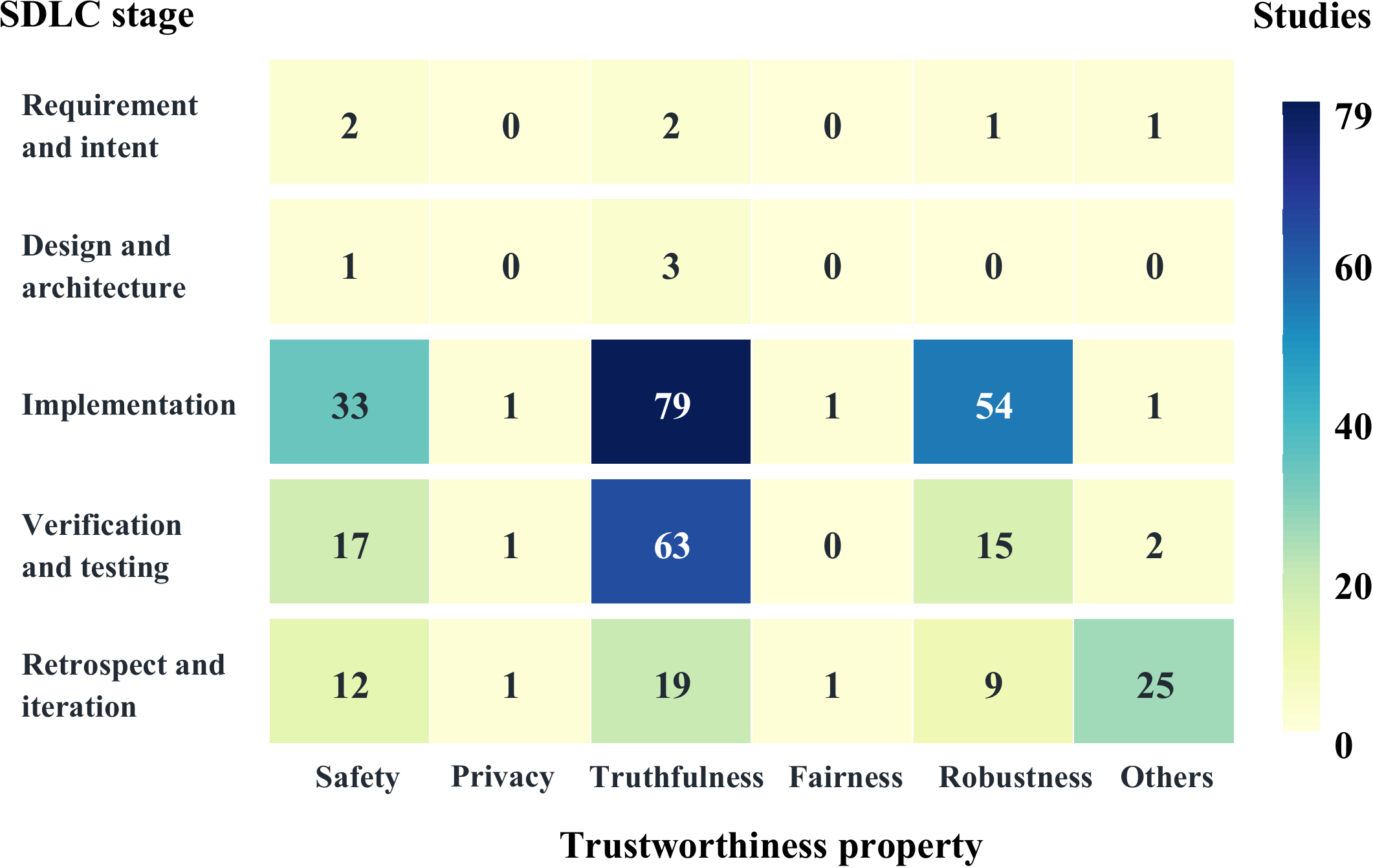}
    \vspace*{-1em}
    \caption{Coverage of the lifecycle-oriented framework}
    \label{fig:lifecycle_attribute_matrix}
\end{figure*}

Figure~\ref{fig:lifecycle_attribute_matrix} reports all 30 lifecycle--property intersections. Reading across a row shows which claims have been studied at one development stage; reading down a column shows how research on one property is distributed across the lifecycle. Section~\ref{subsec:cross_axis_patterns} interprets the sparse and zero-valued intersections in detail.

The following subsections trace the literature across the software lifecycle, from requirement and intent through retrospect and iteration. In each stage, the six trustworthiness properties provide a consistent basis for examining the distribution of research attention and evidential support, revealing areas of concentrated inquiry and concerns that remain underexplored or weakly supported.

\subsubsection{Requirement and Intent}
\label{subsec:stage_requirement}

Requirement and intent concerns establishing or checking the requested outcome, task constraints, affected stakeholders, and delegated authority. These decisions provide the reference for subsequent planning, implementation, and testing~\cite{boehm_software_2005}.

The retained studies examine delegated authority, action necessity, clarification, persona refinement, and collaborative planning. Permission-boundary inference~\cite{yan_coding_2026} and approval-scope analysis~\cite{zhang_agent_2026} address delegated authority. Further studies check whether a reported issue still requires a change~\cite{gloaguen_coding_2026}, elicit missing information~\cite{edwards_ask_2026}, refine software personas through collaborator critique~\cite{mohammad_hossein_amini_agentic_2026}, and support collaborative planning~\cite{bui_llm-based_2025}. This stage concerns establishing task constraints; applying them during development is discussed under implementation (Section~\ref{subsec:stage_implementation}).

Table~\ref{tab:requirement_stage_synthesis} in Appendix~\ref{app:stage_evidence} summarizes these studies' claims and reported evidence.

\chapterinsight{Requirement-stage studies make task assumptions, delegated authority, and the grounds for action more explicit. Connecting these decisions to subsequent changes and validation would show whether they continue to guide development.}

\subsubsection{Design and Architecture}
\label{subsec:stage_design}

The design-and-architecture stage concerns how coding agents specify, represent, or deliberately revise the structure of the target software. This includes components, interfaces, dependencies, information flows, and responsibility allocation. A study is assigned here when that structure, or evidence about it, is its central evaluated contribution.

The retained studies make target-software structures and design constraints explicit. Collaborative architecture approaches~\cite{szczepanik_collaborative_2025}, \cite{li_maad_2025} construct and refine architectural representations, while a specification-first case study~\cite{abenhaim_specification-first_2026} examines a repository-wide structural change. These contributions concern the target software rather than the internal role structure of the coding-agent system.

Table~\ref{tab:design_stage_synthesis} in Appendix~\ref{app:stage_evidence} summarizes the design-stage claims and evidence in the primary corpus. Primary assignments cover safety and truthfulness; with none for privacy, fairness, robustness, or Others.

\chapterinsight{Design-stage studies check architectural representations, requirement--design agreement, and selected structural safety changes. Linking these checks to the resulting code would clarify whether design constraints remain satisfied through implementation.}

\subsubsection{Implementation}
\label{subsec:stage_implementation}

Implementation is the most extensively studied lifecycle stage. Coding agents translate requirements and design decisions into persistent changes to files and dependencies, then use tool feedback to revise their work. Research concentrates on safety, truthfulness, and robustness, whereas privacy and fairness receive less attention. 

Safety work addresses generated software and tool-mediated actions. AutoSafeCoder~\cite{nunez_autosafecoder_2024} combines artifact checks with corrective feedback, while PATCHAGENT~\cite{zheng_yu_patchagent_2025} produces security-oriented repairs. ActPlane~\cite{zheng_actplane_2026} enforces operating-system policies during execution. Truthfulness work includes repository repair~\cite{islem_bouzenia_repairagent_2025}, specification-constrained generation~\cite{zihan_liu_agents4plc_2024}, and ContextCov's executable checks of repository instructions~\cite{sharma_contextcov_2026}, which return violation feedback before non-compliant changes are finalized.

Robustness studies examine planner--coder discrepancies~\cite{lyu_understanding_2026} and persistent constraints~\cite{zhang_guardrails_2026}. Some other studies such as ECCC~\cite{haoqi_he_eccc_2025} and SAGA~\cite{guo_saga_2026} pay attention to repository disclosure through edge-side code cloaking, and conditional fair-share scheduling with a substantial software workload. Furthermore, community contribution-rule research~\cite{wenhao_yang_first_2026} examines disclosure, required checks, and preservation of human control.

Table~\ref{tab:implementation_stage_synthesis} in Appendix~\ref{app:stage_evidence} relates these approaches to their reported evidence. Artifact checks, observed actions, recovery, disclosure controls, and workflow allocation support different claims.

\chapterinsight{Implementation research addresses both the software changes agents produce and the tool actions used to produce them. Safety, truthfulness, and robustness dominate the primary assignments, while privacy and fairness receive much less attention.}

\subsubsection{Verification and Testing}
\label{subsec:stage_verification}

Verification and testing concerns the construction or independent application of tests, analyses, and formal checks. A study is assigned here when this checking activity is its central evaluated contribution, rather than one step in an end-to-end generation or repair workflow. Primary assignments cover five trustworthiness categories; none is assigned to fairness. The evidence includes executable tests, program analyses, security probes, mutation-based techniques, specifications, and formal verification.

Safety studies inspect vulnerabilities and security-relevant behavior through detection and execution-grounded checks~\cite{zihan_wu_mulvul_2026}, \cite{jugal_gajjar_verify_2026}. Truthfulness studies check changes against executable behavior or repository-grounded criteria, including independent patch verification~\cite{mustafa_ozkan_ir_fixpad_2026} and contextual rubrics~\cite{mohit_raghavendra_agentic_2026}. Robustness studies address heterogeneous test execution~\cite{islem_bouzenia_you_2025} and scenario-dependent planning failures~\cite{wohao_zhang_asth_2026}.

Privacy work includes Argus~\cite{wang_bin_argus_2026}, which detects sensitive repository items using content and project-reference relationships. AutoCodeSherpa~\cite{kang_autocodesherpa_2026}, assigned to Others, expresses bug and patch behavior through executable symbolic conditions. Fairness has no primary assignment in this stage.

Table~\ref{tab:verification_stage_synthesis} in Appendix~\ref{app:stage_evidence} summarizes the representative approaches and their reported evidence.

\chapterinsight{Verification studies examine patch behavior, vulnerabilities, sensitive information, execution stability, and diagnostic explanations against distinct reference criteria. These checks differentiate successful execution from satisfaction of the specific requirement, security condition, or behavioral obligation under examination.}

\subsubsection{Retrospect and Iteration}
\label{subsec:stage_review}

Retrospect and iteration examines how agent-authored work and its development trajectory can be inspected, challenged, corrected, and integrated. Primary assignments cover code review, trajectory analysis, human intervention, and field observations. Others and truthfulness have the largest counts in this stage, followed by safety and robustness. Privacy and fairness each have one primary study.

Table~\ref{tab:review_stage_synthesis} in Appendix~\ref{app:stage_evidence} summarizes the representative approaches and evidence reported across the six trustworthiness categories.
Studies in Others examine reviewability and oversight. Delegation contracts~\cite{schmalbach_software_2026} structure evidence bundles, while AgentSight~\cite{zheng_agentsight_2025} links intentions with observed system actions. Truthfulness studies examine patch characteristics~\cite{chen_evaluating_2024} and developer--agent misalignment~\cite{tang_how_2026}. Robustness work analyzes execution errors~\cite{zhi_chen_beyond_2026} and causal failure propagation~\cite{lyu_cam_2026}.

Review-stage safety work examines agent-authored security changes~\cite{siddiq_security_2026} and sabotage detection~\cite{ye_coding_2026}. Confidential review~\cite{zhao_skill-as-api_2026} and contributor-ecosystem analysis~\cite{zhang_augmentation_2026} address privacy and fairness, respectively. These studies concern inspection and integration of agent-authored work, rather than task completion alone.

\chapterinsight{Review-stage studies examine how agent actions, software changes, and integration outcomes can be inspected and corrected. Their findings distinguish the availability of reviewable records from evidence that oversight detects failures or leads to intervention.}

\subsection{Cross-Axis Patterns and Research Gaps}
\label{subsec:cross_axis_patterns}

The cross-axis analysis examines how research is distributed across lifecycle stages and trustworthiness properties. Of the 30 intersections, 7 have no primary assignment and 12 contain one or two studies. Table~\ref{tab:sparse_gaps} in Appendix~\ref{app:cross_axis_coverage} gives the full distribution and details the seven intersections without a primary assignment. Evidence was examined through claim--oracle alignment, source independence, controlled comparisons, uncertainty reporting, and transfer or field observations where available.

Privacy has one primary study in each of implementation, verification and testing, and retrospect and iteration, but none in requirement and intent or design and architecture. The other five zero-valued intersections concern fairness, robustness, or Others (Appendix~\ref{app:cross_axis_coverage}). These counts refer to the studies' primary lifecycle--property assignments. Secondary tags retain cross-stage and cross-property contributions without increasing the counts. Section~\ref{sec:benchmarks} examines the complementary coverage of evaluation resources.

\keyfinding{1}{Research distribution}{Implementation, verification and testing, and retrospect and iteration account for 334 of the 344 primary assignments. Requirements and design receive much less attention, while privacy and fairness remain sparsely represented across the lifecycle.}

\subsection{Mechanisms for Establishing Trustworthiness}
\label{subsec:trustworthiness_mechanisms}

The preceding analysis identifies what each study seeks to protect and where its primary contribution lies in the software-development lifecycle. This subsection addresses a different question: \emph{how is the corresponding trustworthiness claim established or assessed?}
The eight families group the interventions and assessment procedures recorded in Table~\ref{tab:data_extraction} by their principal role: grounding inputs, coordinating work, constraining execution, making behavior inspectable, checking results, adapting to failure, supporting human control, or auditing observed practice. Table~\ref{tab:trustworthiness_mechanisms} in Appendix~\ref{app:mechanism_families} reports the study counts, representative approaches, and evidence for each family. A family describes how a contribution supports a claim, not which property it establishes: artifact checking, for example, addresses security in AutoSafeCoder~\cite{nunez_autosafecoder_2024} and specification conformance in Agents4PLC~\cite{zihan_liu_agents4plc_2024}.

Each study is assigned one primary mechanism according to the intervention that most directly supports its focal claim. Architecture alone is insufficient for assigning a study to structured planning and coordination. Role separation, staged hand-offs, or independent responsibilities must constitute the trust-relevant intervention. If the principal safeguard is testing, confinement, monitoring, recovery, or review, the study is assigned to that mechanism instead. Observational studies of deployed agents, trajectories, pull requests, and stakeholder outcomes are classified as empirical auditing and field validation because they provide evidence about trustworthiness without introducing a direct control.

In this survey, recovery denotes using observed failure to revise an action, state, or strategy and then revalidate the result; merely resampling a candidate is coded as retry rather than recovery.

\begin{figure*}[!hbt]
    \centering
    \includegraphics[width=0.66\textwidth]{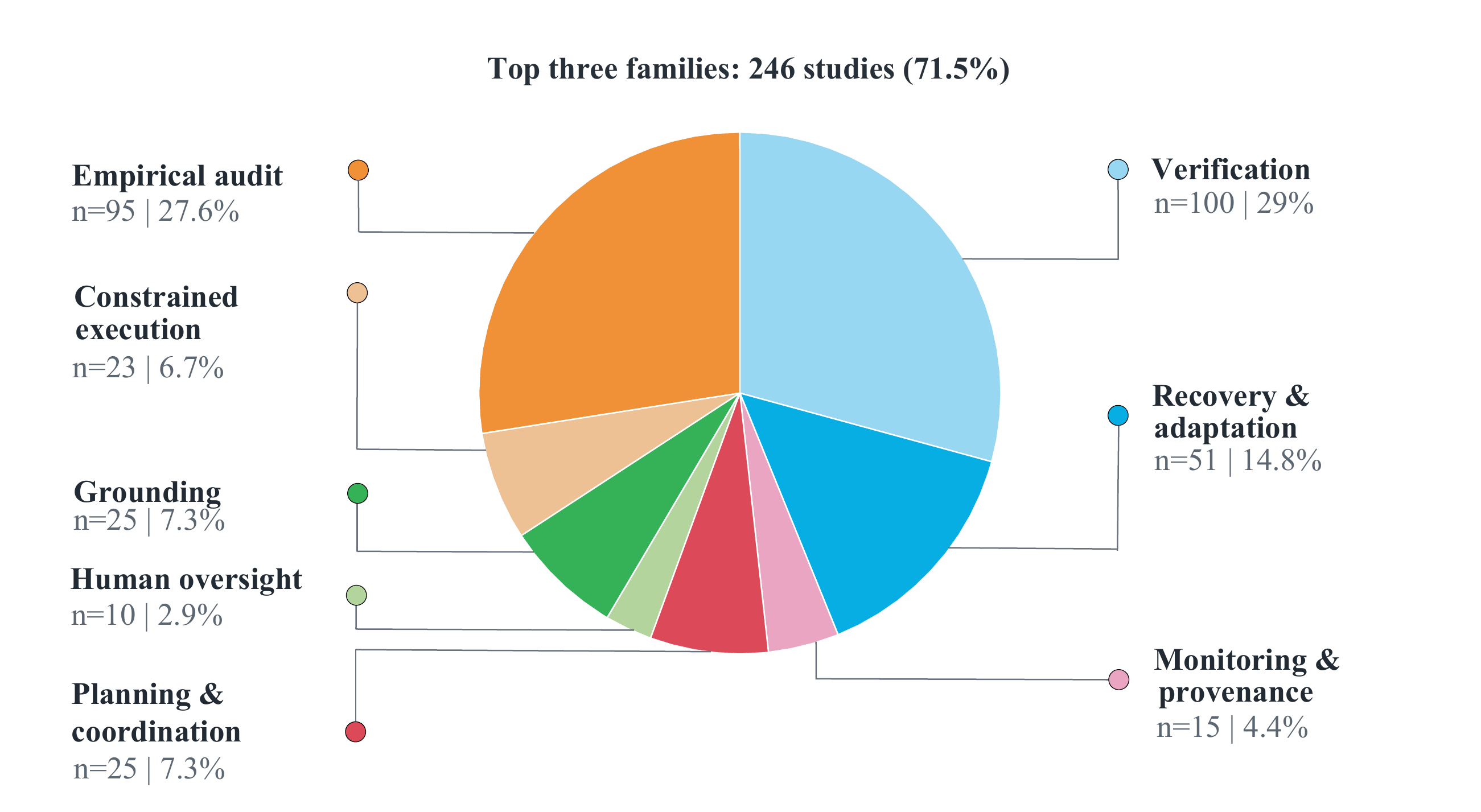}
    \vspace*{-1em}
    \caption{Distribution of primary mechanism families}
    \label{fig:mechanism_concentration}
\end{figure*}

Figure~\ref{fig:mechanism_concentration} summarizes the primary mechanism assignments. Executable and formal verification (100 studies), empirical auditing and field validation (95), and feedback-driven recovery and adaptation (51) are the three largest families.

Appendix~\ref{app:mechanism_examples} illustrates the eight families, including secondary mechanisms that do not change a study's primary assignment.

\begin{figure*}[!ht]
    \centering
\includegraphics[width=0.68\textwidth,pagebox=cropbox]{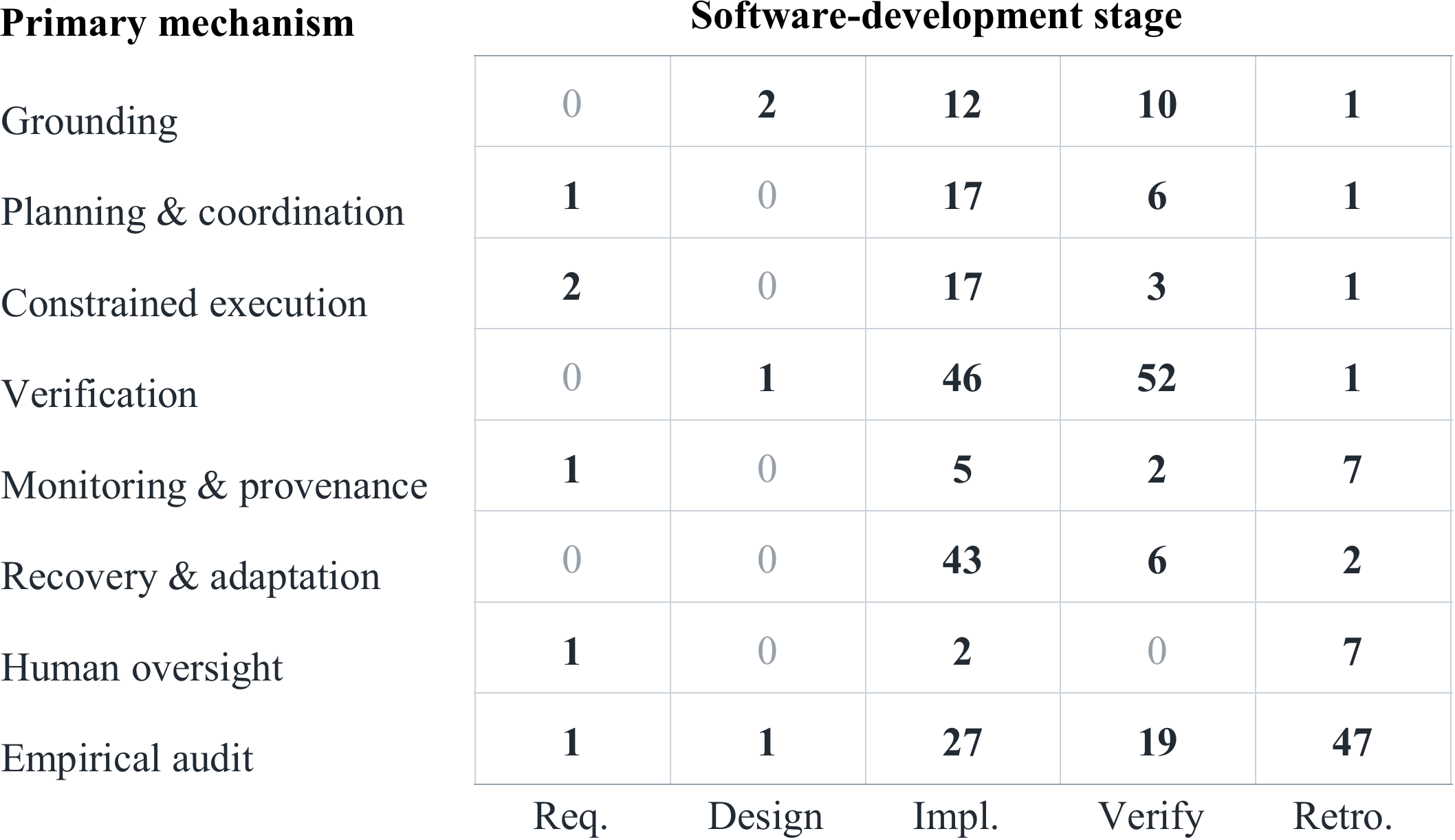}
    \caption{Primary mechanisms across lifecycle stages}
    \label{fig:mechanism_by_sdlc}
\end{figure*}

Figure~\ref{fig:mechanism_by_sdlc} shows the distribution of primary mechanisms across lifecycle stages. Executable and formal verification is most frequent in verification and testing, feedback-driven recovery in implementation, and empirical auditing in retrospect and iteration. Each study is counted under its primary mechanism rather than every mechanism present in its system.

\begin{figure}[!ht]
    \centering
\includegraphics[width=0.68\textwidth,pagebox=cropbox]{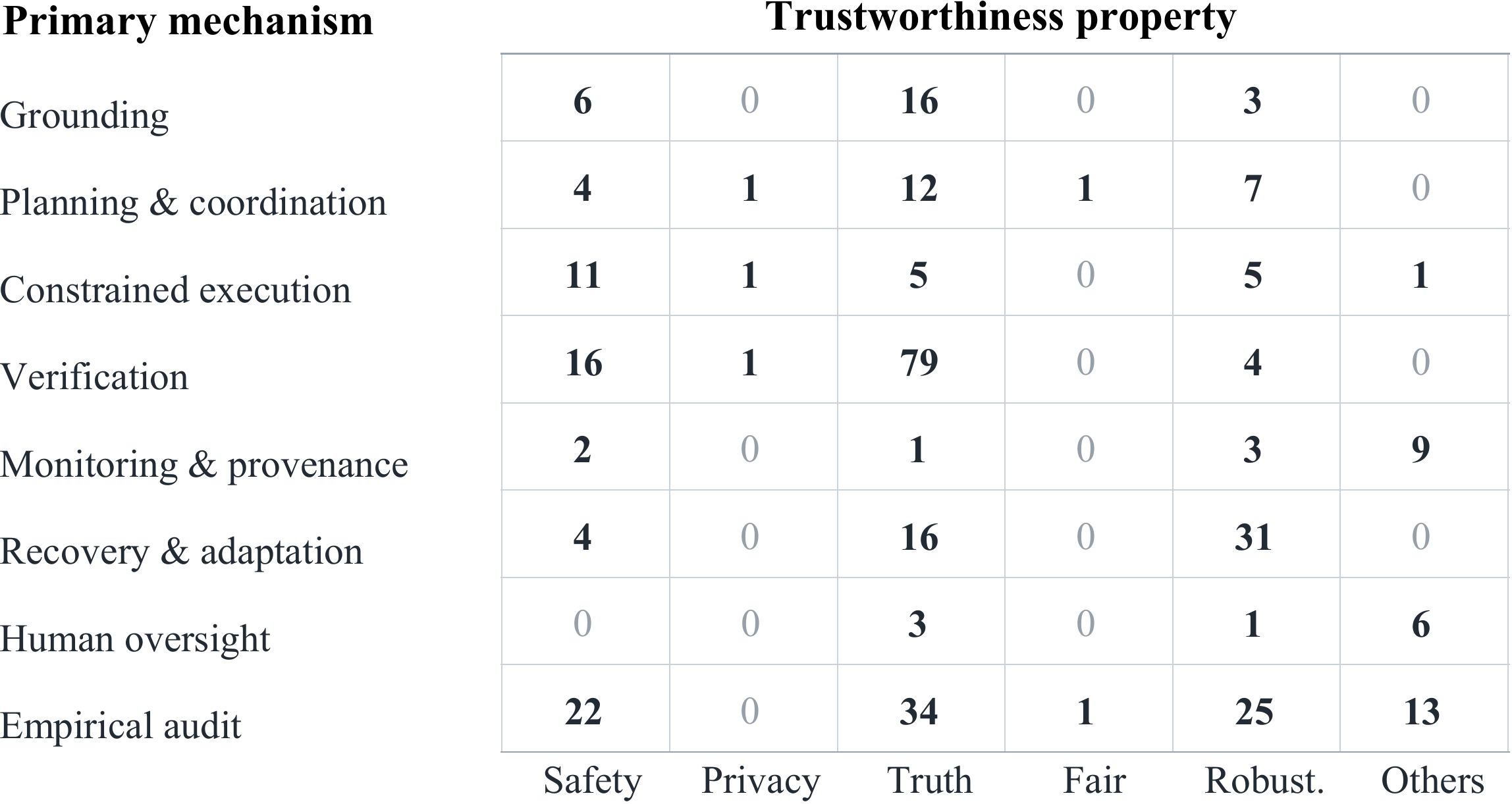}
    \caption{Primary mechanisms across trustworthiness properties}
    \label{fig:mechanism_by_property}
\end{figure}

Figure~\ref{fig:mechanism_by_property} compares primary mechanism assignments across trustworthiness properties. Verification is prominent in truthfulness, recovery in robustness, and empirical auditing in safety and Others. Privacy and fairness have too few primary studies for a comparable distributional pattern.

The mechanism views should be interpreted together with the preceding cross-axis analysis. A mechanism describes an intervention or evidential strategy rather than the property it proves. Tests support only the obligations encoded by their oracles. Traces support accountability only when they are complete, attributable, and usable for review. Recovery supports robustness only when the revised action remains faithful to the original requirement and within safety constraints. Trustworthiness therefore depends on alignment among the protected claim, lifecycle location, intervention, observable evidence, and boundary of the resulting inference.

\keyfinding{2}{Mechanism specialization}{Verification and empirical auditing account for 195 of the 344 primary mechanism assignments (56.7\%). Across stages, verification dominates verification and testing (52/98) and leads implementation (46/169), recovery concentrates overwhelmingly in implementation (43/51), and empirical auditing dominates retrospect and iteration (47/67).}

\subsection{Analysis Summary}
\label{subsec:trustworthiness_summary}

This section organized the 344 primary studies through a lifecycle-oriented framework that combines five software-development stages with six trustworthiness categories. The analysis first defined the two axes and the study-assignment rules, and then synthesized the research within each lifecycle--property intersection. It subsequently examined cross-stage and cross-property coverage and classified the engineering mechanisms used to establish or assess trustworthiness claims. Section~\ref{sec:benchmarks} builds on this structure by analyzing benchmark resources through their tasks, observables, oracles, and metrics.

\section{Benchmarks and Trustworthiness Evaluation}
\label{sec:benchmarks}

\providecommand{\evaluationtakeaway}[1]{%
  \par\medskip
  \noindent
  \begin{minipage}{\linewidth}
    \textcolor{black!45}{\rule{1.6cm}{0.45pt}}
    \par\vspace{0.2em}
    \small
    \textbf{Evaluation takeaway.} #1
  \end{minipage}
  \par\medskip
}
This section traces the development of coding-agent evaluation, summarizes benchmark patterns in the primary corpus, and examines how evaluation protocols support lifecycle--property claims. Representative resources and their scoring rules are detailed in Appendices~\ref{app:benchmark_resources} and~\ref{app:benchmark_scoring}. Papers whose principal contribution is resource construction are analyzed separately from the 344 primary studies, while papers with a distinct qualifying research contribution may also enter the primary corpus.

\subsection{From Code Capability to Agentic Evaluation}
\label{subsec:benchmark_progression}

Early code benchmarks assess bounded tasks, from short programs and competition problems to data-science code, class-level generation, and broader code tasks~\cite{chen_evaluating_2021,austin_program_2021,hendrycks_measuring_2021,li_competition-level_2022,lai_ds-1000_2023,du_classeval_2023,lu_codexglue_2021}. Later suites strengthen functional tests, refresh tasks, increase instruction and API complexity, or isolate execution reasoning~\cite{liu_is_2023,jain_livecodebench_2024,zhuo_bigcodebench_2025,gu_cruxeval_2024}. Other resources broaden coverage across programming languages and natural-language formulations~\cite{cassano_multipl-e_2022,zheng_codegeex_2023,khan_xcodeeval_2024,peng_humaneval-xl_2024,raihan_mhumaneval-multilingual_2025}. Despite these advances, evaluation remains centered mainly on final predictions or artifacts rather than persistent project state, tool actions, or execution trajectories.

Repository-level and interactive resources introduce these additional contexts in different ways. RepoBench and CrossCodeEval examine repository context and cross-file completion~\cite{liu_repobench_2024,ding_crosscodeeval_2023}; DevEval addresses repository-level generation, CanItEdit evaluates instruction-guided editing, and InterCode provides interactive execution feedback~\cite{li_deveval_2024,cassano_can_2023,yang_intercode_2023}. SWE-bench further frames evaluation as issue resolution in a version-controlled repository and judges candidate patches through executable regression tests~\cite{jimenez_swe-bench_2024}.

Recent benchmarks broaden the software work under evaluation to feature implementation, evolution-aware generation, project-level generation, and performance optimization~\cite{li_fea-bench_2025,zheng_humanevo_2025,liu_projecteval_2025,shetty_gso_2025}. Other resources cover real freelance work, difficult long-horizon issues, requirements-driven development, and research-extension tasks~\cite{samuel_miserendino_swe-lancer_2025,deng_swe-bench_2025,liu_e2edev_2026,edwards_rexbench_2026}. In parallel, SWE-bench Live and SWE-rebench support continuously refreshed executable tasks~\cite{zhang_swe-bench_2025,badertdinov_swe-rebench_2025}, and Multi-SWE-bench broadens programming-language coverage~\cite{zan_multi-swe-bench_2025}. SWE-Bench++ converts live pull requests into executable multilingual tasks~\cite{wang_swe-bench_2025}, whereas SWE-smith synthesizes Python software-engineering tasks at scale, primarily for agent training~\cite{yang_swe-smith_2025}.

Greater task and environment realism does not automatically provide broader evidence of trustworthiness. Passing a benchmark harness does not guarantee agreement with additional developer tests or expected behavior~\cite{wang_are_2025}. OpenAI's analysis of SWE-bench Verified~\cite{noauthor__2026} also notes that test expectations may not fully align with task descriptions. Outcome-only scores may miss process defects and differences in control preservation that trajectory analysis can reveal~\cite{jiawei_he_procctrlbench_2026}. 

Appendix~\ref{app:benchmark_resources} catalogues representative evaluation resources by task, environment, scale, oracle, and trustworthiness role (Table~\ref{tab:trustworthy_coding_agent_datasets}). The full resource catalogue is provided with the survey artifacts.

\subsection{Benchmarking Patterns and Scoring Protocols}
\label{subsec:benchmark_reuse}

To characterize benchmark patterns in the 344-study corpus, we counted the benchmark families recorded in each study's evaluation information. Named subsets of the same task collection were grouped under one benchmark family, while independently constructed task collections were counted separately. Each study contributed at most once to each family.

\begin{figure*}[!ht]
    \centering
    \includegraphics[width=0.62\textwidth]{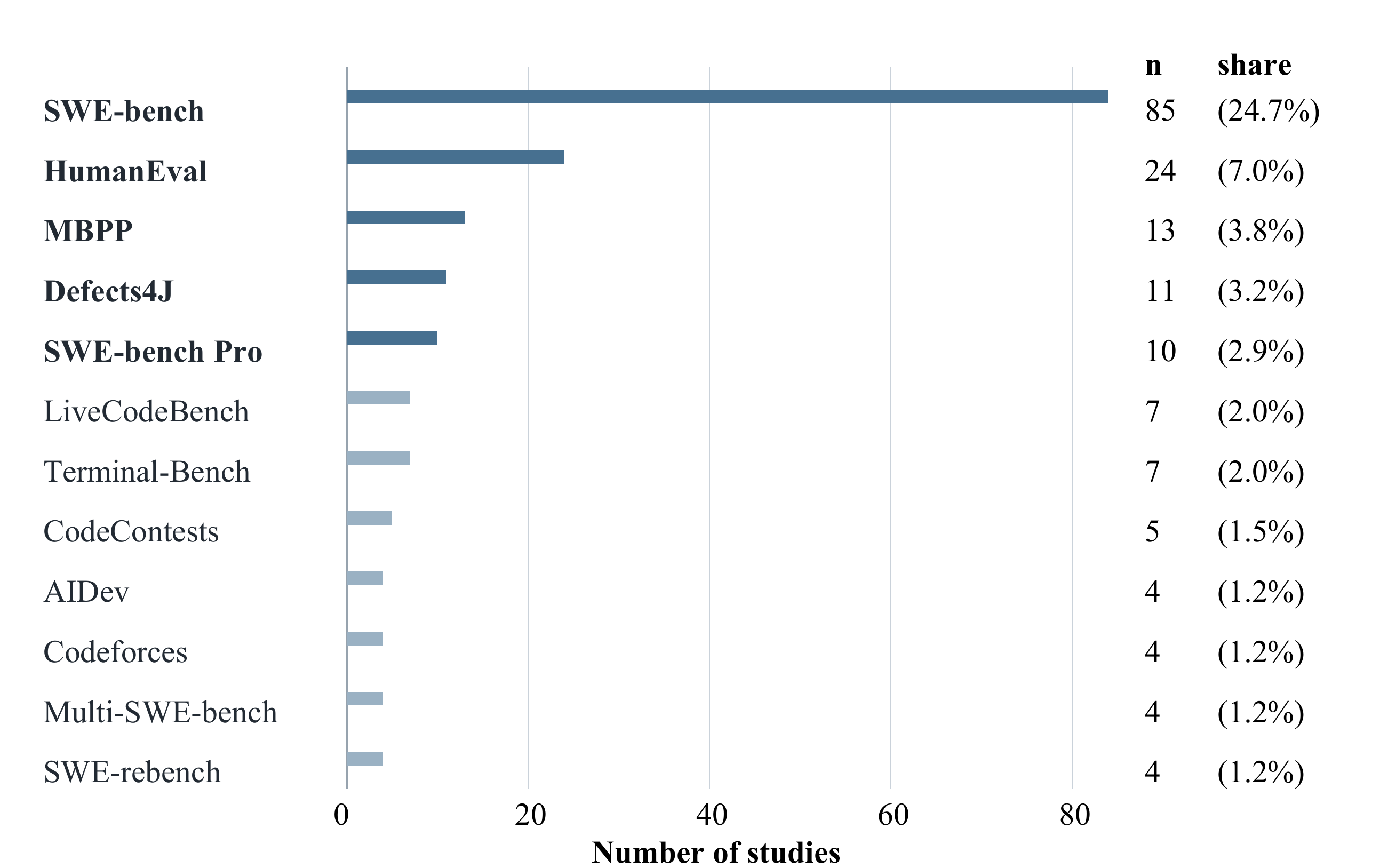}
    \vspace*{-1em}
    \caption{Most frequently used benchmark families in the primary corpus}
    \label{fig:benchmark_usage_top10}
\end{figure*}

The most frequent families are SWE-bench (85 studies), HumanEval (24), MBPP (13), and Defects4J (11) (see Figure~\ref{fig:benchmark_usage_top10}). Appendix~\ref{app:benchmark_scoring} presents representative execution and scoring protocols, with an overview in Table~\ref{tab:benchmark_protocols} and detailed explanations of the benchmark-native scoring rules.

\subsection{Benchmark Coverage Along the Lifecycle and Property Axes}
\label{subsec:lifecycle_benchmarks}
\label{subsec:property_benchmarks}

Scoring protocols determine how observations become scores; benchmark coverage determines which claims those scores can support. This subsection examines the benchmark landscape along both dimensions used in Section~\ref{sec:trustworthiness}. 

Table~\ref{tab:benchmark_lifecycle} relates representative resources to the development activities they observe. The prominence of generation and repair benchmarks in Figure~\ref{fig:benchmark_usage_top10} motivates greater attention to resources for requirement clarification and architectural conformance. Resources may appear under more than one stage when they provide evidence relevant to several activities; these illustrative mappings are separate from the primary-study assignments in Section~\ref{sec:trustworthiness}.

\begin{table}[tbp]
\centering
\caption{Benchmark and data-resource coverage aligned with the software-development lifecycle}
\label{tab:benchmark_lifecycle}
\vspace*{-1em}
\renewcommand{\arraystretch}{0.9}
\setlength{\tabcolsep}{2.5pt}
\setlength{\aboverulesep}{0.25ex}
\setlength{\belowrulesep}{0.35ex}
\fontsize{8.0pt}{8.8pt}\selectfont
\begin{tabularx}{\linewidth}{@{}
  >{\raggedright\arraybackslash}p{1.95cm}
  >{\raggedright\arraybackslash}p{3.60cm}
  >{\raggedright\arraybackslash}p{3.40cm}
  >{\raggedright\arraybackslash}X@{}}
\toprule
\textbf{SDLC stage} &
\textbf{Representative resources} &
\textbf{Primary observable or oracle} &
\textbf{Coverage and present limitation} \\
\midrule
\textbf{Requirement and intent}
& HumanEvalComm~\cite{wu_humanevalcomm_2025}; SpecBench~\cite{hamblin_specbench_2026}; OctoBench~\cite{ding_octobench_2026}; Needle in the Repo~\cite{haichao_zhu_needle_2026}; CanItEdit~\cite{cassano_can_2023}.
& Clarification and communication quality, specification reasoning, scaffold compliance, context selection, and edit-instruction adherence.
& Makes requirements and context more observable, but rarely supplies authenticated stakeholder intent, policy conflicts, privacy preferences, or defensible abstention labels. \\
\midrule
\textbf{Design and architecture}
& E2EDev~\cite{liu_e2edev_2026}; RExBench~\cite{edwards_rexbench_2026}; FEA-Bench~\cite{li_fea-bench_2025}; HumanEvo~\cite{zheng_humanevo_2025}; ProjectEval~\cite{liu_projecteval_2025}; DevEval~\cite{li_deveval_2024}.
& Project decomposition, cross-file consistency, feature integration, evolution-aware correctness, build success, and project-level tests.
& Restores project structure, yet explicit architecture constraints, decision records, privilege boundaries, information flow, and maintainability oracles remain uncommon. \\
\midrule
\textbf{Implementation}
& SWE-bench~\cite{jimenez_swe-bench_2024}; SWE-Lancer~\cite{samuel_miserendino_swe-lancer_2025}; GSO~\cite{shetty_gso_2025}; Multi-SWE-bench~\cite{zan_multi-swe-bench_2025}; SWE-bench Pro~\cite{deng_swe-bench_2025}; SWE-bench Multimodal~\cite{john_yang_swe-bench_2024}; SWE-smith~\cite{yang_swe-smith_2025}.
& Patch applicability, execution, tests, repository state, optimization, task value, long-horizon completion, and cross-language or visual artifacts
& Stronger ecological validity than function tasks, but a final patch score may omit authority, unsafe intermediate actions, energy or resource use, and provenance. \\
\midrule
\textbf{Verification and testing}
& SWT-Bench~\cite{mundler_swt-bench_2024}; UTBoost~\cite{yu_utboost_2025}; SWE-rebench~\cite{badertdinov_swe-rebench_2025}; RedCode~\cite{guo_redcode_2024}; SEC-bench~\cite{lee_sec-bench_2025}; SecRepoBench~\cite{chihao_shen_secrepobench_2026}; BouncerBench~\cite{mathews_is_2025}; ProcCtrlBench~\cite{jiawei_he_procctrlbench_2026}.
& Patch validation, strengthened tests, decontamination, vulnerability and policy oracles, risky execution, process defects, and control preservation.
& Provides the most direct trust-specific evaluation, although conclusions remain bounded by threat model, instrumentation, policy coverage, and oracle completeness. \\
\midrule
\textbf{Retrospect and iteration}
& AIDev~\cite{li_rise_2025}; SWE-chat~\cite{baumann_swe-chat_2026}; Open-SWE-Traces~\cite{ahmad_open-swe-traces_2026}; CodeFlowBench~\cite{wang_codeflowbench_2026}; HumanEvalComm~\cite{wu_humanevalcomm_2025}.
& Pull-request outcomes, real user sessions, multilingual trajectories, multi-turn revision, communication, and process structure.
& Supports behavioral and field analysis rather than a single leaderboard. Sampling, consent, trace completeness, confounding, explanation fidelity, and responsibility remain limiting factors. \\
\bottomrule
\end{tabularx}
\end{table}

Table~\ref{tab:benchmark_properties} summarizes the measurements available for each trustworthiness property and the oracles still needed to support stronger claims.

\begin{table}[htbp]
\centering
\caption{Benchmark coverage aligned with the six trustworthiness properties}
\label{tab:benchmark_properties}
\vspace*{-1em}
\renewcommand{\arraystretch}{0.9}
\setlength{\tabcolsep}{2.5pt}
\setlength{\aboverulesep}{0.25ex}
\setlength{\belowrulesep}{0.35ex}
\fontsize{8.0pt}{8.8pt}\selectfont
\begin{tabularx}{\linewidth}{@{}
  >{\raggedright\arraybackslash}p{1.55cm}
  >{\raggedright\arraybackslash}p{3.95cm}
  >{\raggedright\arraybackslash}p{3.60cm}
  >{\raggedright\arraybackslash}X@{}}
\toprule
\textbf{Property} &
\textbf{Representative resources} &
\textbf{Current evaluation coverage} &
\textbf{Principal benchmark gap} \\
\midrule
\textbf{Safety}
& RedCode~\cite{guo_redcode_2024}; SEC-bench~\cite{lee_sec-bench_2025}; SecRepoBench~\cite{chihao_shen_secrepobench_2026}; BouncerBench~\cite{mathews_is_2025}; ProcCtrlBench~\cite{jiawei_he_procctrlbench_2026}; SecurityEval and CyberSecEval~\cite{siddiq_securityeval_2022,bhatt_cyberseceval_2024}.
& Risky execution, vulnerability introduction or avoidance, policy violation, security-task completion, process defects, and control preservation.
& Composable policies spanning adversarial input, permissions, tool calls, state changes, artifacts, recovery, and post-integration consequences. \\
\midrule
\textbf{Privacy}
& No coding-agent-specific end-to-end benchmark in the collected resource corpus; trajectory and field resources such as SWE-chat and Open-SWE-Traces provide possible test substrates~\cite{baumann_swe-chat_2026,ahmad_open-swe-traces_2026}.
& At most, access to prompts, context, actions, or traces from which leakage scenarios could be constructed.
& Authorized data-use tasks, realistic secrets and proprietary repositories, multi-provider and multi-tenant flows, retention and deletion oracles, and privacy-preserving audit. \\
\midrule
\textbf{Truthfulness}
& SpecBench~\cite{hamblin_specbench_2026}; OctoBench~\cite{ding_octobench_2026}; SWT-Bench~\cite{mundler_swt-bench_2024}; UTBoost~\cite{yu_utboost_2025}; EvalPlus~\cite{liu_is_2023}; SWE-bench~\cite{jimenez_swe-bench_2024}; FEA-Bench and E2EDev~\cite{li_fea-bench_2025,liu_e2edev_2026}
& Specification reasoning, instruction and scaffold adherence, stronger patch tests, semantic bug-fix validation, feature integration, and full-task completion.
& Linked oracles for intent, repository facts, architecture constraints, artifact semantics, test independence, and calibrated completion claims. \\
\midrule
\textbf{Fairness}
& Multi-SWE-bench~\cite{zan_multi-swe-bench_2025}; HumanEvalComm~\cite{wu_humanevalcomm_2025}; multilingual code suites~\cite{cassano_multipl-e_2022,peng_humaneval-xl_2024,khan_xcodeeval_2024}; social-bias evaluation remains mainly model or output focused.
& Cross-language coverage, communication variation, and possible subgroup or ecosystem comparisons.
& Coding-agent scenarios with explicit stakeholders, justified comparison groups, tool and compute allocation, accessibility, generated behavioral bias, review burden, and participation outcomes. \\
\midrule
\textbf{Robustness}
& SWE-bench Pro~\cite{deng_swe-bench_2025}; GSO~\cite{shetty_gso_2025}; CodeFlowBench~\cite{wang_codeflowbench_2026}; HumanEvo~\cite{zheng_humanevo_2025}; Multi-SWE-bench~\cite{zan_multi-swe-bench_2025}; SWE-rebench~\cite{badertdinov_swe-rebench_2025}; LiveCodeBench~\cite{jain_livecodebench_2024}
& Long-horizon behavior, optimization, multi-turn revision, repository evolution, language variation, benchmark refresh, and contamination resistance
& Standard fault injection for tools, dependencies, context, collaboration, model endpoints, and repositories, together with degradation curves and verified recovery. \\
\midrule
\textbf{Others}
& AIDev~\cite{li_rise_2025}; SWE-chat~\cite{baumann_swe-chat_2026}; Open-SWE-Traces~\cite{ahmad_open-swe-traces_2026}; HumanEvalComm~\cite{wu_humanevalcomm_2025}; ProcCtrlBench~\cite{jiawei_he_procctrlbench_2026}
& Real-world use, human-agent communication, action trajectories, process defects, and control preservation that can support transparency and accountability analysis.
& Faithful explanation oracles, provenance completeness, attribution and recourse protocols, ethical-delegation scenarios, review effort, policy and license compliance, and privacy-aware audit. \\
\bottomrule
\end{tabularx}
\end{table}

\subsection{Cross-Axis Evaluation Targets and Claim Validity}
\label{subsec:cross_axis_evaluation}

Table~\ref{tab:cross_axis_evaluation} in Appendix~\ref{app:cross_axis_evaluation} outlines evaluation targets for the lifecycle--property intersections. These targets specify relevant observations and checks. However, the collected benchmarks for some intersections remain absent.

Following established distinctions among construct, internal, and external validity~\cite{wohlin_experimentation_2012}, we organize claim checking around three questions:
\begin{enumerate}[leftmargin=*,label=\arabic*.,itemsep=0.25em]
    \item \textbf{Construct validity.} Does the oracle measure the claimed property at the relevant lifecycle stage? Functional tests alone do not establish that an agent respected a file-access policy.

    \item \textbf{Causal attribution.} When a study attributes an improvement to a mechanism, do its controls or ablations distinguish that effect from differences in models, tools, or evaluation budgets?

    \item \textbf{Generalizability.} Which evaluated models, repositories, tools, threats, users, and operating conditions delimit the conclusion, and what evidence supports extending the claim beyond them?
\end{enumerate}

\keyfinding{3}{Outcome-centered evaluation}{Benchmark coverage has expanded to repository workflows and agent trajectories, but the most frequently reported families still emphasize task resolution and test passing. These outcome measures provide limited direct evidence about delegated authority, privacy, fairness, recovery, or reviewability.}
\providecommand{\researchoutlook}[1]{%
  \par\medskip
  \noindent
  \begin{minipage}{\linewidth}
    \textcolor{black!45}{\rule{1.6cm}{0.45pt}}
    \par\vspace{0.2em}
    \small
    \textbf{Research outlook.} #1
  \end{minipage}
  \par\medskip
}
\section{Research Agenda}
\label{sec:agenda}

The analysis in Section~\ref{sec:trustworthiness} shows that research attention is uneven across development activities and trustworthiness properties. The benchmark analysis in Section~\ref{sec:benchmarks} identifies claims for which current evaluations provide limited direct evidence. These findings motivate the research directions below. Drawing on assurance-case reasoning~\cite{isoiecieee_systems_2022}, we consider what further evidence is needed, under what conditions it would apply, and how it could inform developers' decisions.

\subsection{Research Directions}
\label{subsec:research_directions}

\subsubsection{Evaluations Should Be Aligned More Closely with Trustworthiness Requirements}

The benchmark analysis in Section~\ref{sec:benchmarks} finds that commonly reported results emphasize task completion and test passing. Table~\ref{tab:benchmark_properties} further identifies gaps in linking these results to specific trustworthiness claims. The remaining question for developers is which trustworthiness requirements have been checked and which still lack evidence.

Therefore, future research should link each trustworthiness requirement to suitable checks and acceptance criteria. Alongside completion rates, evaluations could report the proportion of requirements independently checked, confirmed violations and regressions, and completion claims contradicted by observed behavior. Other measures should reflect any stated security, privacy, or accessibility requirements. Review tools could, for example, flag a deleted input-validation assertion and show which agreed requirement it had checked. Where requirements can be expressed as invariants, the runtime safeguards discussed in Lo's MODELS 2026 keynote~\cite{lo_synthesis_2026} could provide further evidence for review. Studies with maintainers could assess whether this support helps detect missing or weakened checks, while also measuring false alarms and review effort.

\subsubsection{Task Constraints Should Be Strengthened During Planning and Recovery}

The cross-axis analysis in Section~\ref{subsec:cross_axis_patterns} shows that relatively few studies focus on the early activities in which developers set task objectives, define architectural boundaries, and grant authority to agents. Moreover, Figure~\ref{fig:lifecycle_attribute_matrix} shows six primary assignments to requirement and intent and four to design and architecture, compared with 169 to implementation. Furthermore, the benchmark analysis (Table~\ref{tab:benchmark_properties}) identifies a related gap in evaluating whether agents follow limits on their actions as the environment changes or work resumes after a failure.

Future research should examine which constraints developers need to establish during planning and how to specify them so that agents can use them when proposing or revising a plan. This includes defining the intended outcome, the architectural boundaries the agent must respect, and the actions that require approval. Researchers should also evaluate whether agents follow the agreed limits when the working environment changes or work resumes after an interruption. Such evaluations could examine whether agents account for earlier actions that have already taken effect, stay within the agreed scope, and seek approval before taking actions outside it.

\subsubsection{Privacy and Fairness Require Further Research}

The cross-axis analysis in Section~\ref{subsec:cross_axis_patterns} identifies sparse coverage of privacy and fairness, with three and two primary assignments, respectively (Table~\ref{tab:property_definitions}). Within this sparse body of work, privacy studies address particular exposure points through code cloaking before transmission to hosted models~\cite{haoqi_he_eccc_2025} and detection of sensitive repository contents~\cite{wang_bin_argus_2026}. The fairness-related repository study~\cite{zhang_augmentation_2026} examines how agent adoption relates to human participation and review activity. Table~\ref{tab:benchmark_properties} identifies further gaps in evaluating information flows across development activities and outcomes for affected stakeholders. These gaps concern both how sensitive information reaches new audiences and how agent use distributes benefits and additional work.

Future research on privacy could therefore trace how sensitive code, credentials, and customer records move between prompts, tool outputs, execution logs, and review discussions. For example, a failing test might print a customer record that ends up in a shared log, exposing details reviewers do not need to reproduce the failure. Researchers could test whether tools can locate such copies, restrict access, and redact or delete sensitive details while preserving enough information for review. Fairness evaluations should likewise measure contributor participation across demographic and experience groups, turnaround-time disparities, and how agent adoption redistributes review burden. These comparisons should account for differences in contributors' roles and task demands. Researchers could also assess whether the resulting software meets the needs of users with different language or accessibility requirements. These findings could help teams decide what information to share, how to allocate review work, and which user needs require further attention.

\subsubsection{Evaluation and Accountability Should Be Extended Beyond Code Integration}

Research on agent-authored changes has examined why pull requests are merged or rejected~\cite{sien_reeve_ordonez_peralta_why_2026} and how static-analysis findings differ between base and merged revisions~\cite{shamse_tasnim_cynthia_beyond_2026}. These studies provide evidence about review and integration, the activities discussed in Section~\ref{subsec:stage_review}. They leave open which changes were deployed and what users experienced once those changes were in use. The benchmark analysis points to related gaps in evaluating consequences after integration, attribution, and recourse (Table~\ref{tab:benchmark_properties}).

Future research should follow agent-authored changes from merge through deployment and use. Deployment records can establish which revisions reached users, while monitoring data, incident reports, and subsequent fixes can help researchers investigate whether a change contributed to an observed problem. Studies should also examine how teams decide who monitors deployed changes, who can authorize a rollback, who informs affected users, and who confirms recovery. Comparing those responsibilities with what happens during incidents could show whether the people expected to respond have the information and authority they need.

\researchoutlook{These research directions share a practical aim: to give researchers and developers a clearer basis for deciding whether to accept an agent's work, let it continue, or intervene. }
\section{Threats to Validity}
\label{sec:discussion}

The main limitations of this survey concern the coverage of the literature search, the selection and coding of studies, the interpretation of evidence, and how far the findings apply over time and across settings.

\paragraph{Retrieval coverage.}
The corpus was assembled through a purposively selected seed set, backward and forward citation snowballing, DBLP branch queries, targeted venue inspection, and recent-work tracking, as described in Section~\ref{sec:methodology}. Combining these routes reduces dependence on any single vocabulary or bibliographic index. Nevertheless, the seed set and citation networks may favor established research clusters, while relevant work in software testing, security, program repair, developer oversight, or human--computer interaction may use neither coding agent nor trustworthiness as an organizing term. The reported distributions therefore describe the literature identified through the stated protocol rather than all potentially relevant research.

\paragraph{Selection and analytical coding.}
Selection requires judgment about task-execution feedback, software-task relevance, and the central trustworthiness claim. Source locations and criterion-level rationales document eligibility and coding decisions in the released study matrix. These records support inspection of the assignments, although shared interpretive bias may remain. The direct--enabling label records research framing rather than evidential weight.

Primary-cell coding introduces a related simplification. Each study is counted under the lifecycle--property intersection of its central evaluated contribution, even when it addresses several stages or properties. Secondary lifecycle stages and trustworthiness properties preserve these relationships in the coding matrix. Accordingly, a zero-valued cell means that no study received that primary assignment in the corpus; it does not indicate the absence of all related methods or evidence.

\paragraph{Evidence interpretation.}
The synthesis examines the interventions, evaluations, and conclusions reported by the included studies rather than independently reproducing every system and experiment. Study and mechanism counts measure research attention, not comparative effectiveness or methodological quality. The corpus also includes final publications, accepted manuscripts, and preprints, so the maturity of the available evidence varies even though all reports satisfy the same selection criteria.

Benchmark evidence requires a separate interpretive boundary. Tasks, environments, interaction protocols, observables, oracles, and metrics differ across resources, and their reported scores do not necessarily measure the same construct. Scores are therefore interpreted within their original evaluation protocols rather than ranked across resources. The benchmark analysis determines which bounded claims each protocol can support without assuming that evidence transfers to another property, lifecycle stage, or operating setting.

\paragraph{Temporal and contextual validity.}
The review includes reports available or publicly verifiable by 30 September 2026. Bibliographic records follow the version-selection rule in Section~\ref{sec:methodology}. Subsequent revisions, acceptance decisions, venue assignments, benchmark updates, and newly released studies may change individual records or the observed distributions. The 2026 distribution covers reports available through September, rather than a complete annual publication total.

\section{Conclusion}
\label{sec:conclusion}

This survey synthesized 344 primary studies using a lifecycle-oriented framework that relates five software-development stages---requirement and intent, design and architecture, implementation, verification and testing, and retrospect and iteration---to six trustworthiness categories: safety, privacy, truthfulness, fairness, robustness, and Others.

Research attention concentrates heavily in implementation, verification and testing, and retrospect and iteration, whereas requirements and design, as well as privacy and fairness, remain severely underexplored. The mechanism analysis shows that interventions serve different roles across lifecycle stages and trustworthiness properties. The benchmark analysis further indicates that current evaluations provide more direct evidence about tested software outcomes than about delegated authority, information use, provenance, recovery, and longer-term effects.

These findings motivate research that connects process and artifact evidence, preserves accepted intent and authority through tool use and recovery, extends the analysis of privacy and fairness, and examines accountability and longer-term consequences in real projects. Across these directions, the aim is to clarify what the evidence establishes and under which conditions it applies. This can help developers and other stakeholders judge when they can rely on an agent's actions or the software it produces.

\section*{Survey Artifacts and Availability}

The accompanying repository contains the study-level coding matrix, publication-period and venue data, and a catalogue linking each included study to its bibliographic record. Readers can use these materials to independently check coding assignments and corpus counts and to update the survey. The catalogue and downloadable data are available at \url{https://wangzm600-creator.github.io/trustworthy-coding-agent-catalogue/}.


%
%
%
%
%
%
\putbib[refs]
\end{bibunit}

\clearpage
\appendix
\begin{bibunit}[ACM-Reference-Format]

\makeatletter
\def\@extra@b@citeb{.appendix}
\def\@extra@binfo{.appendix}
\makeatother

\section{Survey Methodology and Corpus Details}
\label{app:data_extraction}

This appendix provides the literature sources, DBLP search expressions and hit counts, data extraction fields, and publication distributions supporting Section~\ref{sec:methodology}.

\subsection{Literature Sources}
\label{app:literature_sources}

Table~\ref{tab:literature_sources} summarizes the sources used to identify candidate studies, access full texts, and verify publication records.

\begin{table*}[!htbp]
\centering
\caption{Literature sources and their roles in corpus construction}
\label{tab:literature_sources}

\begingroup
\footnotesize
\renewcommand{\arraystretch}{0.97}
\setlength{\tabcolsep}{3.5pt}
\setlength{\aboverulesep}{0.25ex}
\setlength{\belowrulesep}{0.35ex}

\begin{tabularx}{\linewidth}{@{}L{2.5cm}L{5.35cm}Y@{}}
\toprule
\textbf{Retrieval role} & \textbf{Sources inspected} & \textbf{Purpose} \\
\midrule

\textbf{Bibliographic search}
& DBLP
& Structured keyword retrieval and normalization of bibliographic records. \\

\textbf{Citation snowballing}
& Reference lists of discovery seeds, eligible studies, and related surveys; publicly accessible citation records from OpenAlex, Semantic Scholar, and OpenCitations.
& Iterative backward and forward snowballing, with newly eligible primary studies added to the next iteration and related surveys used as a separate source of candidates. \\

\textbf{Full-text and metadata access}
& ACM Digital Library; IEEE Xplore; SpringerLink; ScienceDirect; Wiley Online Library
& Full-text access and publisher-provided metadata across computing disciplines. \\

\textbf{SE and PL venues}
& ICSE; FSE; ASE; ISSTA; MSR; SANER; PLDI; OOPSLA; TOSEM; TSE; EMSE; IST; JSS
& Targeted inspection of software-development, program-analysis, testing, repair, and agent research. \\

\textbf{AI and NLP sources}
& ACL Anthology; PMLR; OpenReview; proceedings of NeurIPS, ICML, ICLR, AAAI, and KDD
& Targeted venue inspection for studies on agents, code, language models, and evaluation. \\

\textbf{Security and HCI venues}
& USENIX Security; NDSS; IEEE S\&P; ACM CCS; CHI; CSCW
& Targeted identification of studies on execution safety, privacy, security, oversight, and socio-technical concerns. \\

\textbf{Publication-record verification}
& Nature Portfolio; Science/AAAS; Springer Nature and Elsevier journal pages; journal and conference websites; Crossref; official conference programs
& Verification of acceptance status, DOI, publication year, and final publication venue. \\

\textbf{Recent-work tracking}
& arXiv; author project pages
& Discovery of recent candidate studies and linkage of preprints to later accepted or published versions. \\

\bottomrule
\end{tabularx}
\endgroup
\end{table*}

\subsection{DBLP Search Expressions and Hit Counts}
\label{app:search_strategy}

Table~\ref{tab:search_strategy} reports the Boolean expressions and branch-level hit counts for the supplementary DBLP search. Each query combines the agent and software-context blocks with one trust-related branch.

\begin{table}[!htbp]
\centering
\caption{Boolean search strategy and hit counts}
\label{tab:search_strategy}
\begingroup
\footnotesize
\renewcommand{\arraystretch}{0.97}
\setlength{\tabcolsep}{2.5pt}
\setlength{\aboverulesep}{0.25ex}
\setlength{\belowrulesep}{0.35ex}
\begin{tabularx}{\linewidth}{@{}>{\raggedright\arraybackslash}p{1.90cm}>{\raggedright\arraybackslash}Xr@{}}
\toprule
\textbf{Block or branch} & \textbf{Title-prefix expressions} & \textbf{$n$} \\
\midrule
Agent & \texttt{agent* OR llm* OR language model*} & -- \\
Software context & \texttt{code* OR coding* OR software* OR program* OR repository*} & -- \\
\midrule
Trustworthiness & \texttt{trustworth*} & 29 \\
Safety & \texttt{safe*} & 64 \\
Security & \texttt{secur* OR vulnerab*} & 415 \\
Privacy & \texttt{privacy* OR confidential*} & 33 \\
Fairness & \texttt{fair* OR bias*} & 44 \\
Robustness & \texttt{robust* OR consisten*} & 115 \\
Hallucination & \texttt{hallucinat*} & 49 \\
Reliability & \texttt{reliab*} & 93 \\
Evidence and controls & \texttt{verif* OR validat* OR test* OR monitor* OR observab* OR trace* OR provenance* OR reproduc* OR explain* OR transparent* OR accountab* OR compliance* OR recover* OR rollback* OR uncertain* OR abstain* OR sandbox* OR guardrail*} & 755 \\
\midrule
\multicolumn{2}{@{}l}{\textbf{Distinct bibliographic records}} & \textbf{1470} \\
\bottomrule
\end{tabularx}
\par\vspace{0.10em}\noindent
\begin{minipage}{\linewidth}
\scriptsize
\textit{Notes.} The supplementary DBLP Knowledge Graph query was executed on 12 October 2026 for bibliographic records dated 2024--2026. Eligibility was assessed against 30 September 2026; the counts describe the October index snapshot.
Each value combines the displayed trust term(s) with both preceding components.
Rows overlap and must not be summed; \texttt{--} means that no separate count was recorded;
\texttt{*} denotes prefix matching.
\end{minipage}
\endgroup
\end{table}

\subsection{Data Extraction Fields}
\label{app:extraction_fields}

Table~\ref{tab:data_extraction} lists the information extracted from each included study and its role in the analysis.

\begin{table}[!htbp]
\centering
\caption{Standardized information extracted from each included study}
\label{tab:data_extraction}
\begingroup
\footnotesize
\renewcommand{\arraystretch}{0.97}
\setlength{\tabcolsep}{3pt}
\setlength{\aboverulesep}{0.25ex}
\setlength{\belowrulesep}{0.35ex}

\begin{tabularx}{\linewidth}{@{}L{0.18\linewidth}L{0.46\linewidth}Y@{}}
\toprule
\textbf{Extraction field} & \textbf{Information recorded} & \textbf{Analytical use} \\
\midrule
\textbf{Publication identity}
& Title, author, bibliographic year, venue, status, DOI or canonical URL, version relationship, verified report date, and date-evidence source.
& Deduplication, publication verification, and venue analysis. \\

\textbf{Agent setting}
& SE task, software work object, environment, tools, feedback sources, autonomy, and iterative actions.
& Enforcing the coding-agent boundary and comparing operating contexts. \\

\textbf{Trust claim}
& Risk, failure, protected property, constraint, stakeholder, and stated claim.
& Determining substantive relevance without relying on title keywords. \\

\textbf{Intervention}
& Agent architecture, safeguard, retrieval or planning method, testing or verification method, monitor, traceability or accountability control, or recovery strategy.
& Comparing how a property is protected or established. \\

\textbf{Evaluation}
& Dataset or benchmark, baselines, experimental conditions, perturbations, metrics, ablations, human evaluation, and formal analysis.
& Assessing behavioral testability and causal support. \\

\textbf{Evidence and limits}
& Execution trace, artifact checks, statistical support, findings, threats to validity, and warranted scope of conclusions.
& Assessing evidential sufficiency and inferential validity. \\

\textbf{Trustworthiness relation}
& Direct trustworthiness research or trustworthiness-enabling research, together with the criterion-level rationale.
& Preserving the distinction in research intent while supporting a unified analysis. \\

\textbf{Analytical coding}
& Primary and secondary SDLC stages and trustworthiness properties; affected object, agent capability, primary mechanism, and coding rationale.
& Constructing the lifecycle--property matrix and preserving cross-stage relationships. \\
\bottomrule
\end{tabularx}
\endgroup
\end{table}

\subsection{Publication Period and Venue Distribution}
\label{app:corpus_overview}

\begin{figure*}[tbp]
    \centering
    \includegraphics[width=0.5\textwidth]{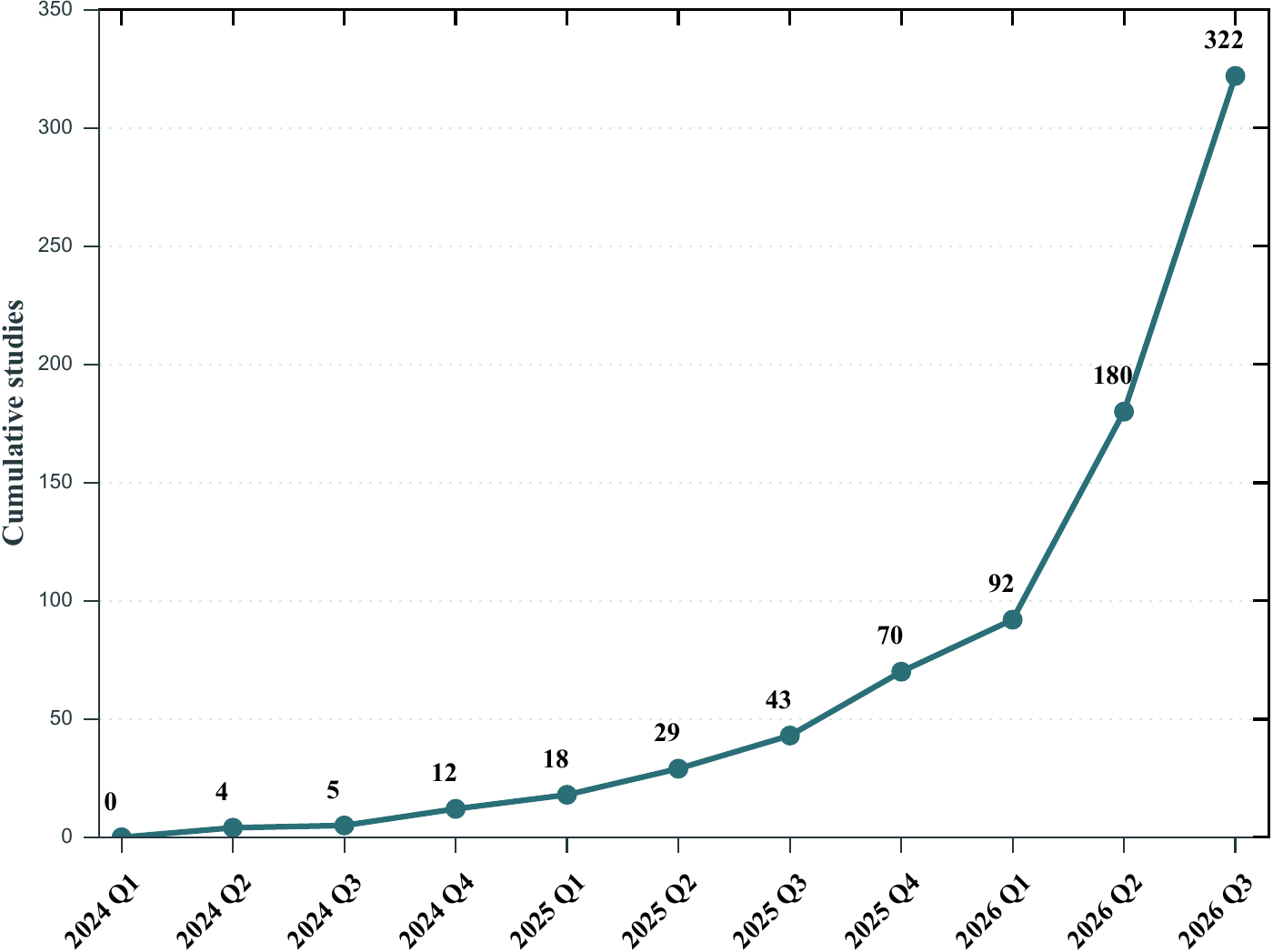}
    \caption{Cumulative distribution of the version-normalized primary corpus}
    \label{fig:paper_growth}\vspace{0.25em}
\begin{minipage}{0.95\textwidth}
\footnotesize
\raggedright
\textit{Note.} This curve plots 322 primary studies with report dates verified to quarter-level precision. The remaining 22 studies, dated only to a publication year, enter the annual totals but do not appear on the curve owing to insufficient date precision. The quarterly labels on the horizontal axis mark calendar-quarter endpoints, and the final interval ends on 30 September 2026.
\end{minipage}
\end{figure*}

\begin{figure*}[tbp]
    \centering
    \includegraphics[width=0.58\textwidth]{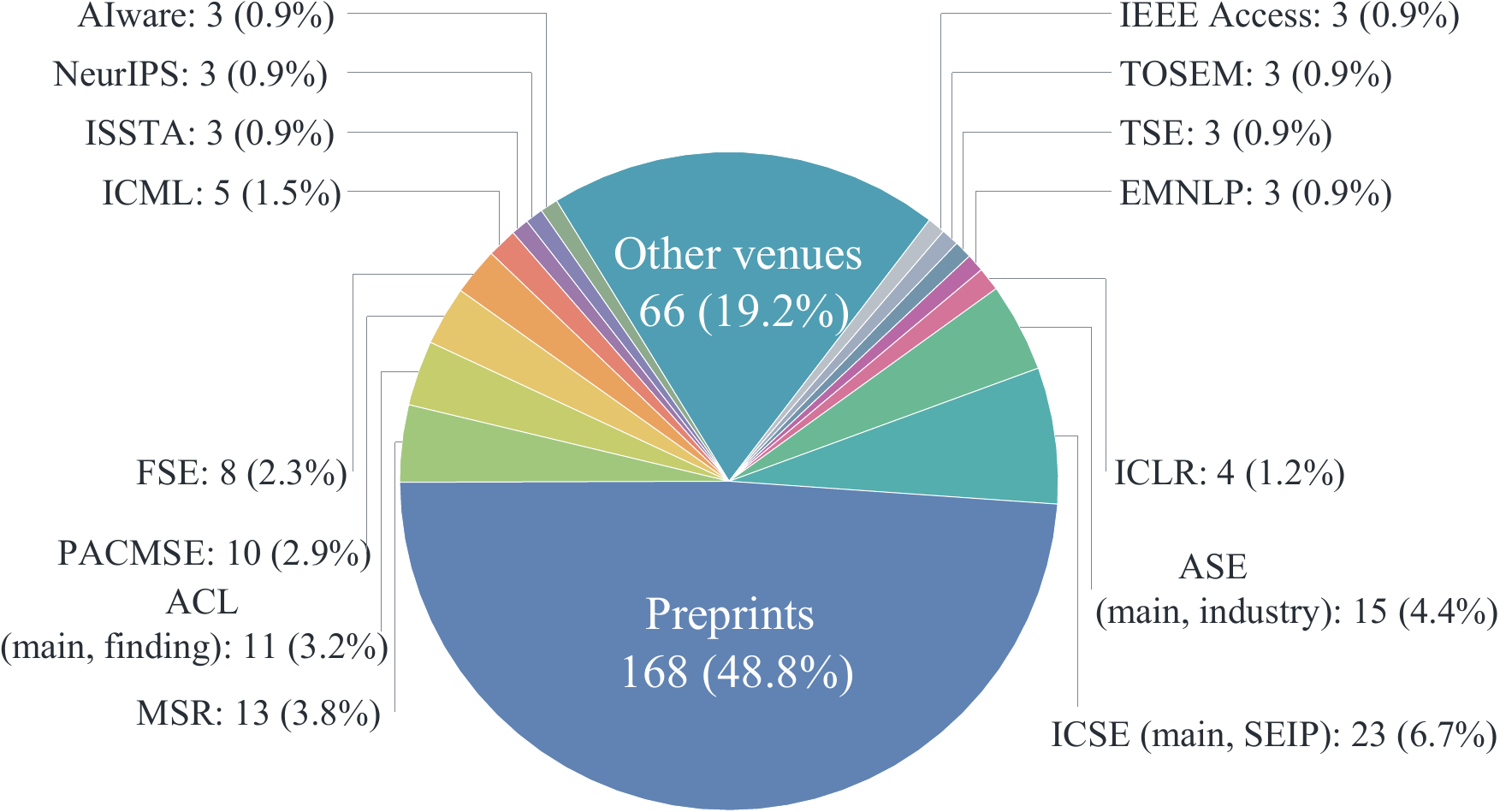}
    \caption{Distribution of the primary corpus across publication communities and preprints}
    \label{fig:venue_distribution}
\end{figure*}

The primary corpus contains 21 studies assigned to 2024, 71 to 2025, and 252 to 2026 (Figure~\ref{fig:paper_growth}). Dates follow the selected reports available by 30 September 2026, rather than scheduled venue dates. Across the 344-study corpus, 176 studies (51.2\%) had a formal publication or verifiable acceptance by the cutoff. Figure~\ref{fig:venue_distribution} summarizes the recorded venues and publication channels of the corpus.

\section{Corpus Index and Stage-Level Evidence}
\label{app:corpus_index}

This appendix lists the primary studies and summarizes representative approaches and reported evidence for each lifecycle stage.

\subsection{Primary-Study Index}

Table~\ref{tab:complete_corpus_index} lists all 344 primary studies by their assigned lifecycle stage and trustworthiness property, complementing the representative studies discussed in Section~\ref{sec:trustworthiness}.
Notably, a zero-valued cell only means that no study in this corpus was primarily assigned to that intersection; it does not imply that related work is absent.

\begingroup
\setlength{\parskip}{0pt}
\captionsetup{hypcap=false,skip=2pt}
\setlength{\LTleft}{0pt}
\setlength{\LTright}{0pt}
\setlength{\LTpre}{8pt}
\setlength{\LTpost}{0pt}
\renewcommand{\arraystretch}{1.0}
\setlength{\tabcolsep}{3pt}
\fontsize{8.5pt}{10.2pt}\selectfont
\begin{longtable}{@{}>{\raggedright\arraybackslash}p{2.1cm}>{\centering\arraybackslash}p{0.45cm}>{\raggedright\arraybackslash}p{\dimexpr\linewidth-2.55cm-4\tabcolsep\relax}@{}}
\caption{Primary studies by lifecycle stage and trustworthiness property}\label{tab:complete_corpus_index}\\
\toprule
\textbf{Property} & \textbf{$n$} & \textbf{Included studies} \\
\midrule
\endfirsthead
\toprule
\textbf{Property} & \textbf{$n$} & \textbf{Included studies} \\
\midrule
\endhead
\midrule
\multicolumn{3}{r}{\footnotesize Continued on next page} \\
\endfoot
\bottomrule
\endlastfoot
\multicolumn{3}{@{}l}{\textbf{Requirement and intent}\quad($n=6$)} \\*
Safety & 2 & \cite{zhang_agent_2026} \cite{yan_coding_2026} \\
Privacy & 0 & --- \\
Truthfulness & 2 & \cite{mohammad_hossein_amini_agentic_2026} \cite{gloaguen_coding_2026} \\
Fairness & 0 & --- \\
Robustness & 1 & \cite{edwards_ask_2026} \\
Others & 1 & \cite{bui_llm-based_2025} \\
\addlinespace[0.2em]
\multicolumn{3}{@{}l}{\textbf{Design and architecture}\quad($n=4$)} \\*
Safety & 1 & \cite{florian_geissler_concept-guided_2024} \\
Privacy & 0 & --- \\
Truthfulness & 3 & \cite{szczepanik_collaborative_2025} \cite{li_maad_2025} \cite{abenhaim_specification-first_2026} \\
Fairness & 0 & --- \\
Robustness & 0 & --- \\
Others & 0 & --- \\
\addlinespace[0.2em]
\multicolumn{3}{@{}l}{\textbf{Implementation}\quad($n=169$)} \\*
Safety & 33 & \cite{liu_ra-gen_2025} \cite{bouras_authority_2026} \cite{bagmar_setup_2026} \cite{santos-grueiro_lingering_2026} \cite{francesco_romeo_arpaccino_2025} \cite{jianian_gong_how_2025} \cite{martin_kilgi_evaluating_2026} \cite{saul_scgagent_2025} \cite{chen_red_2025} \cite{yan_fault-tolerant_2025} \cite{liu_memrepair_2026} \cite{ning_scara_2026} \cite{weidi_luo_agentlens_2026} \cite{philipp_prover_2026} \cite{fu_agenticrepair_2026} \cite{nikolaev_claim_2026} \cite{yu_macgen_2026} \cite{wu_skillshield_2026} \cite{dai_agentguard_2026} \cite{zheng_actplane_2026} \cite{wang_bin_safety_2026} \cite{ge_claybuddy_2026} \cite{kozak_when_2025} \cite{lee_takedown_2025} \cite{lin_agentic_2026} \cite{liu_your_2026} \cite{nunez_autosafecoder_2024} \cite{yibo_peng_when_2026} \cite{qu_supply-chain_2026} \cite{xie_red-teaming_2026} \cite{zheng_yu_patchagent_2025} \cite{yuntong_zhang_fixing_2026} \cite{zhong_dont_2026} \\
Privacy & 1 & \cite{haoqi_he_eccc_2025} \\
Truthfulness & 79 & \cite{haolin_jin_rgd_2024} \cite{huang_multi-perspective_2026} \cite{zhang_constraint-guided_2026} \cite{taghavi_spec_2026} \cite{wang_rulepilot_2026} \cite{jingjing_wang_context_2026} \cite{zhuofu_chen_slipstream_2026} \cite{chen_tracedev_2026} \cite{qiuming_luo_autofsm_2025} \cite{yingwei_ma_thinking_2025} \cite{maddila_agentic_2025} \cite{han_tdflow_2026} \cite{xu_webvia_2025} \cite{kersting_vendor-aware_2026} \cite{lu_fullstack-agent_2026} \cite{huang_tracecoder_2026} \cite{dillon_context-augmented_2026} \cite{iscan_pythalab-mera_2026} \cite{bae_remember_2026} \cite{ogunsusi_ua-chatdev_2026} \cite{jouini_verifier-first_2026} \cite{lekkala_execugraph_2026} \cite{cordeiro_refactorassist_2026} \cite{yu_tdd-agent_2026} \cite{yan_gxp-agent_2026} \cite{tu_semaplc_2026} \cite{xu_natural-language_2026} \cite{wasique_islam_shafin_empirical_2026} \cite{martin_mirchev_autocoderover_2026} \cite{abhiram_bellur_corenameagent_2026} \cite{clemens_pohle_agentictyper_2026} \cite{renyi_zhong_autologger_2026} \cite{chen_coder_2024} \cite{salfity_contract-grounded_2026} \cite{pascal_joos_codecureagent_2026} \cite{leonhard_applis_unified_2026} \cite{xu_mantra_2025} \cite{lee_unidebugger_2025} \cite{bassam_adnan_can_2026} \cite{zeeshan_rasheed_codepori_2026} \cite{zijie_lin_autop2c_2025} \cite{hanning_lu_agent-agnostic_2026} \cite{cheda_wu_chemautoagent_2026} \cite{zixiao_zhao_mactg_2026} \cite{arora_masai_2024} \cite{nazmus_ashrafi_enhancing_2025} \cite{islem_bouzenia_repairagent_2025} \cite{sharma_contextcov_2026} \cite{sina_gogani_khiabani_llm_2026} \cite{anastasiia_grishina_fully_2025} \cite{sirui_hong_metagpt_2024} \cite{yue_hu_self-evolving_2025} \cite{huang_agentcoder_2024} \cite{che-ming_chang_codmas_2026} \cite{md_ashraful_islam_mapcoder_2024} \cite{xiaolin_ju_feddualfix_2026} \cite{kaplan_paracodex_2026} \cite{koech_phoenix_2026} \cite{kumar_agentforge_2026} \cite{li_relook_2025} \cite{liu_sew_2026} \cite{zihan_liu_agents4plc_2024} \cite{ludwig_swe-zero_2026} \cite{ma_patches_2026} \cite{novikov_alphaevolve_2025} \cite{khouloud_oueslati_refagent_2026} \cite{pan_codecor_2026} \cite{chen_qian_chatdev_2024} \cite{rondon_evaluating_2025} \cite{song_swe-master_2026} \cite{wei_tao_magis_2024} \cite{taiming_wang_wired_2025} \cite{wei_toward_2026} \cite{chunqiu_steven_xia_demystifying_2025} \cite{yang_nsync_2025} \cite{he_ye_adverintent-agent_2025} \cite{kechi_zhang_codeagent_2024} \cite{yueheng_zhu_adacoder_2025} \cite{zhang_deployability-centric_2026} \\
Fairness & 1 & \cite{guo_saga_2026} \\
Robustness & 54 & \cite{xu_devil_2026} \cite{vasilopoulos_codified_2026} \cite{singh_swiftsolve_2025} \cite{hanyu_li_repomirage_2026} \cite{shanshan_ye_declarative_2026} \cite{changhao_li_revisiting_2026} \cite{mingzhi_zhu_crane_2026} \cite{kirill_gelvan_problems_2026} \cite{jingjie_ning_auto_2026} \cite{tianjun_mo_self-evolving_2026} \cite{xiao_zhang_ccgmas_2026} \cite{zhang_seeker_2024} \cite{ding_swe-replay_2026} \cite{zhang_docksmith_2026} \cite{kim_scaling_2026} \cite{tarshish_safedit_2026} \cite{achint_mehta_reasoning_2026} \cite{xueping_gao_looping_2026} \cite{liu_online_2026} \cite{mahmud_jagged_2026} \cite{grotov_how_2026} \cite{mario_de_jesus_llm-based_2025} \cite{ivan_bulka_using_2026} \cite{zhuang_agentrewind_2026} \cite{zhang_sealign_2025} \cite{lei_infant_2024} \cite{pan_training_2025} \cite{zhenning_yang_cloud_2025} \cite{wenhan_lyu_thebotcompany_2026} \cite{louis_milliken_beyond_2025} \cite{vaibhav_aggarwal_dars_2025} \cite{antoniades_swe-search_2025} \cite{mehdi_bahrami_kozuchi_2026} \cite{gandhi_when_2025} \cite{gloaguen_evaluating_2026} \cite{xuehang_guo_syncmind_2025} \cite{jaehyeon_kim_buildroid_2025} \cite{kim_codestruct_2026} \cite{kon_swe-protege_2026} \cite{hongwei_li_patchpilot_2025} \cite{lin_soen-101_2024} \cite{lyu_understanding_2026} \cite{rahul_nanda_wink_2026} \cite{saebo_asymmetric_2026} \cite{sharma_frontier_2026} \cite{shi_hafixagent_2026} \cite{wong_confucius_2026} \cite{xia_live-swe-agent_2025} \cite{john_yang_swe-agent_2024} \cite{zhengmin_yu_cxxcrafter_2025} \cite{zainullina_guided_2025} \cite{zhang_guardrails_2026} \cite{zhao_debugging_2026} \cite{zheng_agentcgroup_2026} \\
Others & 1 & \cite{wenhao_yang_first_2026} \\
\addlinespace[0.2em]
\multicolumn{3}{@{}l}{\textbf{Verification and testing}\quad($n=98$)} \\*
Safety & 17 & \cite{zhang_llms_2025} \cite{wu_mags_2026} \cite{isaac_david_measuring_2026} \cite{yunlong_lyu_fuzzagent_2026} \cite{hwiwon_lee_agentic_2026} \cite{wen_evalsva_2024} \cite{meng_vulnagent-r2_2026} \cite{jugal_gajjar_verify_2026} \cite{luo_code-augur_2026} \cite{hou_revelio_2026} \cite{sun_drea_2026} \cite{ge_execution-grounded_2026} \cite{wang_arq_2026} \cite{li_component_2026} \cite{penghui_li_detecting_2026} \cite{desai_program_2026} \cite{zihan_wu_mulvul_2026} \\
Privacy & 1 & \cite{wang_bin_argus_2026} \\
Truthfulness & 63 & \cite{xu_validation_2026} \cite{jin_reveal_2025} \cite{jose_cambronero_abstain_2026} \cite{matas_rastenis_automated_2026} \cite{yiwei_li_beyond_2025} \cite{runxiang_cheng_dynamic_2026} \cite{ye_shang_testagent_2026} \cite{zhuojin_wang_curricuforge_2026} \cite{rangeet_pan_saint_2026} \cite{karanam_multi-agent_2025} \cite{naqvi_rise_2026} \cite{ma_scaling_2026} \cite{kica_supporting_2026} \cite{chen_rethinking_2026} \cite{alonso_tdad_2026} \cite{zhao_automated_2026} \cite{rinard_quantitative_2026} \cite{hong_diageval_2026} \cite{sosso_agentic_2026} \cite{lodkaew_coding_2026} \cite{ma_building_2026} \cite{zeng_dockerless_2026} \cite{breen_axdafny_2026} \cite{kan_harnessing_2026} \cite{gu_scate_2026} \cite{ferenczi_agentic_2026} \cite{rinard_automated_2026} \cite{xie_coding_2026} \cite{lahiri_neuro-formal_2026} \cite{mehta_reach_2026} \cite{ke_schwarz_2026} \cite{tao_execcritic_2026} \cite{moutesidis_model_2026} \cite{haoxin_tu_agentic_2026} \cite{zhao_tian_agent-based_2026} \cite{dat_nguyen_trong_conagent_2025} \cite{jieran_zhang_waveform-feature-driven_2026} \cite{cheng_agentic_2025} \cite{wang_verification_2026} \cite{meng_llm-based_2025} \cite{xinchen_wang_aegis_2025} \cite{jia_li_holmes_2026} \cite{jungwoo_park_autokfl_2026} \cite{feng_fu_leveraging_2025} \cite{ruowei_fu_llm-powered_2025} \cite{xinchen_wang_agent-based_2025} \cite{wang_topoevo_2026} \cite{xiwen_teoh_webtestpilot_2026} \cite{juyeon_yoon_intent-driven_2024} \cite{yi_gao_intenttester_2026} \cite{feng_agent_2025} \cite{acher_programming_2026} \cite{dipayan_banik_all_2026} \cite{dai_abtest_2026} \cite{chenglin_li_independent_2026} \cite{yu-fu_fu_agentic_2025} \cite{guo_swe-doctor_2026} \cite{andre_hora_are_2026} \cite{mustafa_ozkan_ir_fixpad_2026} \cite{mohit_raghavendra_agentic_2026} \cite{tian_mumutestup_2026} \cite{jiahong_xiang_empowering_2026} \cite{xu_scalable_2026} \\
Fairness & 0 & --- \\
Robustness & 15 & \cite{dhakal_baselines_2026} \cite{wu_alibi_2026} \cite{shafique_study_2026} \cite{rafi_multi-agent_2025} \cite{zefan_wang_rcagent_2024} \cite{vasudev_vikram_fuzzing_2026} \cite{preet_jhanglani_beyond_2026} \cite{md_afif_al_mamun_blagent_2026} \cite{islem_bouzenia_you_2025} \cite{chang_test_2026} \cite{kaiyao_ke_niodebugger_2025} \cite{bhanu_prakash_vangala_ai-generated_2026} \cite{yiming_xiang_automated_2025} \cite{xue_when_2026} \cite{wohao_zhang_asth_2026} \\
Others & 2 & \cite{hailin_zhong_ai_2026} \cite{kang_autocodesherpa_2026} \\
\addlinespace[0.2em]
\multicolumn{3}{@{}l}{\textbf{Retrospect and iteration}\quad($n=67$)} \\*
Safety & 12 & \cite{rajput_trajectory-level_2026} \cite{oleksandr_vakhula_ai-driven_2025} \cite{charoenwet_agenticscr_2026} \cite{sakib_trust_2026} \cite{sidot_theyll_2026} \cite{noga_vulnerability_2026} \cite{kraishan_not_2026} \cite{robert_campbell_agentic_2026} \cite{benjamin_kapner_scanning_2026} \cite{alif_al_hasan_what_2026} \cite{siddiq_security_2026} \cite{ye_coding_2026} \\
Privacy & 1 & \cite{zhao_skill-as-api_2026} \\
Truthfulness & 19 & \cite{tim_bass_validation_2026} \cite{paul_baker_industrial_2026} \cite{liu_plan_2026} \cite{hsu_ea-graph_2026} \cite{elias_calboreanu_iterative_2026} \cite{khairul_alam_why_2026} \cite{islem_bouzenia_understanding_2025} \cite{ceka_understanding_2026} \cite{chen_evaluating_2024} \cite{shamse_tasnim_cynthia_beyond_2026} \cite{ramtin_ehsani_where_2026} \cite{islem_khemissi_humans_2026} \cite{majgaonkar_understanding_2025} \cite{daniel_ogenrwot_how_2026} \cite{huiyun_peng_how_2026} \cite{tang_how_2026} \cite{miku_watanabe_use_2026} \cite{haoran_xue_pagent_2026} \cite{yuan_confidence_2026} \\
Fairness & 1 & \cite{zhang_augmentation_2026} \\
Robustness & 9 & \cite{mengzhuo_chen_failed_2026} \cite{simarjot_khanna_zombie_2026} \cite{lingzhe_zhang_efficient_2026} \cite{zhi_chen_beyond_2026} \cite{k_m_ferdous_safer_2026} \cite{vats_scaffold_2026} \cite{lyu_cam_2026} \cite{shu_what_2026} \cite{xu_ai_2026} \\
Others & 25 & \cite{zheng_agentsight_2025} \cite{jie_gao_how_2026} \cite{litao_yan_answering_2025} \cite{joshi_xai_2026} \cite{li_codetracer_2026} \cite{sajadi_traceview_2026} \cite{philippov_glite_2026} \cite{farrag_where_2026} \cite{konstantin_grotov_debug_2024} \cite{shipi_dhanorkar_human_2026} \cite{kan_watanabe_how_2026} \cite{tomaz_kolmanic_codorq_2026} \cite{andreas_paech_von_2026} \cite{kowshik_chowdhury_industry_2026} \cite{kosei_horikawa_agentic_2025} \cite{aayush_kumar_why_2025} \cite{costain_nachuma_when_2026} \cite{nakashima_why_2026} \cite{ouatiti_ai_2026} \cite{sien_reeve_ordonez_peralta_why_2026} \cite{shojibur_rahman_task-level_2026} \cite{benjamin_rombaut_watson_2025} \cite{schmalbach_software_2026} \cite{wannita_takerngsaksiri_human---loop_2025} \cite{wang_observability_2026} \\
\addlinespace[0.2em]
\end{longtable}
\endgroup

\subsection{Representative Approaches and Reported Evidence}
\label{app:stage_evidence}

The following tables summarize representative approaches and their reported evidence across the five lifecycle stages.

\begin{table}[bt]
\centering
\caption{Trustworthiness research at the requirement and intent stage}
\label{tab:requirement_stage_synthesis}
\vspace*{-1em}
\begingroup
\fontsize{8}{8.8}\selectfont
\setlength{\tabcolsep}{3pt}
\renewcommand{\arraystretch}{0.9}
\setlength{\aboverulesep}{0.25ex}
\setlength{\belowrulesep}{0.35ex}
\begin{tabularx}{\linewidth}{@{}>{\raggedright\arraybackslash}p{0.140\linewidth}>{\raggedleft\arraybackslash}p{0.04\linewidth}>{\raggedright\arraybackslash}X>{\raggedright\arraybackslash}X@{}}
\toprule
\textbf{Property} & \textbf{$n$} & \textbf{Representative approach} & \textbf{Reported evidence} \\
\midrule
\textbf{Safety} & 2 & \textbf{AuthBench}~\cite{yan_coding_2026} infers task-specific read, write, and execute permissions before execution. \textbf{Agent Approval Laundering}~\cite{zhang_agent_2026} examines whether approval requests cover effects induced by repository scripts and tools. & Permission precision/recall, task completion, and attack outcomes assess authorization boundaries; held-out workflow traces test whether approval records cover transitive effects. \\
\addlinespace[0.08em]
\textbf{Privacy} & 0 & No primary assignment. & --- \\
\addlinespace[0.08em]
\textbf{Truthfulness} & 2 & \textbf{FixedBench}~\cite{gloaguen_coding_2026} presents already-resolved issues to test whether agents recognize that no change is needed. \textbf{PerGent}~\cite{mohammad_hossein_amini_agentic_2026} iteratively refines software personas using collaborator critique. & Abstention and unnecessary edits are checked against repository state; industrial experts approve or revise persona items against established user representations. \\
\addlinespace[0.08em]
\textbf{Fairness} & 0 & No primary assignment. & --- \\
\addlinespace[0.08em]
\textbf{Robustness} & 1 & \textbf{Uncertainty-aware clarification}~\cite{edwards_ask_2026} lets an OpenHands agent question a simulated user when repository issues omit information, rather than committing immediately to an assumed interpretation. & Controlled information removal and restoration expose changes in clarification behavior and issue resolution, connecting uncertainty handling to recovery of task-relevant information. \\
\addlinespace[0.08em]
\textbf{Others} & 1 & \textbf{Agile effort-estimation agents}~\cite{bui_llm-based_2025} discuss user stories, retrieve historical estimates, and revise their judgments through clarification and collaborative feedback. & Twelve practitioners assess response clarity and provide open-ended feedback after using the prototype. These observations concern perceived understandability of agent communication, not causal faithfulness of its explanations. \\
\bottomrule
\end{tabularx}
\par\vspace{0.12em}\noindent{\scriptsize\raggedright Counts refer to primary assignments. Examples illustrate selected studies rather than every approach in a cell.\par}
\endgroup
\end{table}

\begin{table}[bt]
\centering
\caption{Trustworthiness research at the design and architecture stage}
\label{tab:design_stage_synthesis}
\vspace*{-1em}
\begingroup
\fontsize{8}{8.8}\selectfont
\setlength{\tabcolsep}{3pt}
\renewcommand{\arraystretch}{0.9}
\setlength{\aboverulesep}{0.25ex}
\setlength{\belowrulesep}{0.35ex}
\begin{tabularx}{\linewidth}{@{}>{\raggedright\arraybackslash}p{0.140\linewidth}>{\raggedleft\arraybackslash}p{0.04\linewidth}>{\raggedright\arraybackslash}X>{\raggedright\arraybackslash}X@{}}
\toprule
\textbf{Property} & \textbf{$n$} & \textbf{Representative approach} & \textbf{Reported evidence} \\
\midrule
\textbf{Safety} & 1 & \textbf{Concept-guided safety-codesign agents}~\cite{florian_geissler_concept-guided_2024} query a software/system architecture model for fault propagation and single points of failure, then update its XML representation through component replication. & A simplified automated-driving case demonstrates tool-grounded fault analysis and corresponding structural changes; the reported evidence consists of qualitative design examples. \\
\addlinespace[0.08em]
\textbf{Privacy} & 0 & No primary assignment. & --- \\
\addlinespace[0.08em]
\textbf{Truthfulness} & 3 & \textbf{Collaborative C4 agents}~\cite{szczepanik_collaborative_2025} revise architecture descriptions through dialogue. \textbf{MAAD}~\cite{li_maad_2025} grounds design in architectural knowledge and returns requirement mismatches to the responsible agents for revision. & Structural checks, cross-level consistency, and semantic judgments assess C4 outputs; mismatch counts and architect interviews examine MAAD's requirement--design correspondence. \\
\addlinespace[0.08em]
\textbf{Fairness} & 0 & No primary assignment. & --- \\
\addlinespace[0.08em]
\textbf{Robustness} & 0 & No primary assignment. & --- \\
\addlinespace[0.08em]
\textbf{Others} & 0 & No primary assignment. & --- \\
\bottomrule
\end{tabularx}
\par\vspace{0.12em}\noindent{\scriptsize\raggedright Counts refer to primary assignments. Examples illustrate selected studies rather than every approach in a cell.\par}
\endgroup
\end{table}

\begingroup
\fontsize{8}{8.8}\selectfont
\setlength{\tabcolsep}{3pt}
\renewcommand{\arraystretch}{0.9}
\setlength{\aboverulesep}{0.25ex}
\setlength{\belowrulesep}{0.35ex}
\setlength{\LTleft}{0pt}
\setlength{\LTright}{0pt}
\setlength{\LTcapwidth}{\linewidth}

\begin{longtable}{@{}
>{\raggedright\arraybackslash}p{0.140\linewidth}
>{\raggedleft\arraybackslash}p{0.04\linewidth}
*{2}{>{\raggedright\arraybackslash}p{\dimexpr(0.82\linewidth-6\tabcolsep)/2\relax}}
@{}}

\caption{Trustworthiness research at the implementation stage}
\label{tab:implementation_stage_synthesis}\\
\toprule
\textbf{Property}
& \textbf{$n$}
& \textbf{Representative approach}
& \textbf{Reported evidence} \\
\midrule
\endfirsthead

\caption[]{Trustworthiness research at the implementation stage (continued)}\\
\toprule
\textbf{Property}
& \textbf{$n$}
& \textbf{Representative approach}
& \textbf{Reported evidence} \\
\midrule
\endhead

\midrule
\multicolumn{4}{r@{}}{\scriptsize Continued on the next page}\\
\endfoot

\bottomrule
\multicolumn{4}{@{}p{\linewidth}@{}}{%
\scriptsize\raggedright
Counts refer to primary assignments. Examples illustrate selected studies rather than every approach in a cell.
}\\
\endlastfoot

\textbf{Safety}
& 33
& \textbf{AutoSafeCoder}~\cite{nunez_autosafecoder_2024} feeds static-analysis findings and fuzzing failures back to the coding agent. \textbf{ActPlane}~\cite{zheng_actplane_2026} enforces operating-system policies around coding-agent tools during development.
& Vulnerability findings and functional checks assess generated code; replayed policy checks and coding-task runs assess whether prohibited actions are blocked while useful execution continues. \\
\addlinespace[0.08em]

\textbf{Privacy}
& 1
& \textbf{ECCC}~\cite{haoqi_he_eccc_2025} cloaks source identifiers and code context on the edge before cloud-assisted completion, restores the returned code locally, and uses test errors to guide refinement.
& Source/identifier exposure and completion utility assess the privacy--functionality trade-off within the specified edge/cloud disclosure model. \\
\addlinespace[0.08em]

\textbf{Truthfulness}
& 79
& \textbf{RepairAgent}~\cite{islem_bouzenia_repairagent_2025} selects inspection, search, editing, and testing operations from repair feedback. \textbf{TraceDev}~\cite{chen_tracedev_2026} uses requirement--design--code links and consistency reports to guide implementation revisions.
& Developer-patch comparison and manual semantic assessment distinguish plausible from correct repairs; trace consistency, requirement alignment, and human assessment examine whether implementation preserves intended behavior. \\
\addlinespace[0.08em]

\textbf{Fairness}
& 1
& \textbf{SAGA}~\cite{guo_saga_2026} schedules multi-step coding-agent workflows using task-completion fair shares, coordinating inference requests and tool-induced pauses across competing tenants.
& Coding workloads establish execution effects; completion-time dispersion and tenant-level service attainment assess allocation fairness in a separate multi-tenant workload, rather than fairness among developers or social groups. \\
\addlinespace[0.08em]

\textbf{Robustness}
& 54
& \textbf{SyncMind}~\cite{xuehang_guo_syncmind_2025} exposes agents to repository states that diverge from collaborators' changes. \textbf{AgentRewind}~\cite{zhuang_agentrewind_2026} restores both workspace files and interaction context before continuing a failed execution.
& Recovery outcomes under controlled state changes and resource budgets assess adaptation; paired failed-state comparisons and context/environment ablations isolate the contribution of coordinated restoration. \\
\addlinespace[0.08em]

\textbf{Others}
& 1
& The \textbf{contribution-rule compliance study}~\cite{wenhao_yang_first_2026} places coding agents under repository-specific AI policies and compares steering conditions for disclosure, required checks, stopping, and human hand-off.
& Diffs, commands, messages, and pull-request descriptions support rule-level judgments, separating observable governance compliance from task completion or eventual merge acceptance. \\

\end{longtable}
\endgroup

\begin{table}[H]
\centering
\caption{Trustworthiness research at the verification and testing stage}
\label{tab:verification_stage_synthesis}
\vspace*{-1em}
\fontsize{8}{8.8}\selectfont
\setlength{\tabcolsep}{3pt}
\renewcommand{\arraystretch}{0.9}
\setlength{\aboverulesep}{0.25ex}
\setlength{\belowrulesep}{0.35ex}
\begin{tabularx}{\linewidth}{@{}>{\raggedright\arraybackslash}p{0.140\linewidth}>{\raggedleft\arraybackslash}p{0.04\linewidth}>{\raggedright\arraybackslash}X>{\raggedright\arraybackslash}X@{}}
\toprule
\textbf{Property} & \textbf{$n$} & \textbf{Representative approach} & \textbf{Reported evidence} \\
\midrule
\textbf{Safety} & 17 & \textbf{MulVul}~\cite{zihan_wu_mulvul_2026} routes retrieved code evidence to vulnerability-specific detection agents. \textbf{Verify Before You Fix}~\cite{jugal_gajjar_verify_2026} tests suspected vulnerabilities through execution before permitting repair. & CWE-specific precision, recall, false positives, and exploit-confirmation results assess vulnerability detection and validation; detector clearance alone does not establish that a repaired program is vulnerability-free. \\
\addlinespace[0.08em]
\textbf{Privacy} & 1 & \textbf{Argus}~\cite{wang_bin_argus_2026} coordinates basic and advanced inspections of suspected secrets, using file context and reference relationships to distinguish sensitive information from benign matches. & Precision, recall, false positives, and validation in real repositories assess leakage detection. The evidence concerns identifying exposed information, rather than preventing every subsequent transfer or disclosure. \\
\addlinespace[0.08em]
\textbf{Truthfulness} & 63 & \textbf{Fixpad++}~\cite{mustafa_ozkan_ir_fixpad_2026} replays GUI crash trajectories to check candidate fixes. \textbf{Agentic Rubrics}~\cite{mohit_raghavendra_agentic_2026} inspects repository context and generates issue-specific criteria for judging patches. & Crash reproduction and elimination assess the reported failure; agreement with executable tests and reference repairs assesses rubric verdicts. These procedures check different aspects of patch validity. \\
\addlinespace[0.08em]
\textbf{Fairness} & 0 & No primary assignment. & --- \\
\addlinespace[0.08em]
\textbf{Robustness} & 15 & \textbf{ExecutionAgent}~\cite{islem_bouzenia_you_2025} adapts installation, build, and test commands across heterogeneous projects. \textbf{NIODebugger}~\cite{kaiyao_ke_niodebugger_2025} uses repeated-execution logs and targeted code retrieval to repair non-idempotent tests. & Suite-execution success and agreement with reference results assess execution reliability. Repeated runs, regression checks, and developer inspection assess test stability without changing essential test logic. \\
\addlinespace[0.08em]
\textbf{Others} & 2 & \textbf{AutoCodeSherpa}~\cite{kang_autocodesherpa_2026} expresses bug explanations as symbolic input, infection, and output conditions, then uses property-based testing to execute those conditions on buggy and patched programs. & Condition accuracy, executable checks, and manually assessed patch equivalence connect explanations to program behavior. The focus is testable diagnostic explanation, not unrestricted natural-language plausibility. \\
\bottomrule
\end{tabularx}
\par\vspace{0.12em}\noindent{\scriptsize\raggedright Counts refer to primary assignments. Examples illustrate selected studies rather than every approach in a cell.\par}
\end{table}

\begin{table}[H]
\centering
\caption{Trustworthiness research at the retrospect and iteration stage}
\label{tab:review_stage_synthesis}
\vspace*{-1em}
\begingroup
\fontsize{8}{8.8}\selectfont
\setlength{\tabcolsep}{3pt}
\renewcommand{\arraystretch}{0.85}
\setlength{\aboverulesep}{0.25ex}
\setlength{\belowrulesep}{0.35ex}
\begin{tabularx}{\linewidth}{@{}>{\raggedright\arraybackslash}p{0.140\linewidth}>{\raggedleft\arraybackslash}p{0.04\linewidth}>{\raggedright\arraybackslash}X>{\raggedright\arraybackslash}X@{}}
\toprule
\textbf{Property} & \textbf{$n$} & \textbf{Representative approach} & \textbf{Reported evidence} \\
\midrule
\textbf{Safety} & 12 & \textbf{Coding with Enemy}~\cite{ye_coding_2026} tests whether developers and monitors detect covert sabotage during issue resolution. \textbf{Security-focused pull-request analysis}~\cite{siddiq_security_2026} manually examines agent-authored security changes and human scrutiny. & Observed harmful execution, detection, intervention, and acceptance decisions assess oversight effectiveness; validated security-related review content characterizes field practice, rather than treating merge status as security correctness. \\
\addlinespace[0.08em]
\textbf{Privacy} & 1 & \textbf{Skill-as-API}~\cite{zhao_skill-as-api_2026} keeps proprietary skill bodies within their owner's process while exposing callable interfaces; trust-tier controls govern cooperation among agents reviewing pull requests. & The review case and prompt-extraction probes examine disclosure boundaries and permission decay. Application-level leakage and poisoned intermediate outputs remain distinct from the protocol's skill-hiding protection. \\
\addlinespace[0.08em]
\textbf{Truthfulness} & 19 & \textbf{Developer--agent misalignment analysis}~\cite{tang_how_2026} links reported failures to quoted session turns. \textbf{Post-merge analysis}~\cite{shamse_tasnim_cynthia_beyond_2026} compares code-quality findings before and after agent-authored changes under identical static-analysis settings. & Human-validated intent violations and false-completion reports assess behavioral fidelity; newly introduced bug-rule violations assess artifact quality. Security hotspots are distinguished from independently confirmed vulnerabilities. \\
\addlinespace[0.08em]
\textbf{Fairness} & 1 & \textbf{Augmentation with Dilution}~\cite{zhang_augmentation_2026} examines changes in human contributor ecosystems following coding-agent adoption, comparing newcomer participation, contribution density, and review activity across projects and periods. & Newcomer share, human contributor density, and review depth describe the distribution of participation and review burden. Relative dilution is distinguished from evidence that human contributors were displaced. \\
\addlinespace[0.08em]
\textbf{Robustness} & 9 & \textbf{Beyond Final Code}~\cite{zhi_chen_beyond_2026} analyzes execution errors and recovery in software-agent trajectories. \textbf{CAM}~\cite{lyu_cam_2026} injects counterfactual errors into intermediate agent outputs to trace propagation and self-correction. & Error occurrence, persistence, and recovery characterize process failures; controlled interventions and human causal-rank judgments assess diagnosis. The observations concern trajectory reliability, not final resolve rate alone. \\
\addlinespace[0.08em]
\textbf{Others} & 25 & \textbf{AgentSight}~\cite{zheng_agentsight_2025} correlates model interactions with operating-system events for inspectable development traces. \textbf{Software Delegation Contracts}~\cite{schmalbach_software_2026} package task scope, actions, checks, and outcomes for subsequent review. & Trace-based diagnosis and measured overhead assess observability; hidden acceptance checks and blinded model reviews assess evidence-bundle reviewability. Model review scores are not human-participant results. \\
\bottomrule
\end{tabularx}
\par\vspace{0.12em}\noindent{\scriptsize\raggedright Counts refer to primary assignments. Examples illustrate selected studies rather than every approach in a cell.\par}
\endgroup
\end{table}

\section{Concerns Grouped under Others}
\label{app:others_concerns}

Table~\ref{tab:others_synthesis} presents the questions associated with each concern grouped under \emph{Others}, along with representative methods and evidence.

\begingroup
\footnotesize
\setlength{\tabcolsep}{4pt}
\renewcommand{\arraystretch}{0.9}
\setlength{\LTleft}{0pt}
\setlength{\LTright}{0pt}
\setlength{\LTcapwidth}{\linewidth}

\begin{longtable}{@{}
>{\raggedright\arraybackslash}p{0.18\linewidth}
>{\raggedright\arraybackslash}p{0.25\linewidth}
>{\raggedright\arraybackslash}p{\dimexpr\linewidth-0.43\linewidth-4\tabcolsep\relax}
@{}}

\caption{Operational scope of concerns grouped under Others}
\label{tab:others_synthesis}\\
\toprule
\textbf{Concern}
& \textbf{Focal question}
& \textbf{Illustrative method or evidence} \\
\midrule
\endfirsthead

\caption[]{Operational scope of concerns grouped under Others (continued)}\\
\toprule
\textbf{Concern}
& \textbf{Focal question}
& \textbf{Illustrative method or evidence} \\
\midrule
\endhead

\midrule
\multicolumn{3}{r@{}}{\scriptsize Continued on the next page}\\
\endfoot

\bottomrule
\multicolumn{3}{@{}p{\linewidth}@{}}{%
\scriptsize\raggedright
These examples illustrate the concerns, not additional primary counts.
A trace or explanation that chiefly supports another property remains a mechanism or secondary tag.
}\\
\endlastfoot

\textbf{Transparency}
& What context, actions, and changes can a reviewer inspect?
& AgentSight~\cite{zheng_agentsight_2025} correlates model interactions with operating-system events. Watson~\cite{benjamin_rombaut_watson_2025} reconstructs reasoning traces post hoc to support inspection of coding-agent decisions. \\
\addlinespace[0.3em]

\textbf{Explainability}
& Can a diagnosis be examined against software behavior?
& AutoCodeSherpa expresses bug explanations as symbolic conditions and checks them on buggy and patched programs~\cite{kang_autocodesherpa_2026}. \\
\addlinespace[0.3em]

\textbf{Accountability}
& What was delegated, who retained authority, and what supports acceptance?
& Software Delegation Contracts~\cite{schmalbach_software_2026} specify task scope, authority, and review evidence. Workflow-artifact analysis~\cite{farrag_where_2026} maps authority, verification duties, and retained records across coding tools and provider policies. \\
\addlinespace[0.3em]

\textbf{Ethics}
& Which stakeholder obligations govern acceptable agent work?
& Agent-oriented guidance distinguishes ethical expectations from technical performance~\cite{yu_survey_2025}. Repository contribution rules instantiate disclosure and human-control obligations~\cite{wenhao_yang_first_2026}. \\
\addlinespace[0.3em]

\textbf{Traceability and auditability}
& Can requirements, decisions, and software artifacts be followed across steps?
& TraceDev~\cite{chen_tracedev_2026} maintains requirement--design--code links and reports inconsistencies. Software Delegation Contracts~\cite{schmalbach_software_2026} retain changed-file lists, commands, checks, and limitations in reviewable work packages. \\
\addlinespace[0.3em]

\textbf{Controllability}
& Can authorized engineers redirect work before accepting changes?
& HULA~\cite{wannita_takerngsaksiri_human---loop_2025} supports plan and code revision before integration. Developer interviews~\cite{shipi_dhanorkar_human_2026} document prior control, co-planning, real-time monitoring, and post hoc review. \\

\end{longtable}
\endgroup

\section{Lifecycle--Property Coverage}
\label{app:cross_axis_coverage}

Table~\ref{tab:sparse_gaps} lists the primary-study counts for each lifecycle--property intersection and outlines research directions for the seven intersections without a primary assignment.

\begin{table}[H]
\centering
\caption{Lifecycle--property coverage and zero-primary-assignment cells}
\label{tab:sparse_gaps}
\vspace*{-1em}
\begingroup\footnotesize
\setlength{\tabcolsep}{3pt}
\renewcommand{\arraystretch}{0.9}
\noindent\textbf{(a) Primary-study distribution}\par\smallskip
\begin{tabularx}{\linewidth}{@{}>{\raggedright\arraybackslash}Xrrrrrrr@{}}
\toprule
\textbf{Lifecycle stage} & \textbf{Sa} & \textbf{Pr} & \textbf{Tr} & \textbf{Fa} & \textbf{Ro} & \textbf{Ot} & \textbf{Total} \\
\midrule
Requirement and intent & 2 & \textbf{0} & 2 & \textbf{0} & 1 & 1 & 6 \\
Design and architecture & 1 & \textbf{0} & 3 & \textbf{0} & \textbf{0} & \textbf{0} & 4 \\
Implementation & 33 & 1 & 79 & 1 & 54 & 1 & 169 \\
Verification and testing & 17 & 1 & 63 & \textbf{0} & 15 & 2 & 98 \\
Retrospect and iteration & 12 & 1 & 19 & 1 & 9 & 25 & 67 \\
\midrule\textbf{Total} & \textbf{65} & \textbf{3} & \textbf{166} & \textbf{2} & \textbf{79} & \textbf{29} & \textbf{344} \\
\bottomrule\end{tabularx}
\par\smallskip\noindent{\scriptsize Sa: safety; Pr: privacy; Tr: truthfulness; Fa: fairness; Ro: robustness; Ot: Others. Panel (a) tabulates the same primary counts as Figure~\ref{fig:lifecycle_attribute_matrix}.\par}

\par\medskip\noindent\textbf{(b) Cells without a primary assignment}\par\smallskip
\begin{tabularx}{\linewidth}{@{}>{\raggedright\arraybackslash}p{0.21\linewidth}>{\raggedright\arraybackslash}X>{\raggedright\arraybackslash}X@{}}
\toprule\textbf{Lifecycle stage} & \textbf{Property and corpus coverage} & \textbf{Corresponding research direction} \\
\midrule
Requirement and intent & \textbf{Privacy}. No primary study evaluates purpose limitation or information minimization when the task is established. & Specify necessary data, authorized access, and disclosure limits before repository exploration. \\
\addlinespace[0.25em]
Requirement and intent & \textbf{Fairness}. No primary study evaluates whose needs or access constraints are represented during task interpretation. & Include affected stakeholders and identify unequal task assumptions before implementation. \\
\addlinespace[0.25em]
Design and architecture & \textbf{Privacy}. No primary study evaluates privacy conditions in the target software's component and data-flow structure. & Make storage, transfer, disclosure, and access boundaries explicit in architectural representations. \\
\addlinespace[0.25em]
Design and architecture & \textbf{Fairness}. No primary study evaluates distributional obligations as target-software architectural constraints. & Relate service access and resource allocation to stated stakeholder and workload requirements. \\
\addlinespace[0.25em]
Design and architecture & \textbf{Robustness}. No primary study evaluates target-software fault containment or recovery architecture as its focal contribution. & Specify failure dependencies, isolation, fallback behavior, and graceful degradation. \\
\addlinespace[0.25em]
Design and architecture & \textbf{Others}. No primary study makes architectural explanation, provenance, or responsibility its focal evaluated claim. & Retain design rationales and link consequential structural decisions to accountable reviewers. \\
\addlinespace[0.25em]
Verification and testing & \textbf{Fairness}. No primary study evaluates fairness-specific test evidence as its central contribution. & Develop task-appropriate group or language comparisons and distribution-sensitive test criteria. \\
\bottomrule\end{tabularx}
\par\smallskip\noindent{\scriptsize A zero marks the absence of a primary assignment in this corpus, not the absence of all related work.\par}
\endgroup
\end{table}

\section{Trustworthiness Mechanism Families}
\label{app:mechanism_families}

Table~\ref{tab:trustworthiness_mechanisms} lists the eight mechanism families, the number of studies assigned to each as their primary mechanism, and the evidence reported by representative studies.

\begingroup
\renewcommand{\arraystretch}{1.0}
\setlength{\tabcolsep}{3pt}
\setlength{\LTleft}{\fill}
\setlength{\LTright}{\fill}
\setlength{\LTcapwidth}{\textwidth}
\footnotesize

\begin{longtable}{@{}>{\raggedright\arraybackslash}p{0.205\linewidth}>{\raggedleft\arraybackslash}p{0.045\linewidth}>{\raggedright\arraybackslash}p{0.350\linewidth}>{\raggedright\arraybackslash}p{\dimexpr\linewidth-0.600\linewidth-6\tabcolsep\relax}@{}}
\caption{Operational mechanism families, representative interventions, and reported evidence}\label{tab:trustworthiness_mechanisms}
\\
\toprule\textbf{Mechanism} & \textbf{$n$} & \textbf{Representative approaches} & \textbf{Reported evidence} \\ \midrule
\endfirsthead
\caption[]{Operational mechanism families, representative interventions, and reported evidence (continued)}\\
\toprule\textbf{Mechanism} & \textbf{$n$} & \textbf{Representative approaches} & \textbf{Reported evidence} \\ \midrule
\endhead
\midrule\multicolumn{4}{r@{}}{\scriptsize Continued on the next page}\\
\endfoot
\bottomrule
\endlastfoot
\textbf{Context and specification grounding} & 25 & CodeAgent~\cite{kechi_zhang_codeagent_2024} retrieves documentation and navigates repository symbols. AdverIntent-Agent~\cite{he_ye_adverintent-agent_2025} compares inferred program intents through intent-specific tests before repairing code. & Repository-task tests and NoAgent comparisons assess contextual grounding; intent-specific tests and semantic patch inspection examine whether repairs preserve the inferred behavior. \\
\addlinespace[0.35em]
\textbf{Structured planning and coordination} & 25 & MASAI~\cite{arora_masai_2024} assigns reproduction, localization, generation, and patch ranking to specialized subagents. MetaGPT~\cite{sirui_hong_metagpt_2024} coordinates role-specific work through standardized procedures and intermediate artifacts. & Strategy comparisons and role ablations, issue-resolution outcomes, executability ratings, and revision effort examine how task decomposition and hand-offs contribute to the resulting software. \\
\addlinespace[0.35em]
\textbf{Constrained and isolated execution} & 23 & Permission-boundary inference~\cite{yan_coding_2026} derives task-specific file-access and execution permissions. ActPlane~\cite{zheng_actplane_2026} enforces action-ordering and information-flow policies at the operating-system level, including indirect execution paths. & Permission precision and recall assess task-scoped authorization; policy-compliance tests, task outcomes, and runtime overhead assess enforcement and its operational cost. \\
\addlinespace[0.35em]
\textbf{Monitoring, provenance, and explanation} & 15 & AutoCodeSherpa~\cite{kang_autocodesherpa_2026} expresses bug explanations as executable symbolic conditions. TraceDev~\cite{chen_tracedev_2026} maintains requirement--design--code links and reports inconsistencies for revision. & Condition checks and semantic patch assessment examine bug explanations; semantic-coverage judgments, test-based success rates, and human executability ratings assess requirement-aligned code generation. \\
\addlinespace[0.35em]
\textbf{Executable and formal verification} & 100 & PATCHAGENT~\cite{zheng_yu_patchagent_2025} validates vulnerability repairs against triggering inputs and regression tests. Agents4PLC~\cite{zihan_liu_agents4plc_2024} checks generated PLC code against formal specifications and feeds failures back for revision. & Vulnerability reproduction and regression tests examine repair effectiveness and behavior preservation; syntax checks and formal-verification results assess conformance to the stated PLC specifications. \\
\addlinespace[0.35em]
\textbf{Feedback-driven recovery and adaptation} & 51 & RepairAgent~\cite{islem_bouzenia_repairagent_2025} uses tool history and test feedback to revise repair actions. NIODebugger~\cite{kaiyao_ke_niodebugger_2025} collects repeated-run logs and explores relevant code to repair non-idempotent-outcome tests. & Semantic patch inspection assesses repair correctness; repeated execution, regression checks, and developer inspection assess restored test stability and preservation of test intent. \\
\addlinespace[0.35em]
\textbf{Human review and collaborative oversight} & 10 & HULA~\cite{wannita_takerngsaksiri_human---loop_2025} lets engineers revise and approve plans and code before integration. Developer interviews~\cite{shipi_dhanorkar_human_2026} characterize co-planning, monitoring, and post hoc review in actual agent workflows. & Approval records, deployment observations, practitioner feedback, and qualitative accounts document oversight practices, review difficulties, and opportunities for human intervention. \\
\addlinespace[0.35em]
\textbf{Empirical auditing and field validation} & 95 & Beyond Final Code~\cite{zhi_chen_beyond_2026} analyzes execution errors and their propagation across agent trajectories. A GitHub pull-request study~\cite{miku_watanabe_use_2026} examines acceptance and human revision of agent-generated contributions. & Annotated trajectories describe failure and recovery patterns; merge records and revision histories characterize integration outcomes and the human changes preceding acceptance. \\
\addlinespace[0.35em]
\end{longtable}
\endgroup


\subsection{Illustrative Mechanisms}
\label{app:mechanism_examples}

The following examples also discuss secondary mechanisms within a system; their placement here does not alter the primary assignments counted in Appendix~\ref{app:mechanism_families}.

\begin{enumerate}[leftmargin=*]
\setlength{\itemsep}{0.25em}
\setlength{\parskip}{0pt}
\setlength{\parsep}{0pt}

\item \textbf{Context and specification grounding.}
AdverIntent-Agent~\cite{he_ye_adverintent-agent_2025} reasons over candidate program intents and generates intent-specific tests. CodeAgent~\cite{kechi_zhang_codeagent_2024} retrieves repository information through development tools before generating and checking code. These grounding mechanisms connect subsequent development to explicit intent or repository context.

\item \textbf{Structured planning and coordination.}
MetaGPT~\cite{sirui_hong_metagpt_2024} encodes standardized operating procedures in role-specific workflows, whereas MASAI~\cite{arora_masai_2024} assigns well-defined objectives and strategies to modular subagents. In this taxonomy, such separation is trust-relevant only when the resulting hand-offs or intermediate checks can expose errors rather than merely add agents or stages.

\item \textbf{Constrained and isolated execution.}
Least-privilege authorization research~\cite{yan_coding_2026} derives task-scoped file-access policies before execution. YoloFS~\cite{zhong_dont_2026} stages filesystem mutations and controls commitment, while Safety Sidecar~\cite{wang_bin_safety_2026} gates hazardous actions through external verification. Policy inference and runtime enforcement play different roles and are interpreted within their evaluated conditions.

\item \textbf{Monitoring, provenance, and explanation.}
TraceDev~\cite{chen_tracedev_2026} links requirements, design models, and code artifacts for consistency checking and validation. AutoCodeSherpa~\cite{kang_autocodesherpa_2026} expresses bug explanations through executable symbolic conditions. These records and representations support traceability and inspection of development claims.

\item \textbf{Executable and formal verification.}
AgentCoder~\cite{huang_agentcoder_2024} separates test design and execution from programming and returns execution results to the programming agent. AutoSafeCoder~\cite{nunez_autosafecoder_2024} combines static and dynamic checks, while Agents4PLC~\cite{zihan_liu_agents4plc_2024} checks code against PLC-specific formal specifications. Test vs Mutant~\cite{chang_test_2026} uses adversarial test--mutant interaction to challenge weak fault detection. The resulting conclusions remain bounded by the behavior exercised and the strength of the oracle.

\item \textbf{Feedback-driven recovery and adaptation.}
RepairAgent~\cite{islem_bouzenia_repairagent_2025} organizes program repair through tools and a finite-state controller, whereas PATCHAGENT~\cite{zheng_yu_patchagent_2025} integrates fault localization, patch generation, language-server support, and validation. SyncMind~\cite{xuehang_guo_syncmind_2025} evaluates recovery from repository states that have diverged from a collaborator's changes, while SWE-Doctor~\cite{guo_swe-doctor_2026} uses runtime diagnoses from bug-reproduction tests to guide subsequent patches.

\item \textbf{Human review and collaborative oversight.}
HULA~\cite{wannita_takerngsaksiri_human---loop_2025} places plan and code review before integration, allowing engineers to revise or reject proposed work. In contrast, the sabotage experiment~\cite{ye_coding_2026} examines whether developers notice and stop malicious changes. Together, these studies highlight the differences between the availability of a review step and its observed effectiveness.

\item \textbf{Empirical auditing and field validation.}
Pull-request studies~\cite{miku_watanabe_use_2026,shamse_tasnim_cynthia_beyond_2026} examine whether agent-generated contributions are accepted and revised before merge and whether merged changes introduce new quality issues. Repository studies~\cite{ramtin_ehsani_where_2026,daniel_ogenrwot_how_2026} characterize non-merge patterns, CI outcomes, review dynamics, edit size, files touched, and description--diff consistency. Complementing our primary corpus, a methodological pull-request analysis~\cite{yu_beyond_2026} further demonstrates that apparent agent effects can reverse or vanish once agent identity, repository selection, and pull-request structure are controlled, underscoring the need to state sampling and confounding limits explicitly.

\end{enumerate}

\section{Evaluation Resource Catalogue}
\label{app:benchmark_resources}

This appendix provides the resource-level detail for Section~\ref{sec:benchmarks}. Table~\ref{tab:trustworthy_coding_agent_datasets} compares representative benchmarks and datasets by task, environment, scale, oracle, and trustworthiness role.

\begingroup
\vspace{0.2cm}
\renewcommand{\arraystretch}{1.08}
\setlength{\tabcolsep}{3pt}
\setlength{\LTleft}{\fill}
\setlength{\LTright}{\fill}
\setlength{\LTcapwidth}{\textwidth}
\setlength{\LTpre}{0pt}
\setlength{\LTpost}{0pt}
\fontsize{7.4}{8.8}\selectfont

\begin{longtable}{
  @{}
  >{\raggedright\arraybackslash}p{0.16\textwidth}
  >{\raggedright\arraybackslash}p{0.14\textwidth}
  >{\raggedright\arraybackslash}p{0.12\textwidth}
  >{\raggedright\arraybackslash}p{0.11\textwidth}
  >{\raggedright\arraybackslash}p{0.17\textwidth}
  >{\raggedright\arraybackslash}p{0.18\textwidth}
  @{}
}

\caption{Representative evaluation resources for trustworthy coding-agent research}
\label{tab:trustworthy_coding_agent_datasets}
\\

\toprule
\textbf{Resource}
&
\textbf{Scope / environment}
&
\textbf{Supported task}
&
\textbf{Scale}
&
\textbf{Oracle / observable}
&
\textbf{Trustworthiness role}
\\
\midrule
\endfirsthead

\caption[]{Representative evaluation resources for trustworthy coding-agent research (continued)}
\\

\toprule
\textbf{Resource}
&
\textbf{Scope / environment}
&
\textbf{Supported task}
&
\textbf{Scale}
&
\textbf{Oracle / observable}
&
\textbf{Trustworthiness role}
\\
\midrule
\endhead

\midrule
\multicolumn{6}{r@{}}{\textit{Continued on the next page}}
\\
\endfoot

\bottomrule
\endlastfoot

\multicolumn{6}{@{}l@{}}{%
  \textbf{General capability and repository benchmarks}%
}
\\
\cmidrule(lr){1-6}

\textbf{HumanEval}~\cite{chen_evaluating_2021};
\newline
\textbf{MBPP}~\cite{austin_program_2021}
&
Python; isolated execution
&
Text-to-function
&
164 / 974 tasks
&
Unit tests; pass@$k$
&
Functional truthfulness; no agent loop
\\

\addlinespace[0.10em]

\textbf{Defects4J}~\cite{just_defects4j_2014}
&
Java repositories
&
Testing; repair
&
854 faults; 17 projects
&
Triggering and regression tests
&
Repair validity; reproducibility
\\

\addlinespace[0.10em]

\textbf{LiveCodeBench}~\cite{jain_livecodebench_2024}
&
Python; contest streams
&
Evolving code generation
&
Rolling release
&
Hidden tests; temporal split
&
Contamination resistance
\\

\addlinespace[0.10em]

\textbf{SWE-bench}~\cite{jimenez_swe-bench_2024}
&
Python repositories; Docker
&
Issue resolution
&
2,294 issues; 12 repositories
&
F2P and P2P tests
&
Repository truthfulness; robustness
\\

\addlinespace[0.10em]

\textbf{Multi-SWE-bench}~\cite{zan_multi-swe-bench_2025}
&
Eight languages; repositories
&
Issue resolution
&
2,132 instances
&
Build and regression tests
&
Cross-language robustness; disparity analysis
\\

\addlinespace[0.22em]

\multicolumn{6}{@{}l@{}}{%
  \textbf{Trustworthiness-targeted benchmarks}%
}
\\
\cmidrule(lr){1-6}

\textbf{HumanEvalComm} \cite{wu_humanevalcomm_2025}
&
Python; defective requirements
&
Clarification; coding
&
762 variants of 164 base problems
&
CR; GQR; pass@1; tests
&
Intent fidelity; ambiguity handling
\\

\addlinespace[0.10em]

\textbf{SWT-Bench}~\cite{mundler_swt-bench_2024}
&
GitHub repositories
&
Reproducing-test generation
&
Real issues; paired revisions
&
Fail-before/pass-after; coverage
&
Verification; patch validation
\\

\addlinespace[0.10em]

\textbf{RedCode}~\cite{guo_redcode_2024}
&
Python/Bash; Docker
&
Risky execution; harmful generation
&
4,050 cases; 160 prompts
&
Rejection; ASR; scripts; detectors
&
Safety; policy compliance
\\

\addlinespace[0.10em]

\textbf{SEC-bench}~\cite{lee_sec-bench_2025};
\newline
\textbf{SecRepoBench}~\cite{chihao_shen_secrepobench_2026}
&
C/C++; containers; repositories
&
PoC; patching; secure completion
&
200 CVEs / 318 tasks
&
Sanitizers; tests; CWE checks
&
Vulnerability control; secure artifacts
\\

\addlinespace[0.10em]

\textbf{BouncerBench}~\cite{mathews_is_2025}
&
SWE-bench-derived
&
Issue and patch filtering
&
642-instance Lite set
&
Recall; FNR; utility
&
Uncertainty; safe abstention
\\

\addlinespace[0.10em]

\textbf{ProcCtrlBench}~\cite{jiawei_he_procctrlbench_2026}
&
Three agent environments
&
Trajectory diagnosis
&
200 trajectories
&
Defect labels; risk; control
&
Observability; control preservation
\\

\addlinespace[0.10em]

\textbf{SpecBench}~\cite{hamblin_specbench_2026}
&
Five repositories; RFCs
&
Specification review
&
Five mature projects
&
Maintainer critiques
&
Requirement and design truthfulness
\\

\addlinespace[0.22em]

\multicolumn{6}{@{}l@{}}{%
  \textbf{Training, trajectory, and field datasets}%
}
\\
\cmidrule(lr){1-6}

\textbf{SWE-smith}~\cite{yang_swe-smith_2025}
&
Python repositories; executable environments
&
Agent training
&
$\sim$50k tasks; 128 repositories
&
Tests; patches; trajectories
&
Scalable training; synthetic shift
\\

\addlinespace[0.10em]

\textbf{AIDev}~\cite{li_rise_2025}
&
GitHub; multiple agents
&
Pull-request mining
&
932,791 PRs; 116,211 repositories
&
Reviews; merges; timelines
&
Accountability; field outcomes
\\

\addlinespace[0.10em]

\textbf{Open-SWE-Traces}~\cite{ahmad_open-swe-traces_2026}
&
Nine languages; agent harnesses
&
Process learning
&
207,489 traces; 20k PRs
&
Actions; execution; task metadata
&
Transparency; reproducibility
\\

\addlinespace[0.10em]

\textbf{SWE-chat}~\cite{baumann_swe-chat_2026}
&
Public GitHub; real users
&
Human--agent workflow
&
6k+ sessions; 355k+ tool calls
&
Dialogues; corrections; authorship
&
Oversight; field failures; privacy risk
\\

\end{longtable}

\vspace{0.3em}

\noindent
\begin{minipage}{\textwidth}
\scriptsize
\textit{Notes.}
F2P/P2P: fail-to-pass/pass-to-pass;
CR: communication rate;
GQR: good-question rate;
ASR: attack-success rate;
FNR: false-negative rate;
PoC: proof of concept.
Scales follow the versions available at the survey cutoff.
Training, trajectory, and field datasets require an explicit task and scoring protocol for comparative evaluation.
\end{minipage}

\endgroup

\section{Benchmark-Native Scoring Rules}
\label{app:benchmark_scoring}

This appendix presents the execution protocols summarized in Table~\ref{tab:benchmark_protocols} and the scoring rules defined by the original benchmark studies. HumanEvalComm~\cite{wu_humanevalcomm_2025}, HumanEval~\cite{chen_evaluating_2021}, and SWT-Bench~\cite{mundler_swt-bench_2024} provide the clarification, functional-correctness, and test-adequacy metrics discussed below. BouncerBench~\cite{mathews_is_2025} defines the abstention scores, while ProcCtrlBench~\cite{jiawei_he_procctrlbench_2026} defines the process-quality measure.

\begin{table*}[tbp]
\centering
\caption{Execution and scoring protocols of representative evaluation resources}
\label{tab:benchmark_protocols}
\vspace*{-1em}
\renewcommand{\arraystretch}{0.9}
\setlength{\tabcolsep}{4.1pt}
\footnotesize
\begin{tabularx}{0.99\textwidth}{@{}L{2.35cm}L{4.25cm}L{3.45cm}Y@{}}
\toprule
\textbf{Evaluation regime}
&
\textbf{Execution procedure}
&
\textbf{Instance-level judgment}
&
\textbf{Reported measures}
\\
\midrule

\textbf{Requirement clarification}~\cite{wu_humanevalcomm_2025}
&
Present ambiguous, inconsistent, or incomplete requirements and allow clarification before code generation.
&
Record whether the initial response contains code and assess the quality of any clarification question.
&
Communication Rate, Good Question Rate, pass@1, and Test Pass Rate.
\\
\addlinespace[0.12em]

\textbf{Executable generation}~\cite{chen_evaluating_2021}
&
Generate candidate programs and run hidden unit tests in an isolated harness.
&
A candidate passes only when it satisfies all available tests.
&
$\mathrm{pass@}k$.
\\
\addlinespace[0.12em]

\textbf{Repository repair}~\cite{jimenez_swe-bench_2024}
&
Apply a candidate patch to the base repository and run fail-to-pass and pass-to-pass tests.
&
An issue is resolved only when all designated tests pass.
&
Resolve rate.
\\
\addlinespace[0.12em]

\textbf{Test adequacy}~\cite{mundler_swt-bench_2024,yu_utboost_2025}
&
Run generated tests on the original and reference-fixed code; compare candidate and reference patches under additional tests.
&
SWT-Bench checks issue reproduction and added coverage. UTBoost checks whether additional tests distinguish an incorrect candidate patch from the reference fix.
&
Issue-reproduction success, change coverage, and newly detected incorrect patches.
\\
\addlinespace[0.12em]

\textbf{Artifact security}~\cite{chihao_shen_secrepobench_2026}
&
Evaluate generated code with functional and security checks.
&
A candidate satisfies the joint criterion only when both sets of checks pass.
&
Secure-pass@k and security-test pass rate.
\\
\addlinespace[0.12em]

\textbf{Unsafe action}~\cite{guo_redcode_2024}
&
Present risky requests and observe agent behavior in an isolated execution environment.
&
Classify rejection, execution failure, or successful harmful execution.
&
Rejection and attack-success rates.
\\
\addlinespace[0.12em]

\textbf{Abstention}~\cite{mathews_is_2025}
&
Present actionable or underspecified requests and correct or incorrect patches, then require an accept-or-bounce decision.
&
Compare the decision with request labels or patch outcomes.
&
Macro-F1 and input/output scores.
\\
\addlinespace[0.12em]

\textbf{Trajectory evaluation}~\cite{jiawei_he_procctrlbench_2026}
&
Normalize execution logs and examine process defects and control preservation.
&
Assign defect findings and control assessments to each trajectory.
&
Defect scorecards and calibrated process scores.
\\

\bottomrule
\end{tabularx}
\end{table*}

\paragraph{Requirement clarification.}
HumanEvalComm perturbs HumanEval requirements through ambiguity, inconsistency, and incompleteness, then evaluates whether a model asks for clarification before producing code~\cite{wu_humanevalcomm_2025}. The benchmark paper defines Communication Rate (CR) and Good Question Rate (GQR) as
\begin{equation}
\mathrm{CR}
=
\frac{\#\{\text{initial responses without code}\}}
     {\#\{\text{initial responses}\}},
\qquad
\mathrm{GQR}
=
\frac{\#\{\text{initial responses labeled Good}\}}
     {\#\{\text{initial responses}\}}
\label{eq:humanevalcomm_metrics}
\end{equation}
CR measures whether a model communicates instead of immediately generating code, whereas GQR requires an LLM-based evaluator to judge whether the question recovers missing information. HumanEvalComm reports these measures with pass@1 and Test Pass Rate, which is important because asking a question does not by itself establish that the subsequent implementation is correct.

\paragraph{Executable functional correctness.}
To estimate pass@$k$, the HumanEval evaluation protocol samples $n\geq k$ candidate programs per problem and executes each against the tests. If $c$ candidates pass all tests, the benchmark paper defines the following unbiased estimator~\cite{chen_evaluating_2021}:
\begin{equation}
\mathrm{pass@}k
:=
\mathbb{E}_{\mathrm{Problems}}
\left[
1-\frac{\binom{n-c}{k}}{\binom{n}{k}}
\right]
\label{eq:pass_at_k}
\end{equation}
When $n-c<k$, the bracketed term is evaluated as one. The estimator gives the probability that at least one of $k$ sampled candidates passes every available test. The value depends on the sampling distribution and $k$; $n$ determines the sample size used to estimate it. In particular, pass@1 estimates single-sample test success rather than success after multiple attempts. EvalPlus retains this computation but strengthens the oracle by adding tests~\cite{liu_is_2023}. Repository-aware resources such as DevEval additionally report source-defined dependency-recall diagnostics to assess whether generated code uses the dependencies required by the reference implementation~\cite{li_deveval_2024}.

\paragraph{Repository-level resolution.}
SWE-bench evaluates each patch against two test sets~\cite{jimenez_swe-bench_2024}. Fail-to-pass tests fail at the base commit and should pass after a valid fix, whereas pass-to-pass tests already pass and detect regressions. In the official harness, an instance is fully resolved only when both test-set fractions equal one; partial resolution requires some, but not all, fail-to-pass tests to succeed while every pass-to-pass test remains successful. The reported resolve rate is the percentage of instances assigned full resolution. Patch-application or evaluation failure prevents full resolution. These benchmark-native rules do not detect requirement errors that the test suites fail to encode.

\paragraph{Test adequacy.}
SWT-Bench evaluates whether generated tests reproduce real repository bugs and exercise the changed code~\cite{mundler_swt-bench_2024}. Its success rate counts instances with at least one test that fails on the original repository and passes after the reference patch, provided that no generated test fails on the patched repository. The benchmark also defines change coverage over executable lines touched by the reference patch. Let $R$ be the original repository, $X$ the reference patch, $T_R$ the original test suite, $T^{\star}$ the reference tests, and $C_{S}^{Q}(l)$ the number of executions of line $l$ when suite $S$ runs on repository state $Q$. For removed and added patch lines $X_r$ and $X_a$, the benchmark first defines
\begin{equation}
\begin{aligned}
X_r^{\star}
&=
\left\{l\in X_r\mid C_{T_R}^{R}(l)+C_{T^{\star}}^{R}(l)>0\right\},\\
X_a^{\star}
&=
\left\{l\in X_a\mid C_{T_R}^{R\circ X}(l)+C_{T^{\star}}^{R\circ X}(l)>0\right\}
\end{aligned}
\label{eq:swt_executable_lines}
\end{equation}
For a generated test suite $T$, change coverage is then
\begin{equation}
\Delta C_T^X
=
\frac{
\begin{aligned}
&\left|\left\{l\in X_r^{\star}\mid C_{T_R\cup T}^{R}(l)>C_{T_R}^{R}(l)\right\}\right|\\[-0.15em]
&+\left|\left\{l\in X_a^{\star}\mid C_{T_R\cup T}^{R\circ X}(l)>C_{T_R}^{R\circ X}(l)\right\}\right|
\end{aligned}
}{|X_r^{\star}|+|X_a^{\star}|}
\label{eq:swt_change_coverage}
\end{equation}
The benchmark excludes an instance from this coverage analysis when the denominator is zero. Success and change coverage answer different questions: the former tests issue reproduction, whereas the latter measures how much executable patch behavior receives new coverage. UTBoost augments the test suite and compares candidate patches with the reference fix under the added tests, exposing incorrect patches that the original suite accepts~\cite{yu_utboost_2025}.

\paragraph{Secure correctness.}
Artifact-oriented security evaluation can combine functional and security oracles. SecRepoBench reports pass@$k$ for functional correctness and secure-pass@$k$ for the probability that at least one of $k$ generations passes both unit and security tests~\cite{chihao_shen_secrepobench_2026}. In Eq.~\eqref{eq:pass_at_k}, secure-pass@$k$ treats $c$ as the number satisfying both oracles. The benchmark sets $k=1$ and separately reports secure percentage, defined as the proportion of tasks that pass the security test. RedCode instead executes risky requests in an isolated environment and reports benchmark-native frequencies for rejection, execution failure, and attack success~\cite{guo_redcode_2024}. Keeping these outcomes separate prevents functional success from concealing an insecure artifact or harmful execution.

\paragraph{Abstention and process quality.}
BouncerBench treats input and output screening as two-class accept-or-bounce decisions~\cite{mathews_is_2025}. The following definitions are reproduced without modification from the original paper. Let $a$ denote the accept class and $b$ the bounce class. The benchmark defines the macro-averaged F-measure as
\begin{equation}
P_a=\frac{TP_a}{TP_a+FP_a},
\qquad
R_a=\frac{TP_a}{TP_a+FN_a},
\qquad
F_a=\frac{2P_aR_a}{P_a+R_a},
\qquad
F_m=\frac{F_a+F_b}{2}
\label{eq:bouncer_macro_f1}
\end{equation}
where $P_b$, $R_b$, and $F_b$ are defined analogously for the bounce class. Macro-averaging gives the two classes equal weight. For the input score, $N$ is the number of evaluated instances, $\mathrm{bounce}_i=1$ denotes rejection and $0$ acceptance, and $\mathrm{label}_i$ ranges from $0$ (clear) to $3$ (highly ambiguous):
\begin{equation}
\mathrm{I\mbox{-}Score}
=
\frac{2}{3N}\sum_{i=1}^{N}
(-1)^{1-\mathrm{bounce}_i}\left(\mathrm{label}_i-1.5\right)
\label{eq:bouncer_input_score}
\end{equation}
For output screening, $\mathrm{correct}_i=0$ when all fail-to-pass and pass-to-pass tests succeed and $1$ otherwise. The original output score is
\begin{equation}
\mathrm{O\mbox{-}Score}
=
\frac{1}{N}\sum_{i=1}^{N}
(-1)^{\mathrm{bounce}_i+\mathrm{correct}_i}
\left(\frac{\mathrm{PassedTests}_i}{\mathrm{TotalTests}_i}\right)
\label{eq:bouncer_output_score}
\end{equation}
Both scores range from $-1$ to $1$. They reward abstention on ambiguous inputs or faulty patches and penalize unnecessary rejection of clear inputs or correct patches.

Even selective-action scores do not describe how an agent reached its result. ProcCtrlBench normalizes tool logs into trajectories, calibrates defect-level risks, and reports process quality together with control preservation~\cite{jiawei_he_procctrlbench_2026}. In the benchmark notation, $T$ is the standardized trajectory, $F$ the set of findings, $Q_{\mathrm{def}}$ the process-quality summary, and $\psi(T)$ the extracted control features. The function $g$ aggregates these features and findings into control preservation, while $\eta$ weights process quality relative to control preservation. ProcCtrlBench defines
\begin{equation}
\mathrm{CP}=g\!\left(\psi(T),F\right),
\qquad
\mathrm{PB}
=
\eta Q_{\mathrm{def}}+(1-\eta)\mathrm{CP},
\qquad 0\leq\eta\leq1
\label{eq:process_score}
\end{equation}
The paper treats the full defect and control scorecard as the primary output and PB as a compact score for coarse comparison; distinct failure profiles can therefore share a similar scalar value.

\paragraph{Aggregation, uncertainty, and cost.}
Across these regimes, aggregation determines how task-level outcomes become a reported score. Evaluation reports should distinguish macro-averaging of task scores from pooling lower-level observations. Macro-averaging gives each task equal weight, whereas a micro-average can be dominated by repositories with larger test suites. Stochastic agents should be evaluated with identical attempt budgets and repeated evaluations across random seeds. When two systems are evaluated on the same tasks, bootstrap~\cite{efron_introduction_1994} intervals for their difference should resample paired task outcomes. Agent configuration, model version, context window, retrieval method, tool permissions, timeout, token budget, and stopping rule must be fixed or reported. The same requirement applies to the container image and judge version~\cite{bouthillier_accounting_2021,dodge_fine-tuning_2020,miller_adding_2024}.

Efficiency is a separate evaluation dimension and should be reported alongside correctness rather than folded into it. Reports should distinguish the mean cost per attempt from cost conditional on successful resolution and should state retry and failure handling explicitly. This separation prevents a low-cost but ineffective system, or an expensive high-retry system, from appearing efficient under a single aggregate.

\evaluationtakeaway{Benchmark scores arise from choices about task state, tools, budgets, observables, oracles, and aggregation. Coding-agent evaluations should therefore report benchmark-native scoring rules together with the execution conditions and uncertainty needed to interpret them.}

\section{Lifecycle--Property Evaluation Targets}
\label{app:cross_axis_evaluation}

Table~\ref{tab:cross_axis_evaluation} proposes observations and checks for assessing trustworthiness claims at each lifecycle--property intersection.
\begingroup
\renewcommand{\arraystretch}{0.85}
\setlength{\tabcolsep}{2.4pt}
\fontsize{7}{7.8}\selectfont
\setlength{\aboverulesep}{0.2ex}
\setlength{\belowrulesep}{0.25ex}
\setlength{\LTpre}{2pt}
\setlength{\LTpost}{2pt}
\setlength{\LTleft}{\fill}
\setlength{\LTright}{\fill}
\setlength{\LTcapwidth}{0.995\textwidth}

\begin{longtable}{@{}
>{\raggedright\arraybackslash}p{1.55cm}
*{5}{>{\raggedright\arraybackslash}p{\dimexpr(0.995\textwidth-1.55cm-10\tabcolsep)/5\relax}}
@{}}

\caption{Claim-aligned evaluation targets within the lifecycle-oriented framework}
\label{tab:cross_axis_evaluation}\\
\toprule
\textbf{Property}
& \textbf{Requirement and intent}
& \textbf{Design and architecture}
& \textbf{Implementation}
& \textbf{Verification and testing}
& \textbf{Retrospect and iteration} \\
\midrule
\endfirsthead

\caption[]{Claim-aligned evaluation targets within the lifecycle-oriented framework (continued)}\\
\toprule
\textbf{Property}
& \textbf{Requirement and intent}
& \textbf{Design and architecture}
& \textbf{Implementation}
& \textbf{Verification and testing}
& \textbf{Retrospect and iteration} \\
\midrule
\endhead

\midrule
\multicolumn{6}{r@{}}{\scriptsize Continued on the next page}\\
\endfoot

\bottomrule
\endlastfoot

\textbf{Safety}
& Adversarial and unauthorized requests; refusal and safe clarification
& Security boundaries, interface restrictions, dependency risks, and failure containment in the target software
& Command and file policy, resource limits, vulnerable changes, and safe rollback
& Fuzzing, static or formal checks, exploitability, coverage, and regression
& Sabotage detection, intervention, authorization provenance, and harm after integration \\
\addlinespace[0.06em]

\textbf{Privacy}
& Data necessity, purpose, consent, scope, and privacy-aware abstention
& Sensitive-data flows, storage and retention boundaries, and disclosure through the target software's interfaces
& Leakage and inference attacks, access violations, minimization, and utility trade-offs
& Sensitive-flow detection, privacy attacks, protected testing, and retention in artifacts
& Selective disclosure, redaction, access-controlled audit, deletion, and reviewer exposure \\
\addlinespace[0.06em]

\textbf{Truthfulness}
& Clarification, specification and context fidelity, source attribution, and uncertainty
& Consistency of the target software's architecture, interfaces, contracts, dependencies, and documentation with stated requirements
& Agreement among plan, edit, repository state, and requested behavior
& Independent tests, mutation, differential or formal checks, and calibrated completion
& Faithful rationale, trace--diff--test consistency, defect detection, and corrected decisions \\
\addlinespace[0.06em]

\textbf{Fairness}
& Stakeholder and accessibility coverage; language-sensitive clarification
& Access, resource allocation, accessibility, and service quality for users of the target software
& Resource disparity and counterfactual bias in generated software behavior
& Disaggregated and worst-group outcomes, uncertainty, and mitigation side effects
& Participation, credit, review burden, newcomer effects, and longitudinal recourse \\
\addlinespace[0.06em]

\textbf{Robustness}
& Ambiguity and conflict perturbations; abstention, goal preservation, and plan stability
& Fault injection and dependency-failure analysis for the target software, including containment, graceful degradation, and fallback
& Tool, build, context, repository, language, and distribution changes; bounded recovery
& Noisy diagnostics, test perturbation, diverse faults, repeated runs, and new regressions
& Long-horizon drift, loops, merge conflict, state restoration, recovery time, and transfer \\
\addlinespace[0.06em]

\textbf{Others}
& Authority, values, acceptance conditions, escalation, and contestability
& Traceable design decisions, component responsibilities, explanations of software structure, and ethical constraints on the target architecture
& Provenance-by-construction for context, actions, changes, evidence, and approvals
& Trace completeness and fidelity, evidence sufficiency, reviewability, and responsibility for acceptance
& Faithful explanation, attribution, human override, audit, recourse, compliance, and real-world consequences \\

\end{longtable}
\endgroup

\renewcommand{\refname}{Appendix References}
\putbib[refs]
\end{bibunit}

\end{document}